\documentclass[11pt]{article}
\usepackage[journal=jcap,stage=submission,logging=stdout]{jsty3-author}
\usepackage{bm,booktabs}

\AtBeginDocument{%
    \linespread{1}\selectfont
    \ifdefined\nolinenumbers
        \nolinenumbers
    \fi
}

\newcommand{\Mp}{M_{\rm Pl}}
\newcommand{\Om}{\Omega}
\newcommand{\dd}{\mathrm{d}}
\newcommand{\cS}{c_S^2}
\newcommand{\QS}{Q_S}
\newcommand{\QT}{Q_T}
\newcommand{\Fcal}{\mathcal F_S}
\title{Emergent early dark energy in teleparallel Galileon cosmology: From radiation domination to cosmic acceleration}
\author{a}{Khireddine Nouicer}{khnouicer@univ-jijel.dz}{0000-0001-6110-9833}
\affiliation{a}{Laboratory of Theoretical Physics and Department of Physics,
Faculty of Exact and Computer Sciences, University of Jijel,
BP 98 Ouled Aissa, Jijel, 18000, Algeria}
\abstract{We investigate the cosmological evolution of a shift-symmetric
cubic Galileon in power-law $f(T)$ gravity, focusing on the
non-tracker branch characterized by a nonvanishing conserved
scalar charge. In the cubic-dominated metric limit, the Galileon
fraction reaches a primordial maximum at $a_c=2a_{\rm eq}/3$,
independently of its amplitude, even when scalar backreaction
is taken into account. The canonical kinetic term delays the
maximum, whereas the torsion correction advances it. Both
displacements are suppressed by the hierarchy between the
primordial and de Sitter expansion rates, with $m=1/3$
separating their asymptotic regimes of dominance. We establish
the convergence of the expanding homogeneous branch towards
a unique de Sitter attractor. Retaining all Lorentz components
of the perturbed tetrad, we derive the quadratic action and
obtain charge-independent sufficient conditions for ghost
and gradient stability of the resolved short-wavelength modes.
The particular correction proportional to $\sqrt{T}$ leaves
the homogeneous evolution unchanged while modifying the
perturbations. We further show that the conserved scalar
charge controls the onset of the tracker regime and can
prevent transient superluminal scalar propagation.
For $m=0.39$, matching the reference acoustic angle yields
an illustrative cosmology with a peak Galileon fraction of
$5.84\%$ and $H_0=71.96\,\mathrm{km\,s^{-1}\,Mpc^{-1}}$,
while maintaining subluminal scalar propagation in the
short-wavelength limit. These results motivate a further
investigation of finite-wavelength perturbations and their
observational signatures.

}
\begin{document}
\section{Introduction}
The value of $H_0$ inferred from the cosmic microwave background
(CMB) depends on the expansion history through the sound horizon and
the distance to photon decoupling. A transient increase in the energy
density before recombination can shorten the sound horizon and
accommodate a higher $H_0$ at fixed acoustic angle. This possibility
has motivated studies of departures from $\Lambda$CDM near
matter--radiation equality, in view of the discrepancy between
CMB-based inferences and local distance-ladder measurements
\cite{Planck:2018vyg,Riess:2021jrx,DiValentino:2021izs,Abdalla:2022yfr}.
Comparisons of stellar distance indicators calibrated with JWST
provide a complementary assessment of the local distance scale
\cite{FreedmanCCHP2025}. Whether a shorter sound horizon improves
agreement across data sets also depends on how the new component
affects the gravitational potentials, the CMB anisotropies and the
subsequent growth of structure.

Early dark energy (EDE) models realize this change in the expansion
by introducing a component that reaches an appreciable energy
fraction for a limited period around equality
\cite{Karwal:2016vyq,Poulin:2018cxd,Agrawal:2019lmo,Niedermann:2019olb,Smith2020,Poulin:2023lkg}.
In many scalar-field realizations, the potential sets the epoch at
which the field begins to evolve. A different possibility is that
the transition from radiation to matter domination itself determines
when the scalar fraction peaks. This is the mechanism of imperfect
dark energy at equality (IDEE) described in
Ref.~\cite{Zumalacarregui2020}. In its cubic Galileon realization,
the scalar energy density dilutes more slowly than radiation during
radiation domination and more rapidly than matter during matter
domination. The scalar fraction therefore grows and then declines,
with a maximum during the transition between the two eras.
The minimal IDEE model faces constraints from CMB and baryon acoustic
oscillation (BAO) data. More generally, analyses of CMB and
large-scale structure data illustrate how the observational
viability of EDE depends on its perturbations as well as its
background evolution
\cite{Hill2020,Ivanov2020,HillACT2022,CalabreseACTDR6}.

The cubic Galileon originates in studies of derivative interactions
and screening in modified gravity
\cite{Nicolis:2008in,Deffayet:2009wt}. Its covariant formulation belongs
to the Horndeski class, in which kinetic mixing between the scalar and
the metric can affect both the expansion and the propagation of
perturbations
\cite{Horndeski1974,Kobayashi2011,Deffayet:2010qz}. The cosmological dynamics of the cubic Galileon is characterized
by a suppressed scalar energy fraction at early times and an
evolution towards a late-time tracker solution
\cite{Chow2009,DeFelice:2010pv,DeFelice2011}.
The viability of this scenario is further constrained by the
growth of matter perturbations and the integrated Sachs--Wolfe
effect
\cite{Nesseris2010,DeFeliceKase2011,Barreira2014,Renk2017}.
For a shift-symmetric scalar, the conserved charge provides a direct
connection between these regimes. It fixes the early scalar motion
on the non-tracker branch and controls the subsequent approach to
the zero-current tracker.

We examine this connection within the framework of modified
teleparallel gravity, in which the gravitational dynamics is
described by a nonlinear function of the torsion scalar, $f(T)$.
In the teleparallel equivalent of general relativity (TEGR),
the linear torsion action differs from the Einstein--Hilbert
action by a boundary term, ensuring their dynamical equivalence.
This equivalence is lost for a nonlinear dependence on $T$,
which modifies the gravitational field equations and opens
new possibilities for the cosmological evolution
\cite{Maluf2013,Bengochea2009,Linder2010,Bahamonde:2015hza,Krsak2016}.
The inclusion of scalar degrees of freedom further enlarges
this framework, encompassing scalar--torsion theories and
teleparallel generalizations of Horndeski gravity
\cite{Geng:2011aj,BDLS2019,BDLS2020}.
Comprehensive reviews of the geometrical foundations of
teleparallel gravity, its extensions and their cosmological
applications can be found in
Refs.~\cite{Cai2016,Bahamonde:2021gfp}.

Within this broader framework, we focus on a particular
realization in which a cubic Galileon is coupled to $f(T)$
gravity through the spacetime metric, without introducing
direct scalar--torsion interactions. The background dynamics,
cosmological fixed points and linear perturbations of this
model were investigated by Boumaza \cite{Boumaza2021}, with
particular emphasis on the tracker solution. Extensions
incorporating scalar potentials have subsequently been
considered in Ref.~\cite{Davlataliev2026} in the context
of late-time cosmological observations.

Our approach differs from these investigations in that we
retain the shift symmetry of the Galileon sector without
imposing the tracker condition. This allows us to explore
a broader class of cosmological solutions characterized by
a nonvanishing conserved scalar charge and to investigate
how their departure from the tracker affects the cosmological
evolution, from radiation domination to the asymptotic
de Sitter state. Establishing the dynamics and perturbative
properties of this branch requires an independent derivation
of the background and perturbation equations. This derivation
reveals several inconsistencies in the expressions reported
in Ref.~\cite{Boumaza2021}, whose identification and correction
are important for a consistent analysis of the model.
A detailed comparison and the corresponding corrections
are presented in Appendix~G of the Supplemental Material.

We can then ask whether the location of the primordial maximum
changes when the Galileon contributes appreciably to the expansion
that governs its dilution. In the cubic-dominated metric
limit, we show that the backreaction enters the implicit solution
through a strictly increasing function of the scalar fraction.
The position of the maximum therefore remains $a_c=2a_{\rm eq}/3$,
where $a_{\rm eq}$ is the scale factor at matter--radiation equality.
The episode broadens as the peak fraction increases. We then
reconstruct the expansion from the conserved charge and determine
how the canonical kinetic term and the torsion correction shift
the peak. This reconstruction relates the corrections near equality
to the parameters of the future de Sitter solution.

The reconstructed background allows us to ask whether the same
branch supports stable inhomogeneous perturbations. We retain the
Lorentz components of the tetrad in the quadratic action and use the
antisymmetric equations in reducing the constraints. Throughout
this work, stability refers to positive kinetic coefficients and
nonnegative squared characteristic speeds for the modes resolved
by the reduced quadratic FLRW action. On a highly symmetric
background, additional teleparallel degrees of freedom can be
absent at quadratic order and may be strongly coupled
\cite{Izumi2013,Golovnev2018,Jimenez2021,BahamondeCurved2023,Heisenberg2024}.
Because the cubic Galileon is coupled through the metric rather
than directly to the inertial connection, the present calculation
does not establish that this interaction removes the degeneracy
of the Lorentz sector. The nonlinear constraint structure and characteristic problem
\cite{Li2011,Sotiriou2011,Ong2013}, as well as possible tachyonic
growth at finite wavelength, require a separate analysis.

Finally, since the same scalar contributes to the primordial
episode and to late-time acceleration, the response of $H_0$ to
a change in the charge depends on which quantities are held fixed.
We first reduce the charge towards the tracker at fixed couplings,
then repeat the comparison at fixed acoustic angle by adjusting
the torsion coupling. The first comparison isolates the background
response to the charge, whereas the second determines how that
response changes under an acoustic constraint. Varying the charge
also changes when the scalar approaches the tracker, allowing us
to examine whether a higher $H_0$ at fixed acoustic angle is
compatible with a subluminal Galileon characteristic. Establishing
whether the model alleviates the $H_0$ and $S_8$ tensions requires
finite-wavelength predictions for the CMB and matter power spectra
and a joint comparison with observations.

We begin in Secs.~2 and~3 by deriving the background equations and
reconstructing the expansion from the conserved charge.
Sections~4--6 follow the solution from the primordial maximum to
the de Sitter attractor. We derive sufficient stability conditions
in Sec.~7 and examine them along representative trajectories in
Sec.~8. Section~9 discusses the cosmological implications, and
Sec.~10 presents our conclusions.

\section{The model and cosmological equations}
\label{sec:background}
We consider a cubic Galileon coupled to the teleparallel sector through
the gravitational field. To fix the signs and normalization of the
background equations, we adopt the metric signature $(-,+,+,+)$ and
define the torsion scalar so that $T=6H^2$ for the Cartesian tetrad of a
spatially flat FLRW spacetime. With these conventions, the action is
given by
\begin{equation}\label{act}
S=\frac{\Mp^2}{2}\int\dd^4x\,e[-f(T)+2c_1X+2c_2X\Box\phi]+S_m+S_r,
\end{equation}
where
\begin{equation}\label{eq:display001}
e=\sqrt{-g},\qquad X=-g^{\mu\nu}\partial_\mu\phi\partial_\nu\phi/2,\qquad \Mp^{-2}=8\pi G.
\end{equation}
The d'Alembertian is constructed from the Levi-Civita connection. The matter and radiation actions describe minimally coupled, separately conserved perfect fluids. In the gravitational sector, we consider a power-law extension of the teleparallel equivalent of general relativity (TEGR) and introduce the following notation
\begin{equation} f(T)=T+\kappa T^m,\qquad F=f_T,\qquad A_T=f_T+2Tf_{TT},\label{power}\end{equation}
where $f_T$ and $f_{TT}$ denote the first and second derivatives of $f(T)$ with respect to the torsion scalar $T$, respectively, and $\kappa$ and $m$ are constant parameters.
To fix the relative sign of the gravitational and matter actions in Eq.~\eqref{act}, we require that the usual Friedmann equation be recovered upon setting $f=T$ and removing the scalar contribution. This prescription allows a direct comparison with the equations printed in Ref.~\cite{Boumaza2021} without making any assumption concerning the action used in the numerical calculations of that work.

To derive the Friedmann constraint we keep the lapse arbitrary in the spatially flat FLRW line element,
\begin{equation}\label{eq:display002}
 \dd s^2=-\mathcal N^2\dd t^2+a^2\dd\bm x^2.
\end{equation}
In the teleparallel formulation, the fundamental geometrical
variables are the tetrad $e^A{}_\mu$ and the flat inertial
spin connection $\omega^A{}_{B\mu}$. The spacetime metric is
reconstructed from the tetrad according to
\begin{equation}
    g_{\mu\nu}=\eta_{AB}e^A{}_\mu e^B{}_\nu,
    \qquad
    \eta_{AB}=\mathrm{diag}(-1,1,1,1).
    \label{eq:metric_tetrad}
\end{equation}
The spatially flat FLRW metric \eqref{eq:display002} is
reproduced by the diagonal background tetrad
\begin{equation}
    \bar e^A{}_\mu=\mathrm{diag}(\mathcal N,a,a,a),
    \label{eq:background_tetrad}
\end{equation}
whose determinant is given by
\begin{equation}
    \bar e=\det(\bar e^A{}_\mu)=\mathcal Na^3.
    \label{eq:background_tetrad_determinant}
\end{equation}
For this tetrad in Cartesian coordinates, the inertial spin
connection can consistently be chosen to vanish
\cite{Krsak2016}. We therefore adopt the Weitzenb\"ock gauge,
\begin{equation}
    \omega^A{}_{B\mu}=0,
    \label{eq:weitzenbock_gauge}
\end{equation}
throughout our analysis.

Introducing the expansion rate and the scalar velocity measured
with respect to proper time,
\begin{equation}\label{eq:display003}
 H_{\mathcal N}=\frac{\dot a}{a\mathcal N},\qquad
 u_{\mathcal N}=\frac{\dot\phi}{\mathcal N},
\end{equation}
the homogeneous configuration is characterized by
$T=6H_{\mathcal N}^2$, $X=u_{\mathcal N}^2/2$ and
$\Box\phi=-\dot u_{\mathcal N}/\mathcal N
-3H_{\mathcal N}u_{\mathcal N}$.
Substituting these expressions into the cubic Galileon
interaction and integrating the term proportional to
$u_{\mathcal N}^2\dot u_{\mathcal N}$ by parts, we obtain,
up to a boundary term,
\begin{equation}\label{eq:display004}
 \int\dd t\,\mathcal Na^3X\Box\phi
 =-\int\dd t\,\mathcal Na^3
 H_{\mathcal N}u_{\mathcal N}^3.
\end{equation}
The action~\eqref{act} therefore reduces to the
minisuperspace action per unit comoving volume,
\begin{equation}\label{mini}
S_{\rm mini}=\Mp^2\int\dd t\,\mathcal Na^3\left[-\frac{f(6H_{\mathcal N}^2)}2+\frac{c_1u_{\mathcal N}^2}2-c_2H_{\mathcal N}u_{\mathcal N}^3\right]+S_m+S_r.
\end{equation}
Varying with respect to $\mathcal N$ and subsequently setting $\mathcal N=1$ gives
\begin{equation}\label{fried}
Tf_T-\frac f2=\frac{\rho_m+\rho_r+\rho_\phi}{\Mp^2}.
\end{equation}
In terms of the background scalar velocity $u=\dot{\bar\phi}$,
the scalar energy density and pressure are given by
\begin{equation}\label{rhoP}
\rho_\phi=\Mp^2\left(\frac{c_1u^2}{2}-3c_2Hu^3\right),\qquad P_\phi=\Mp^2\left(\frac{c_1u^2}{2}+c_2u^2\dot u\right).
\end{equation}
Owing to the shift symmetry of the scalar sector, varying the minisuperspace action~\eqref{mini} with respect to $\phi$ yields the conservation law for the homogeneous Noether current. In cosmic time, we have
\begin{equation}\label{charge}
J=c_1u-3c_2Hu^2,
\end{equation}
and the conserved scalar charge per unit
comoving volume, in units of $\Mp^2$, is denoted by $J_0=a^3J$. Equation~\eqref{charge} implies the separate scalar conservation law
\begin{equation}\label{eq:display005}
\dot\rho_\phi+3H(\rho_\phi+P_\phi)=0.
\end{equation}
Differentiating Eq.~\eqref{fried} and using Eq.~\eqref{eq:display005} and the fluid conservation equations gives
\begin{equation}\label{ray}
-2A_T\dot H=\frac{\rho_m+4\rho_r/3+\rho_\phi+P_\phi}{\Mp^2}.
\end{equation}
Further details of these derivations are provided in Appendix~A
of the Supplemental Material.

To describe the homogeneous evolution, we introduce the dimensionless
variables
\begin{equation}\label{vars}\begin{aligned}
r&=\frac{c_1}{3c_2Hu},& s&=-\frac{c_2u^3}{H},& y&=\kappa(1-2m)(6H^2)^{m-1},\\[5pt]
h&=\frac{\dot H}{H^2},& d&=\frac{\dot u}{Hu},& N&=\ln a.
\end{aligned}\end{equation}
Here $N$ measures the number of e-folds. To clarify the physical meaning of $r$, we express the shift current in Eq.~\eqref{charge} as
\begin{equation}\label{Jr}
 J=c_1u\left(1-\frac{1}{r}\right).
\end{equation}
Apart from the trivial solution $u=0$, the vanishing of the shift current defines the cubic Galileon tracker, where $H\dot{\bar\phi}=c_1/(3c_2)$ and $r=1$. The scalar continues to roll, but the canonical and cubic contributions cancel exactly, so $J=J_0=0$.
We consider expanding solutions with $c_1<0$ on the non-tracker branch for which $J_0\ne0$, $0<r<1$ and $s>0$. The departure of $r$ from unity then measures the deviation from the tracker.

For $H>0$ the sign of the effective torsion density is fixed by the product $\kappa(1-2m)$. We restrict our analysis to $\kappa>0$, for which a positive torsion fraction requires $m<1/2$. The case $m=1/2$, in which the torsion correction drops out of the Friedmann equation, will be treated separately. For the power-law model,
\begin{equation}\label{FT} F=1+\frac{my}{1-2m},\qquad A_T=1-my.\end{equation}
Introducing the fractional energy densities
\begin{equation}\label{eq:display006}
 \Om_I=\frac{\rho_I}{3\Mp^2H^2},\qquad I=m,r,\phi,
\end{equation}
we write the Friedmann constraint as
\begin{equation}\label{constraint}
\Om_\phi=s(1-r/2),\qquad 1=\Om_m+\Om_r+s(1-r/2)+y.
\end{equation}
Although the Galileon energy density decreases throughout the radiation and matter eras, its fractional contribution $\Om_\phi$ can grow during radiation domination and decline once matter dominates. We refer to the resulting local maximum of $\Om_\phi$ near matter--radiation equality as the primordial maximum. Denoting the scale factor at this maximum by $a_c$, we define its position and amplitude by
\begin{equation}\label{peakdef}
 \left.\frac{\dd\Om_\phi}{\dd N}\right|_{a_c}=0,\qquad
 \left.\frac{\dd^2\Om_\phi}{\dd N^2}\right|_{a_c}<0,\qquad
 f_{\rm EDE}\equiv f_c=\Om_\phi(a_c).
\end{equation}
On the cubic boundary $r=0$, the scalar fraction coincides with $s$. Away from this boundary, the time dependence of $r$ also enters the condition for the maximum through Eq.~\eqref{constraint}.

To determine the evolution of these variables, we differentiate the conservation law~\eqref{charge} with respect to cosmic time and obtain
\begin{equation}\label{dJ}
 (c_1-6c_2Hu)\dot u-3c_2u^2\dot H+3H(c_1u-3c_2Hu^2)=0.
\end{equation}
Dividing by $3c_2H^2u^2$ and using the definitions~\eqref{vars}, we arrive at
\begin{equation}\label{currenthd} h+(2-r)d=-3(1-r).\end{equation}
Combining Eqs.~\eqref{ray} and \eqref{currenthd} and solving the resulting linear system for the logarithmic derivatives $h$ and $d$, we obtain
\begin{align}
h&=-\frac{(2-r)\mathcal B+3s(1-r)(3-r)}{D},\label{hd}\\
d&=\frac{\mathcal B-3(1-r)(2A_T-s)}{D},\label{dsol}
\end{align}
where we have introduced
\begin{equation}\label{eq:display007}
\mathcal B=3\Om_m+4\Om_r,\qquad D=2A_T(2-r)+s.
\end{equation}
Throughout this branch, $0<y<1$, $m<1/2$ and $s>0$ imply $D>0$. Denoting differentiation with respect to $N$ by a prime, we obtain the autonomous system
\begin{align}\label{aut}
r'&=\frac{r(1-r)(3-h)}{2-r},& s'&=s(3d-h),\\
\label{autsecond}y'&=2(m-1)hy,&\Om_r'&=-2(2+h)\Om_r .
\end{align}
The evolution of the matter fraction follows directly from the conservation of the dust energy density, or by differentiating the Friedmann constraint,
\begin{equation}\label{eq:display008}
 \Om_m'=-(3+2h)\Om_m.
\end{equation}
For the expanding solutions with $0<r<1$, Eqs.~\eqref{hd} and \eqref{aut} imply
\begin{equation}\label{eq:display009}
 h\leq0,\qquad r'>0,\qquad y'\geq0.
\end{equation}
As the Universe expands, $r$ thus increases monotonically from the cubic-dominated regime towards the tracker solution $r=1$. We shall use this property to determine which stationary solutions can be reached for a given choice of the action parameters.

\section{Algebraic background reconstruction}\label{sec:alg}
Before integrating Eqs.~\eqref{aut} and \eqref{autsecond}, let us examine how much of the background evolution is already determined by the conserved charge. At a given scale factor the matter and radiation densities are known. If the scalar velocity can also be expressed in terms of the Hubble parameter, the Friedmann constraint alone will determine the expansion rate. For this purpose, we first eliminate the scalar velocity by multiplying $r^3$ by $s$, which defines the Galileon scale $H_{\rm G}$ through
\begin{equation}\label{inv}r^3s=\frac{H_{\rm G}^4}{H^4},\qquad H_{\rm G}^4=-\frac{c_1^3}{27c_2^2}>0.\end{equation}
On the other hand, eliminating the scalar velocity from the current in Eq.~\eqref{charge} gives
\begin{equation}\label{eq:display010}
 J=-\frac{c_1^2}{3c_2H}\frac{1-r}{r^2}.
\end{equation}
Using the conservation law $a^3J=J_0$, we obtain
\begin{equation}\label{Jalg}
 \frac{r^2}{1-r}=\frac{C_Ja^3}{H},
\end{equation}
where we have introduced the positive constant
\begin{equation}\label{eq:display011}
 C_J=-\frac{c_1^2}{3c_2J_0}>0.
\end{equation}
At fixed charge, the root connecting the primordial solution to the tracker lies in $0<r<1$,  and is given by
\begin{equation}\label{ralg} r(a,H)=\frac{2}{1+\sqrt{1+4H/(C_Ja^3)}}.\end{equation}
Substituting the Galileon and torsion fractions into the Friedmann
constraint gives an algebraic equation for $H$ at fixed scale factor
and conserved charge,
\begin{equation}\label{alg}
1=\frac{\rho_{m0}a^{-3}+\rho_{r0}a^{-4}}{3\Mp^2H^2}+\frac{H_{\rm G}^4[2-r(a,H)]}{2r^3(a,H)H^4}+\kappa(1-2m)(6H^2)^{m-1}.
\end{equation}

To establish uniqueness of the positive Hubble rate at fixed $a$,
we consider the conserved charge and positive fluid densities.
We work on the branch $C_J>0$ and $0<r<1$, with $s>0$,
$\kappa>0$ and $m<1/2$, so the torsion fraction is positive.
The right-hand side of Eq.~\eqref{alg} is continuous for $H>0$,
so uniqueness follows if it decreases strictly with $H$. To establish
this monotonicity, we first differentiate the charge relation at fixed
scale factor to account for the implicit dependence of the Galileon
fraction on $H$ through $r$,
\begin{equation}\frac{\partial\ln r}{\partial\ln H}=-\frac{1-r}{2-r},\end{equation}
and consequently
\begin{equation}\label{omegalog}
\frac{\partial\ln\Om_\phi}{\partial\ln H}=-2-\frac{2}{(2-r)^2}.
\end{equation}
Denoting the right-hand side of Eq.~\eqref{alg} by $\mathscr F$, we thus have
\begin{equation}\label{monotone}
\frac{\partial\mathscr F}{\partial\ln H}=-2(\Om_m+\Om_r)-\left[2+\frac{2}{(2-r)^2}\right]\Om_\phi-2(1-m)y<0.
\end{equation}
In the limit $H\to\infty$, $r\propto H^{-1/2}$ and all the fractions on the right-hand side vanish. In the opposite limit $H\to0^+$, $r\to1$ and the scalar term diverges as $H^{-4}$. Hence Eq.~\eqref{alg} has a unique positive solution for every $a>0$. 

The nonvanishing derivative in Eq.~\eqref{monotone} ensures that the Friedmann constraint defines a smooth branch \(H(a)\). Differentiating the constraint along this branch, with the conserved charge held fixed, recovers the autonomous background equations.

\section{Emergence of early dark energy}
\label{sec:ede}
\subsection{Cubic-dominated regime}
The origin of the primordial maximum can be traced to the dilution law of the Galileon on the non-tracker branch. At sufficiently early times, the cubic contribution to the homogeneous shift current dominates over the canonical term. In the limit $r=0$, interpreted as the cubic-dominated boundary of the dynamical system, Eq.~\eqref{charge} gives $Hu^2\propto a^{-3}$. The scalar density and its fraction consequently scale as
\begin{equation} \rho_\phi\propto a^{-9/2}H^{-1/2},\qquad s\propto a^{-9/2}H^{-5/2}.\label{scaling}\end{equation}
During radiation domination, inserting $H\propto a^{-2}$ in the above relations gives $s\propto a^{1/2}$, whereas during matter domination $H\propto a^{-3/2}$ yields $s\propto a^{-3/4}$. Although the Galileon density decreases in both eras, it decreases more slowly than radiation and more rapidly than nonrelativistic matter. It is this change in the relative rates of dilution which accounts for the maximum of the fractional energy density in the cubic Galileon model \cite{Chow2009,Zumalacarregui2020}.

The preceding argument explains why a maximum occurs, but it relies on the expansion laws of two separate epochs, neither of which applies in the vicinity of equality. Moreover, the scalar contribution to the Friedmann equation need no longer be negligible precisely where its fraction is largest. To determine the position of the maximum while retaining this contribution, we first consider the metric limit $y=0$, for which the Friedmann equation gives
\begin{equation}H^2=\frac{\rho_{r0}}{3\Mp^2}\frac{a^{-4}(1+q)}{1-s},\qquad q=\frac{a}{a_{\rm eq}},\quad a_{\rm eq}=\frac{\rho_{r0}}{\rho_{m0}}.\end{equation}
Inserting this expression into Eq.~\eqref{scaling} gives
\begin{equation}\label{implicit}
\frac{s}{(1-s)^{5/4}}=C\frac{\sqrt q}{(1+q)^{5/4}},
\end{equation}
where the positive constant $C$ can be expressed in terms of the conserved scalar charge. In deriving Eq.~\eqref{implicit}, we have neglected the canonical contribution to the shift current and the torsion correction to the Friedmann equation, corresponding to $r=0$ and $y=0$, respectively. Indeed, in the cubic limit Eq.~\eqref{charge} reduces to
\begin{equation}\label{cubiccharge}
 -3c_2Hu^2=J_0a^{-3},\qquad
 |u|=\left(\frac{|J_0|}{3|c_2|H}\right)^{1/2}a^{-3/2}.
\end{equation}
Since $s>0$ on the branch considered here, substitution into its definition gives
\begin{equation}
 s=\frac{|c_2||u|^3}{H}
 =\frac{|J_0|^{3/2}}{3^{3/2}|c_2|^{1/2}}a^{-9/2}H^{-5/2}.
\end{equation}
Eliminating $H$ by means of the Friedmann equation and using $a=a_{\rm eq}q$, we identify the dimensionless constant in Eq.~\eqref{implicit} as
\begin{equation}\label{constantC}
 C=\frac{|J_0|^{3/2}\sqrt{a_{\rm eq}}}{3^{3/2}|c_2|^{1/2}}
 \left(\frac{3\Mp^2}{\rho_{r0}}\right)^{5/4}.
\end{equation}
Retaining the factor $(1-s)^{-5/4}$ without expanding in $s$ accounts for the full backreaction of the Galileon on the expansion rate in this limit.

To determine whether this backreaction affects the position of the primordial maximum, we first note that the left-hand side of Eq.~\eqref{implicit} is strictly increasing in the physical interval $0<s<1$. Indeed,
\begin{equation}\label{eq:display012}
 \frac{\dd}{\dd s}\left[\frac{s}{(1-s)^{5/4}}\right]
 =\frac{1+s/4}{(1-s)^{9/4}}>0.
\end{equation}
 The maximum of $s$ therefore coincides with that of $g(q)=\sqrt q/(1+q)^{5/4}$, whose logarithmic derivative is
\begin{equation} \frac{\dd\ln g}{\dd\ln q}=\frac{2-3q}{4(1+q)}.\end{equation}
It follows that
\begin{equation}\label{qc0}q_c=\frac{a_c}{a_{\rm eq}}=\frac23.\end{equation}
The same factor $2/3$ can be inferred from the approximate solution obtained by Boumaza in Eqs.~(106) and (107) of Ref.~\cite{Boumaza2021}. Equation~\eqref{qc0} shows that the position of the maximum remains unchanged when the full backreaction of the Galileon is taken into account in the cubic-dominated metric limit. The corrections induced by the canonical kinetic term and the torsion contribution will be discussed later.

To determine the amplitude dependence of the profile, we eliminate the integration constant in favour of $f_c=s(a_c)$ and introduce $\xi=a/a_c$. The normalized solution then reads
\begin{equation}\label{profile}
\frac{s(\xi)}{[1-s(\xi)]^{5/4}}=\frac{f_c}{(1-f_c)^{5/4}}\sqrt\xi\left(\frac{5}{3+2\xi}\right)^{5/4}.
\end{equation}
\begin{figure}[htbp]\centering\includegraphics[width=.76\linewidth]{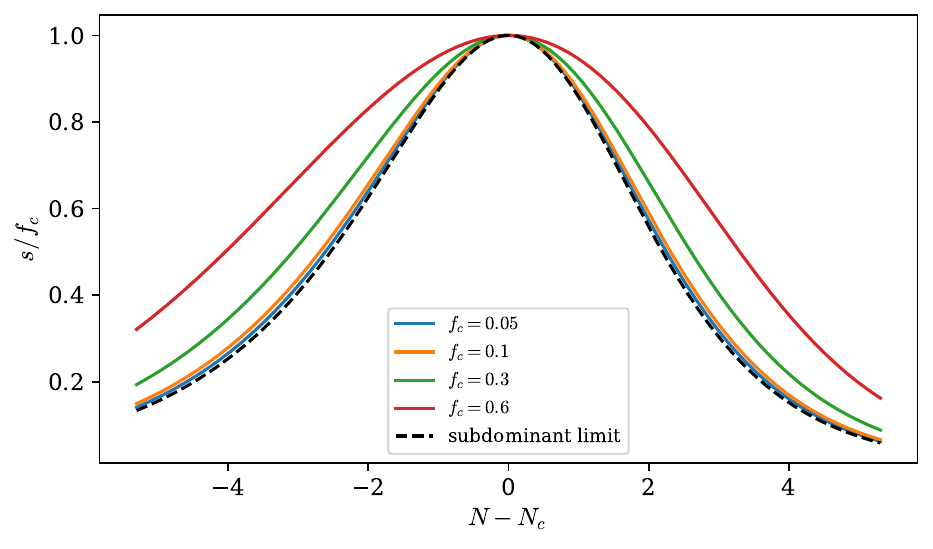}\caption{Normalized cubic Galileon energy fraction obtained by solving Eq.~\eqref{profile}. The dashed curve denotes the subdominant limit. The larger amplitudes illustrate the analytical dependence rather than observationally preferred EDE fractions.}\label{fig:profile}\end{figure}
Figure~\ref{fig:profile} shows that increasing $f_c$ broadens the
profile about $N_c=\ln a_c$ without displacing the maximum.
The asymptotic scalings $s\propto a^{1/2}$ and $s\propto a^{-3/4}$
account for the slower rise and faster decline, respectively,
even in the subdominant limit.

\subsection{Width and asymmetry}
\begin{figure}[htbp]\centering\includegraphics[width=.95\linewidth]{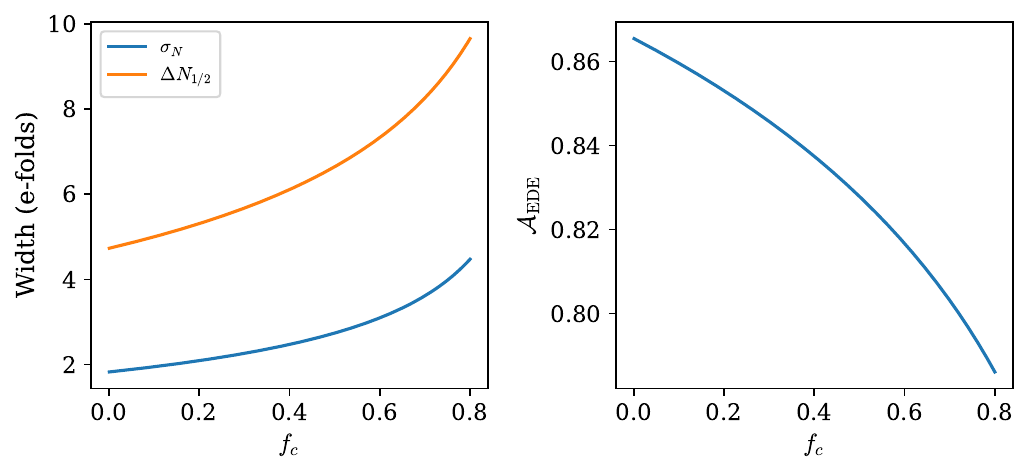}\caption{The left panel shows the curvature width and exact full width at half maximum of the cubic metric solution. The right panel gives the ratio of the post-maximum to pre-maximum half-height intervals. These measures are obtained from Eqs.~\eqref{width} and \eqref{half}.}\label{fig:width}\end{figure}

Since the duration of the episode is most conveniently measured in e-folds, we first differentiate Eq.~\eqref{implicit} with respect to $N$. We find
\begin{equation}\label{spr} s'=\frac{s(1-s)}{4+s}\frac{2-3q}{1+q}.\end{equation}
At the maximum the last factor vanishes. Its first and second derivatives with respect to $N$ are $-5q/(1+q)^2$ and $-5q(1-q)/(1+q)^3$, respectively. Evaluating at $q=2/3$, we find
\begin{align} s_c''&=-\frac65\frac{f_c(1-f_c)}{4+f_c},& s_c'''&=-\frac6{25}\frac{f_c(1-f_c)}{4+f_c}.\end{align}
The curvature width $\sigma_N$ and local asymmetry $\mathscr A_c$ are defined by
\begin{equation}\label{width}
\sigma_N^2=-\frac{f_c}{s_c''}=\frac{5(4+f_c)}{6(1-f_c)},\qquad \mathscr A_c=\frac{s_c'''}{s_c''}=\frac15.
\end{equation}
Writing $n_c=N-N_c$, the local expansion is 
\begin{equation}\label{eq:display013}
 \frac{s}{f_c}=1-\frac{n_c^2}{2\sigma_N^2}
 -\frac{\mathscr A_c}{6\sigma_N^2}n_c^3+O(n_c^4).
\end{equation}
The curvature probes only the immediate neighbourhood of the maximum. To determine the duration over a finite interval, we return to the implicit profile and set the fraction equal to half its peak value on either side of the maximum. The two positions thus obtained satisfy
\begin{equation}\label{half}
\frac{3125\xi_\pm^2}{(3+2\xi_\pm)^5}=\frac1{16}\left(\frac{1-f_c}{1-f_c/2}\right)^5,
\end{equation}
where $0<\xi_-<1<\xi_+$. The full width at half maximum and the ratio of the two half-height intervals are therefore given by
\begin{equation}\label{eq:display014}
\Delta N_{1/2}=\ln(\xi_+/\xi_-),\qquad \mathcal A_{\rm EDE}=\ln\xi_+/(-\ln\xi_-).
\end{equation}
Figure~\ref{fig:width} compares the local curvature width with the interval at half height. The curvature measures how the fraction initially departs from its maximum, whereas the half-height interval also samples the slower radiative rise and the faster decline into matter domination. The distinction persists at small $f_c$, where backreaction is negligible.

\subsection{Torsion corrections to the peak}
Having established that the position of the primordial maximum
is unaffected by the Galileon backreaction in the metric limit,
we now investigate how this result is modified by the nonlinear
torsion contribution to the Friedmann equation. To isolate
the effect of torsion from that of the canonical kinetic term,
we retain the cubic-dominated limit $r=0$ while allowing
for a nonvanishing positive torsion fraction $y>0$.
The Friedmann constraint then takes the form
\begin{equation}\label{profT} \frac{s}{(1-s-y)^{5/4}}=C\frac{\sqrt q}{(1+q)^{5/4}}.\end{equation}
At fixed charge, cubic coupling and fluid densities, the contribution of torsion enters through the Friedmann constraint and leaves the constant in Eq.~\eqref{constantC} unchanged. Evaluating Eq.~\eqref{profT} at the maximum, where $s=f_c$, gives the equivalent expression
\begin{equation}\label{constantCpeak}
 C=\frac{f_c(1+q_c)^{5/4}}{\sqrt{q_c}(1-f_c-y_c)^{5/4}}.
\end{equation}
To determine how torsion shifts the maximum, we express the fluid fractions in terms of the Galileon fraction and the expansion rate. The additional relation
\begin{equation}\label{eq:display015}
y/y_c=(H^2/H_c^2)^{m-1}
\end{equation}
closes the algebraic system for the background. In terms of $\xi=a/a_c$, it can be written as
\begin{align}\label{profTnorm}
\frac{s}{(1-s-y)^{5/4}}&=\frac{f_c}{(1-f_c-y_c)^{5/4}}\sqrt\xi\left(\frac{1+q_c}{1+q_c\xi}\right)^{5/4},\\
\frac{y}{y_c}&=\left[\xi^{-4}\frac{1+q_c\xi}{1+q_c}\frac{1-f_c-y_c}{1-s-y}\right]^{m-1}.\label{profTnorm_y}
\end{align}
These coupled implicit relations reconstruct the cubic profile when the matter and radiation densities are positive and the branch remains regular.

Independently of the torsion function, the charge conservation law gives
\begin{equation}\label{eq:display016}
\frac{s'}{s}=-\frac{9+5h}{2}.
\end{equation}
At a stationary point of the scalar fraction we thus have
\begin{equation}\label{eq:display017}
h_c=-9/5,\qquad d_c=-3/5,\qquad w_{\rm eff}=1/5.
\end{equation}
Substituting the stationarity condition into the background equations, we obtain the radiation and matter fractions at the peak,
\begin{align}\label{peakT}
 \Om_{r,c}&=\frac35[1-f_c+(5-6m)y_c],\\
 \Om_{m,c}&=\frac25[1-f_c-(10-9m)y_c].
\end{align}
Since $\rho_m/\rho_r=a/a_{\rm eq}$, their ratio gives the position of the peak relative to equality,
\begin{equation}\label{qcT}
 q_c=\frac23\frac{1-f_c-(10-9m)y_c}{1-f_c+(5-6m)y_c}.
\end{equation}
On the branch with $\kappa>0$ and $m<1/2$, the torsion fraction is positive. The requirement $\Om_{m,c}>0$ then restricts it to
\begin{equation}\label{ycpositive}
 0<y_c<\frac{1-f_c}{10-9m}.
\end{equation}
To determine the torsion-induced displacement, we subtract the cubic metric value from Eq.~\eqref{qcT},
\begin{equation}
 q_c-\frac23=\frac{10(m-1)y_c}{1-f_c+(5-6m)y_c}.
\end{equation}
Since the denominator is positive and $m-1<0$, positive
torsion advances the maximum at fixed $f_c$. Charge conservation
fixes $h$ at the maximum, while the Friedmann and acceleration
equations determine the relative fluid abundances at which it is reached.

To verify that the stationary point so obtained remains a maximum and to determine its width, we differentiate the background equations before imposing the stationarity condition. Following the steps given in Appendix~B of the Supplemental Material, we find
\begin{equation}\label{hcprime}
h_c'=\frac{12}{25}\frac{1-f_c+(5-6m)(10-9m)y_c}{4+f_c-4my_c}.
\end{equation}
The positivity of $h_c'$ implies that $s_c''=-5f_ch_c'/2<0$, confirming that the stationary point is a strict local maximum. The corresponding curvature width is given by
\begin{equation}\label{widthT}
\sigma_{N,T}^2=\frac{5(4+f_c-4my_c)}{6[1-f_c+(5-6m)(10-9m)y_c]}.
\end{equation}
For fixed $m<1/2$ and $f_c$, this is a strictly decreasing function of $y_c$. Defining $K_m=(5-6m)(10-9m)$, the derivative of the squared curvature width with respect to $y_c$ has the sign of $-[4m(1-f_c)+K_m(4+f_c)]$.
For $0\leq m<1/2$, the bracket is positive since $K_m>0$ and $0<f_c<1$.
For $m=-p<0$, we use
\begin{equation}\label{eq:display018}
K_m=50+105p+54p^2>p,
\end{equation}
so that the bracket remains positive. The torsion contribution thus competes with scalar backreaction, narrowing the local maximum at fixed scalar amplitude.

To illustrate both effects on the entire profile, we solve Eqs.~\eqref{profTnorm} and \eqref{profTnorm_y} for $s$ and $y$, determining $q_c$ from Eq.~\eqref{qcT} for each choice of $f_c$, $m$ and $y_c$. In contrast to Fig.~\ref{fig:profile}, where the profiles share the same peak position, here we measure the number of e-folds relative to the maximum of the cubic metric solution, $N_{c,0}=\ln(2a_{\rm eq}/3)$. This common origin is necessary to display the displacement of the individual maxima, since $N-N_c$ would place all of them at zero. The case $y_c=0$ is obtained directly from Eq.~\eqref{profile}, rather than by dividing by a vanishing torsion fraction.

\begin{figure}[htbp]
\centering
\includegraphics[width=.76\linewidth]{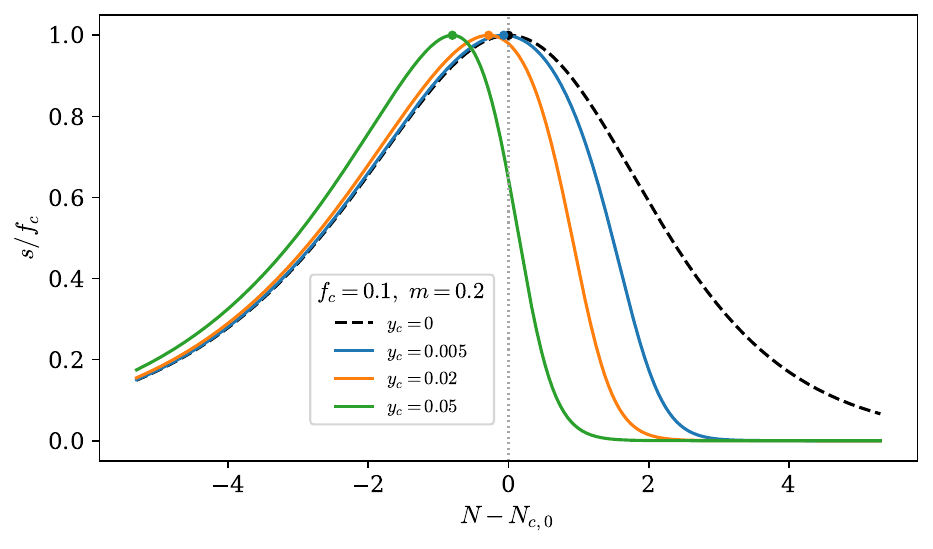}
\caption{Normalized cubic Galileon energy fraction on the $r=0$ boundary for different values of the torsion fraction at the maximum, $y_c$, with $f_c=0.1$ and $m=0.2$. The dashed curve is the cubic metric solution and the dotted vertical line marks its maximum. The dots indicate the peak positions obtained from Eq.~\eqref{qcT}. The horizontal coordinate is measured relative to the common origin $N_{c,0}=\ln(2a_{\rm eq}/3)$.}
\label{fig:torsion_peak_profile}
\end{figure}

Figure~\ref{fig:torsion_peak_profile} shows that increasing $y_c$ at fixed $f_c$ and $m$ shifts the primordial maximum towards smaller scale factors and reduces its curvature width, in accordance with Eqs.~\eqref{qcT} and \eqref{widthT}, respectively. In addition, the post-maximum decline becomes steeper in the examples shown, as the torsion contribution grows and alters the expansion rate. The comparison with Fig.~\ref{fig:profile} distinguishes the effect of scalar backreaction, which broadens the episode without shifting its maximum in the metric limit, from that of the torsion correction. The curves illustrate the cubic-boundary solutions at fixed peak amplitude; varying $y_c$ in this comparison does not in general keep the conserved scalar charge fixed. Nor are the chosen values intended to represent cosmological trajectories normalized to the present epoch. Whether the torsion-induced changes are appreciable on such trajectories is a separate question that we address below.

\section{Peak shifts and de Sitter normalization}
\label{sec:desitter-normalization}
\subsection{Canonical shift of the peak}
We now investigate the effect of the canonical kinetic term
on the position of the primordial maximum. For $r\ne0$, the
scalar energy fraction $\Om_\phi=s(1-r/2)$ depends on both
$s$ and $r$, so that its maximum no longer necessarily
coincides with that of $s$. Differentiating $\Om_\phi$ with
respect to $N$ and using Eqs.~\eqref{aut} and
\eqref{currenthd}, we obtain
\begin{align}
\Om_\phi'&=s[(3-r)d-(1-r)h]\\
&=-\frac{s}{2-r}[3(3-r)(1-r)+P(r)h],\qquad P(r)=(2-r)^2+1.
\end{align}
At a stationary point, the background derivatives are therefore
\begin{equation}\label{hcr}h_c=-\frac{3(3-r_c)(1-r_c)}{P(r_c)},\qquad d_c=-\frac{3(1-r_c)^2}{P(r_c)}.\end{equation}
In applying these relations one must distinguish the primordial maximum from the minimum which may occur as the solution approaches the tracker, since both satisfy the same first-derivative condition. With $f_c=\Om_{\phi,c}$, the exact radiation fraction is
\begin{equation}\label{rcpeak}
\Om_{r,c}=-2(1-my_c)h_c-3+3y_c+\frac{2f_c}{2-r_c}\left(\frac{3r_c}{2}+d_c\right).
\end{equation}
Since matter and radiation are separately conserved, their density ratio at the stationary point fixes its position relative to equality. Using the Friedmann constraint, we obtain
\begin{equation}\label{eq:display019}
 q_c=\frac{a_c}{a_{\rm eq}}=\frac{\Om_{m,c}}{\Om_{r,c}}
 =\frac{1-f_c-y_c}{\Om_{r,c}}-1.
\end{equation}
For a primordial maximum in the cubic-dominated regime, expansion of Eq.~\eqref{hcr} to first order in $r_c$ gives
\begin{equation}\label{eq:display020}
 h_c=-\frac95+\frac{24}{25}r_c+O(r_c^2),\qquad
 d_c=-\frac35+\frac{18}{25}r_c+O(r_c^2).
\end{equation}
Inserting these expressions into Eq.~\eqref{rcpeak} and expanding the density ratio to first order in $r_c$ and $y_c$, we finally obtain
\begin{equation}\label{shift}
q_c=\frac23+\frac{16}{3}r_c-\frac{10(1-m)}{1-f_c}y_c+O(r_c^2,r_cy_c,y_c^2).
\end{equation}
The opposite signs of the two corrections have a simple origin. The canonical term enters the shift current and changes the dilution law of the Galileon itself, thereby delaying the maximum. The torsion contribution changes the expansion rate at which a given mixture of matter and radiation evolves and advances the maximum.

To isolate the canonical correction, we set $y=0$ and fix the
peak amplitude to $f_c=0.1$. For each value of $r_c$, we
determine the peak position from Eqs.~\eqref{hcr},
\eqref{rcpeak} and \eqref{eq:display019} without expanding
in $r_c$. The full scalar fraction is then reconstructed
from the conserved charge~\eqref{Jalg}, the invariant
\eqref{inv} and the algebraic Friedmann equation~\eqref{alg}.
The corresponding peak-normalized relations are given in
Appendix~B of the Supplemental Material. We use the same
reference point $N_{c,0}=\ln(2a_{\rm eq}/3)$ as in
Fig.~\ref{fig:torsion_peak_profile}, so that the displacements
of the maxima can be directly compared.

\begin{figure}[htbp]
\centering
\includegraphics[width=\linewidth]{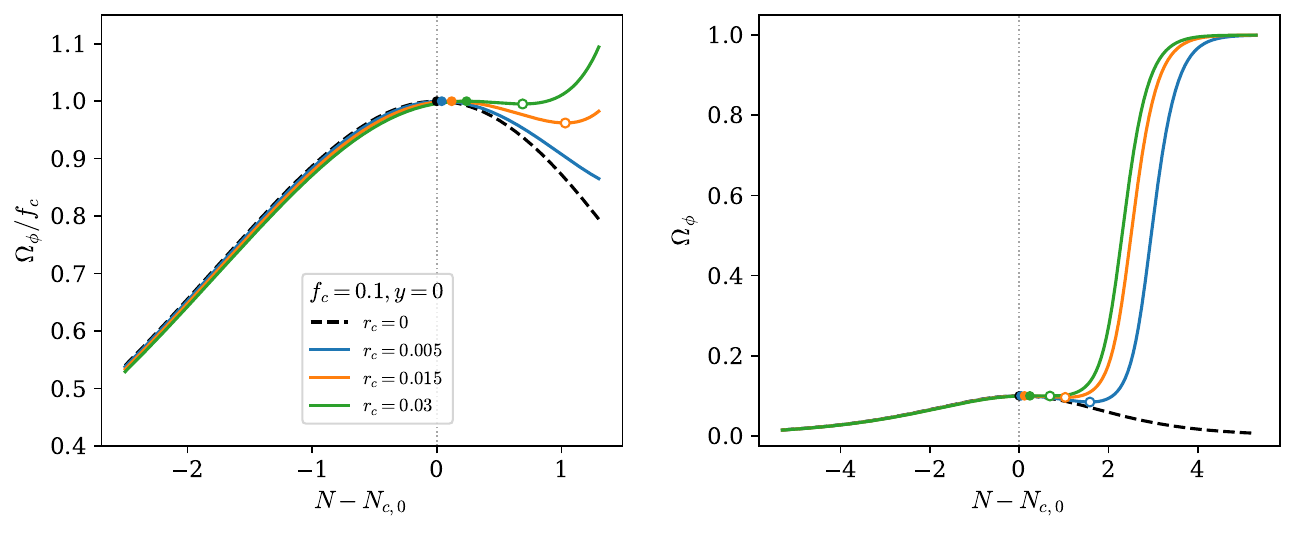}
\caption{Effect of the canonical kinetic term on the
evolution of the Galileon energy fraction at fixed
$f_c=0.1$ in the absence of torsion corrections ($y=0$).
The left panel illustrates the displacement and broadening
of the primordial maximum, while the right panel shows
the subsequent evolution towards the de Sitter attractor.
Filled and open circles denote local maxima and minima,
respectively. The dashed curve corresponds to the exact
cubic boundary $r=0$. The relatively large values of
$r_c$ are chosen to illustrate the canonical correction
rather than to represent observationally viable
cosmological trajectories.}
\label{fig:canonical_peak_profile}
\end{figure}

In the examples shown in Fig.~\ref{fig:canonical_peak_profile},
the magnitude of the negative curvature at the primordial
maximum decreases as $r_c$ increases, and the maximum is
displaced towards later times. The canonical correction
therefore broadens the peak in these examples, in contrast
to the narrowing induced by positive torsion in
Fig.~\ref{fig:torsion_peak_profile}. The extended evolution
in the right panel also distinguishes a local primordial
maximum from a global maximum: after an initial decrease,
the scalar fraction reaches a minimum and grows again as
the solution approaches the tracker $r=1$. On the purely
metric branch considered here, its asymptotic de Sitter
value is $\Om_\phi=1$, whereas the exact cubic boundary
continues to dilute after matter--radiation equality.
Increasing $r_c$ in these examples moves the subsequent
minimum closer to the primordial maximum and reduces the
depth of the intervening decline. The trajectories are
compared at equal peak amplitudes, not at fixed conserved
charge or fixed late-time expansion scale. In particular,
the rapid onset of scalar domination for the chosen
values of $r_c$ should not be interpreted as a realistic
late-time cosmology.

To decide which of the canonical and torsion corrections
prevails in a cosmologically normalized trajectory, we
must relate their values at the peak to the parameters
of a single cosmological solution.

\subsection{Late-time parametrization}
For this purpose it is convenient to specify the expansion scale and the relative contributions of the two sectors in the asymptotic future. A nontrivial de Sitter solution has $H=H_d>0$, $u=u_d\neq0$ and $J=0$. Hence $r_d=1$. The converse need not hold, since the tracker condition of Sec.~2 fixes the product $Hu$ and allows $H$ to vary with time. Let $\alpha=\Om_{\phi,d}$ denote the scalar fraction of this solution. Then
\begin{equation}\label{ds} s_d=2\alpha,\qquad y_d=1-\alpha,\qquad H_{\rm G}^4=2\alpha H_d^4.\end{equation}
We take $0<\alpha<1$ in the ordinary power-law sector. The action parameters may be reconstructed as
\begin{equation}\label{lagr}c_2^2=-\frac{c_1^3}{54\alpha H_d^4},\qquad \kappa=\frac{1-\alpha}{1-2m}(6H_d^2)^{1-m}.
\end{equation}
The overall field normalization may be chosen so that $c_1=-1$ for a dimensionless scalar. The sign of $c_2$ then fixes the corresponding orientation of the rolling field. In our conventions,
\begin{equation}\label{eq:display021}
[c_2]=M^{-2},\qquad [\kappa]=M^{2(1-m)}
\end{equation}
for a dimensionless scalar and natural units.

We now use the asymptotic Hubble parameter $H_d$ to introduce the dimensionless quantities
\begin{equation}\label{eq:display022}
 E=\frac{H}{H_d},\qquad \gamma=\frac{C_J}{H_d},\qquad
 \widehat\Om_I=\frac{\rho_{I0}}{3\Mp^2 H_d^2},\qquad I=m,r.
\end{equation}
Although the densities in the numerators are evaluated at the present epoch, the reference density in the denominator is that of the future de Sitter solution. With this normalization the algebraic background equation becomes
\begin{align}\label{enorm}
1&=\frac{\widehat\Om_ma^{-3}+\widehat\Om_ra^{-4}}{E^2}+\frac{\alpha(2-r)}{r^3E^4}+(1-\alpha)E^{-2(1-m)},\\
r&=\frac{2}{1+\sqrt{1+4E/(\gamma a^3)}}.
\end{align}
In this form, the charge, physical densities and future energy partition define the entire expansion history. With the present scale factor set to unity, the model gives $H_0=H_d E(1)$.

\subsection{Hierarchy of primordial corrections}
We now examine how the normalization of the asymptotic
de Sitter solution constrains the canonical and torsion
contributions at the primordial maximum. For fixed
$m$, $\alpha$, $f_c$ and $E_c=H_c/H_d$, the primordial
parameters $r_c$ and $y_c$ are no longer independent.
At the maximum, Eqs.~\eqref{inv} and \eqref{ds} imply
\begin{equation}\label{hier}
\frac{r_c^3}{2-r_c}=\frac{\alpha}{f_cE_c^4},\qquad y_c=(1-\alpha)E_c^{-2(1-m)},\qquad E_c=H_c/H_d.
\end{equation}
For $E_c\gg1$ and fixed nonzero $\alpha$ and $f_c$, it is convenient to introduce the small parameter
\begin{equation}\label{eq:display023}
\epsilon_c=\left(\frac{2\alpha}{f_c}\right)^{1/3}E_c^{-4/3}.
\end{equation}
Solving the first relation in Eq.~\eqref{hier} iteratively yields
\begin{equation}\label{eq:display024}
r_c=\epsilon_c-\frac{\epsilon_c^2}{6}+O(\epsilon_c^3).
\end{equation}
The relative importance of the two corrections is therefore determined by
\begin{equation}\label{ratio}
\frac{y_c}{r_c}\simeq(1-\alpha)\left(\frac{f_c}{2\alpha}\right)^{1/3}E_c^{2(m-1/3)}.
\end{equation}
The canonical correction decays more slowly with $E_c$
for $m<1/3$, whereas the torsion correction dominates
asymptotically for $m>1/3$. At $m=1/3$, both exhibit
the same scaling. Substituting Eq.~\eqref{hier}
into Eq.~\eqref{shift}, we obtain
\begin{equation}\label{shiftnorm}
q_c=\frac23+\frac{16}{3}\left(\frac{2\alpha}{f_c}\right)^{1/3}E_c^{-4/3}-\frac{10(1-m)(1-\alpha)}{1-f_c}E_c^{-2(1-m)}+\cdots .
\end{equation}
Both shifts vanish as $E_c\to\infty$ for fixed $m<1/2$,
with $y_c<(1-\alpha)/E_c$. The late-time normalization
thus strongly suppresses the primordial deformation,
even when the torsion correction dominates over the
canonical one for $1/3<m<1/2$. At finite $E_c$, however,
their relative magnitude also depends on the coefficients
in Eq.~\eqref{shiftnorm}, as illustrated in Sec.~\ref{ex39}.
The two contributions in Eq.~\eqref{shift} cancel to
first order when
\begin{equation}\label{balance13}
 \frac{y_c}{r_c}=\frac{8(1-f_c)}{15(1-m)}.
\end{equation}
This condition depends on the chosen cosmological parameters
and is not necessarily satisfied at $m=1/3$, where the two
corrections merely share the same asymptotic scaling.

\begin{figure}[htbp]\centering\includegraphics[width=.76\linewidth]{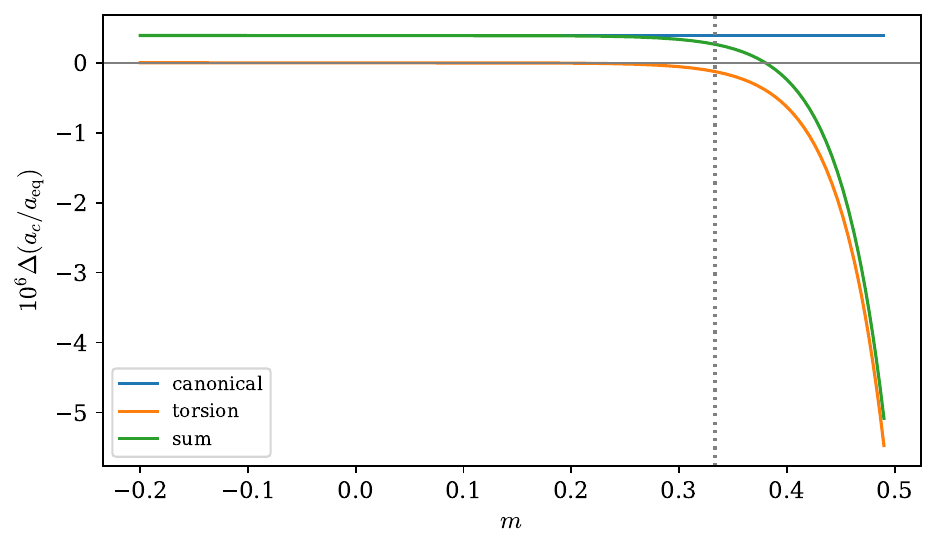}\caption{Leading-order shifts of the maximum relative to $a_c/a_{\rm eq}=2/3$, evaluated at $f_c=0.1$, $\alpha=0.5$ and $E_c=4\times10^5$. The vertical dotted line marks the asymptotic crossover $m=1/3$. The cancellation at finite $E_c$ depends on the chosen parameters. Both corrections remain small in absolute value.}\label{fig:shift}\end{figure}
For the normalization adopted in Fig.~\ref{fig:shift},
the canonical displacement is of order $4\times10^{-7}$,
while the torsion displacement reaches a few parts in
$10^6$ as $m$ approaches $1/2$. Observable effects are
therefore more likely to arise from cosmological
perturbations than from the peak displacement.
However, owing to the factor $1/(1-2m)$ in
Eq.~\eqref{FT}, a small $y_c$ does not necessarily
imply a small deviation of $F_c$ from unity near $m=1/2$.

\section{Global approach to the de Sitter attractor}
We now establish the existence and uniqueness of the nontrivial
de Sitter attractor reached by the selected charged branch.
The solution with $u=0$ belongs to a distinct branch and is
not covered by this argument. For fixed action parameters,
the de Sitter condition on the rolling branch reads
\begin{equation}\label{dsroot}
1=\frac{H_{\rm G}^4}{2H_d^4}
+\kappa(1-2m)(6H_d^2)^{m-1}.
\end{equation}
The right-hand side decreases continuously from infinity
to zero, ensuring a unique positive solution. At finite
$a$, the positivity of the fluid densities and the condition
$(2-r)/r^3>1$ in Eq.~\eqref{alg} imply $H(a)>H_d$.
Since $H$ decreases monotonically according to
Eq.~\eqref{hd}, it converges to a finite limit
$H_\infty\geq H_d$. Charge conservation implies $r\to1$
as $a\to\infty$, while the ordinary fluids vanish.
Equation~\eqref{alg} then reduces to Eq.~\eqref{dsroot},
whose uniqueness requires $H_\infty=H_d$.

Having established convergence along the selected
homogeneous branch, we examine the approach to de Sitter
by writing $r=1-\delta$ and $E=1+\varepsilon$.
Expanding the conserved-current relation near the
asymptotic solution gives
\begin{equation}\label{eq:display025}
\delta=\gamma^{-1}a^{-3}+O(a^{-6}).
\end{equation}
The Galileon fraction depends on both deviations, while the torsion fraction depends on the expansion rate alone. Expanding about their de Sitter values gives
\begin{align}
\Om_\phi&=\alpha(1+4\delta-4\varepsilon)+O(a^{-6}),\\
y&=(1-\alpha)[1-2(1-m)\varepsilon]+O(a^{-6}).
\end{align}
Substitution into Eq.~\eqref{enorm} yields
\begin{equation}\label{relax}
E=1+\frac{(\widehat\Om_m+4\alpha/\gamma)a^{-3}+\widehat\Om_ra^{-4}}{D_d}+O(a^{-6}),\qquad D_d=4\alpha+2(1-m)(1-\alpha)>0.
\end{equation}
Although the current vanishes asymptotically, its normalization
contributes to the leading correction to the Hubble rate.
Since the charge and matter contributions both scale as
$a^{-3}$, they are degenerate at this order in the background
evolution, but need not exhibit the same clustering properties.
While the total equation of state approaches $-1$ from
above ($h<0$), the scalar fraction may approach $\alpha$
from either side:
\begin{equation}
\Om_\phi-\alpha=\frac{4\alpha}{D_d}
\left[
\left(\frac{2(1-m)(1-\alpha)}{\gamma}
-\widehat\Om_m\right)a^{-3}
-\widehat\Om_ra^{-4}
\right]+O(a^{-6}).
\end{equation}
The direction of convergence is determined by the sign
of the leading nonvanishing correction.

The autonomous system appears to admit a continuous family of
de Sitter fixed points $(1,2\alpha,1-\alpha,0)$ in the variables
$(r,s,y,\Om_r)$. For a fixed action, however, Eqs.~\eqref{vars}
and \eqref{inv} impose the invariant
\begin{equation}\label{leaf} y=y_{\rm G}(r^3s)^{(1-m)/2},
\end{equation}
where $y_{\rm G}\equiv y(H_{\rm G})$ fixes the normalization of the torsion fraction. This definition does not require the cosmological trajectory to reach $H=H_{\rm G}$. At the de Sitter fixed point, Eq.~\eqref{leaf} reduces to
\begin{equation}\label{eq:display026}
1-\alpha=y_{\rm G}(2\alpha)^{(1-m)/2}.
\end{equation}
For $0<\alpha<1$, the left-hand side decreases strictly from unity to zero while the right-hand side increases from zero to a positive value, so the solution is unique. Moving along the apparent family at fixed $m$ changes $y_{\rm G}$ and hence the parameters of the theory. At fixed $y_{\rm G}$, the independent deviations $1-r$, $\Om_m$ and $\Om_r$ obey, at linear order, relaxation exponents $-3,-3,-4$. The zero eigenvalue of the extended system is a consequence of the parameter redundancy. Equation~\eqref{relax} gives a direct background interpretation of these exponents.
\section{Linear perturbations and stability}\label{sec:stable}
\subsection{Tetrad and gauge choice}\label{sec:tetrad}
We formulate the perturbations in terms of the tetrad,
retaining its Lorentz components because they can modify
the torsion scalar without affecting the metric when the
spin connection is held fixed. For the Cartesian FLRW
background, we adopt the Weitzenb\"ock gauge, in which
the inertial spin connection vanishes. Its field equations
are equivalent to the antisymmetric part of the tetrad
equations, which we retain without imposing any further
Lorentz gauge condition
\cite{Krsak2016,Chen2011,Golovnev2018,HeisenbergGauge2024}.

Throughout this section, Greek indices $\mu,\nu,\ldots$ refer to spacetime coordinates, while uppercase Latin indices $A,B,\ldots$ label the local Lorentz frame. Lowercase Latin indices $i,j,\ldots$ and $a,b,\ldots$ denote spatial coordinate and spatial frame indices, respectively. We parametrize the tetrad as
\begin{equation}\label{eq:display027}
e^A{}_{\mu}=\Lambda^A{}_BE^B{}_{\mu},
\end{equation}
where the reference tetrad $E$ is adapted to the Arnowitt--Deser--Misner (ADM) foliation,
\begin{equation}\label{adm-tetrad}
 E^A{}_{\mu}=\begin{pmatrix}\mathcal N&0\\ h^a{}_j\mathcal N^j&h^a{}_i\end{pmatrix},\qquad
 \Lambda=\exp\lambda,\qquad
 \lambda^A{}_B=\begin{pmatrix}0&\beta_b\\ \beta^a&\mathcal R^a{}_b\end{pmatrix},\quad \mathcal R_{ab}=-\mathcal R_{ba}.
\end{equation}
Before fixing the coordinate gauge, the sixteen tetrad components
decompose into six scalars, four transverse vectors and two tensor
polarizations. While ten components determine the metric, the
remaining six describe the Lorentz boosts and rotations, with the
latter giving rise to a pseudoscalar and a transverse pseudovector.
Which of these modes propagate is determined by the constraint
structure of the quadratic action.

The spatial metric and the covariant components of the shift vector are given by
\begin{equation}\label{eq:display028}
g_{ij}=\delta_{ab}h^a{}_ih^b{}_j,\qquad \mathcal N_i=g_{ij}\mathcal N^j.
\end{equation}
At first order, before choosing the coordinate gauges, the independent perturbations can be written as
\begin{align}
 \delta e^0{}_0&=n, &\delta e^0{}_i&=a\beta_i,\\
 \delta e^a{}_0&=\partial^a B+B^a+\beta^a,\\
 \delta e^a{}_i&=a\left[\zeta\delta^a_i+\partial^a\partial_i E
 +\tfrac12(\partial^a E_i+\partial_i E^a)+\tfrac12\gamma^a{}_i+\mathcal R^a{}_i\right].
\end{align}
The transverse vectors $B_i,E_i$ and the transverse traceless tensor $\gamma_{ij}$ describe the vector and tensor metric perturbations. The Lorentz matrix changes the orthonormal frame while preserving the metric. Its generator contains three boosts $\beta_i$, which mix the temporal and spatial frame directions, and three spatial rotations encoded in the antisymmetric matrix $\mathcal R_{ij}$. On FLRW, we decompose the boost into a longitudinal scalar and a transverse vector, and the axial vector dual to $\mathcal R_{ij}$ into a longitudinal pseudoscalar and a transverse axial vector,
\begin{equation}\label{lor-dec}
 \beta_i=\partial_i\chi+\chi_i,\qquad
 \mathcal R_{ij}=\epsilon_{ijk}(\partial_k\sigma+\sigma_k),\qquad
 \partial_i\chi_i=\partial_i\sigma_i=0.
\end{equation}
The cancellation of the Lorentz variables in the metric follows, for example, from the mixed component
\begin{equation}\label{eq:display029}
\delta g_{0i}=a(\partial_iB+B_i).
\end{equation}
The boost contributions cancel between the temporal and spatial legs of the tetrad, just as the rotation cancels in $\delta g_{ij}$.

We now choose the scalar unitary gauge $\delta\phi=0$ (requiring $u\ne0$) and fix the scalar and vector spatial shear to zero. The nonlinear completion used in the quadratic expansion is
\begin{equation}\label{admshift}
 \mathcal N=1+n,\qquad \mathcal N_i=\partial_i\psi+aS_i,\qquad
 h^a{}_i=ae^\zeta(e^{\gamma/2})^a{}_i,
 \quad \partial_iS_i=\partial_i\gamma_{ij}=\gamma_{ii}=0.
\end{equation}
Since the Lorentz transformation satisfies $\det\Lambda=1$ and $\gamma_{ij}$ is traceless, the tetrad determinant reduces to
\begin{equation}\label{eq:display030}
e=a^3(1+n)e^{3\zeta}.
\end{equation}
We consider only inhomogeneous modes ($k\ne0$), since the homogeneous mode requires a separate gauge treatment.

\subsection{Torsion and Lorentz components}
To isolate the Lorentz contribution to the action, we compare the torsion scalars of the two tetrads in Eq.~\eqref{eq:display027}. In the Weitzenb\"ock gauge, the torsion tensor is defined by
\begin{equation}\label{torsiondef}
 T^\rho{}_{\mu\nu}=e_A{}^\rho(\partial_\mu e^A{}_\nu-\partial_\nu e^A{}_\mu).
\end{equation}
Contracting its first two indices, we obtain the torsion vector
\begin{equation}\label{Vdef}
 V_\mu\equiv T^\nu{}_{\nu\mu}
 =e_A{}^\nu(\partial_\nu e^A{}_\mu-\partial_\mu e^A{}_\nu).
\end{equation}
To isolate the derivatives of the local Lorentz transformation, we introduce the matrix
\begin{equation}\label{eq:display031}
 \Omega_\mu=\Lambda^{-1}\partial_\mu\Lambda,
\end{equation}
whose components are
\begin{equation}\label{LorentzOmega}
 \Omega_\mu{}^A{}_B=(\Lambda^{-1})^A{}_C\,\partial_\mu\Lambda^C{}_B.
\end{equation}
Differentiating the Lorentz condition gives
\begin{equation}
 \partial_\mu(\Lambda^T\eta\Lambda)=0
 \quad\Longrightarrow\quad
 \Omega_\mu^T\eta+\eta\Omega_\mu=0.
\end{equation}
Lowering the first Lorentz index therefore yields
\begin{equation}\label{lorentztrace}
 \Omega_{\mu AB}\equiv\eta_{AC}\Omega_\mu{}^C{}_B=-\Omega_{\mu BA},
 \qquad \Omega_\mu{}^A{}_A=0.
\end{equation}
The vanishing trace will be used in Appendix~C of the Supplemental Material when contracting the torsion tensor. Since $\Lambda$ does not change the metric, the identity $R=-T+2\nabla_\mu V^\mu$ gives
\begin{align}
 T[e]-T[E]&=\frac2e\partial_\mu(e\Delta V^\mu),\\
 \Delta V^\mu&=E_A{}^\nu E^{B\mu}\Omega_\nu{}^A{}_B,\qquad
 \Omega_\mu=\partial_\mu\lambda+\tfrac12[\partial_\mu\lambda,\lambda]+O(3).
\end{align}
We expand the torsion scalar and the tetrad determinant to second order,
\begin{equation}\label{eq:display032}
 T=\bar T+T^{(1)}+T^{(2)},\qquad e=a^3(1+e_1+e_2),
\end{equation}
where
\begin{equation}\label{eq:display033}
e_1=n+3\zeta,\qquad e_2=3n\zeta+9\zeta^2/2.
\end{equation}
The Taylor expansion of the gravitational action then gives
\begin{equation}\label{directquad}
 S_g^{(2)}=-\frac{\Mp^2}{2}\int\dd^4x\,a^3
 \left[f(\bar T)e_2+Fe_1T^{(1)}+FT^{(2)}+\tfrac12 f_{TT}(T^{(1)})^2\right].
\end{equation}
To evaluate its terms, we write $b=\Delta\psi/a^2$ and use the first-order torsion perturbation
\begin{subequations}\label{torsion-components}
\begin{equation}\label{deltaT}
 T^{(1)}=12H(\dot\zeta-Hn)-4Hb-\frac{4H}{a}\Delta\chi.
\end{equation}
At second order, the torsion perturbation receives contributions from both the reference tetrad and the Lorentz transformation. Expanding the inverse tetrad determinant in the exact divergence identity, as detailed in Appendix~C.1 of the Supplemental Material, gives
\begin{equation}\label{torsion-second}
 T^{(2)}=T_E^{(2)}+2a^{-3}\partial_\mu(e\Delta V^\mu)^{(2)}-e_1\Delta T_{\rm Lor}^{(1)},
 \qquad \Delta T_{\rm Lor}^{(1)}=-4H\partial_i\beta_i/a .
\end{equation}
Here $\Delta T_{\rm Lor}^{(1)}$ denotes the difference between the linear torsions of $e$ and $E$. Appendix~C.2 of the Supplemental Material gives,
\begin{align}
  T_E^{(2)}={}&6\dot\zeta^2-4\dot\zeta b-24Hn\dot\zeta+8Hnb+18H^2n^2-4Hb_2\notag\\
 &+a^{-4}[(\Delta\psi)^2-(\partial_i\partial_j\psi)^2]
 -2a^{-2}(\partial_i\zeta)^2-4a^{-2}\partial_i n\,\partial_i\zeta, \\
 b_2={}&a^{-2}(\partial_i\zeta\,\partial_i\psi-2\zeta\Delta\psi).
\end{align}
The explicit Lorentz contributions to Eq.~\eqref{torsion-second}
follow from the inverse-tetrad expansion in Appendix~C.1 of the
Supplemental Material,
\begin{align}
(e\Delta V^0)^{(2)}
={}&-a^2\left[
2\zeta\partial_i\beta_i
-\frac12\gamma_{ij}\partial_i\beta_j
+\frac12(\partial_i\mathcal R_{ij})\beta_j
-\frac12\mathcal R_{ij}\partial_i\beta_j
\right],
\label{lorentz-current-time}\\
(e\Delta V^i)^{(2)}
={}&a^2\left[
2\zeta\dot\beta_i
-\frac12\gamma_{ij}\dot\beta_j
+\frac12(\dot{\mathcal R}_{ij}\beta_j
-\mathcal R_{ij}\dot\beta_j)
\right]
\notag\\
&+a^2\left(
\mathcal N_{(1)}^i\partial_j\beta_j
-\mathcal N_{(1)}^j\partial_j\beta_i
\right)
\notag\\
&+a\left[
(n+\zeta)\partial_j\mathcal R_{ji}
-\frac12\gamma_{jk}\partial_j\mathcal R_{ki}
-\frac12\gamma_{ik}\partial_j\mathcal R_{jk}
\right]
\notag\\
&+\frac{a}{2}\left[
(\partial_j\beta_j)\beta_i
-\beta_j\partial_j\beta_i
+(\partial_j\mathcal R_{jk})\mathcal R_{ki}
-\mathcal R_{jk}\partial_j\mathcal R_{ki}
\right].
\label{lorentz-current-space}
\end{align}
Here $\mathcal N_{(1)}^i=a^{-2}\partial^i\psi+S^i/a$.
Since the background $F$ depends only on time, the spatial
divergence of $(e\Delta V^i)^{(2)}$ contributes a boundary term
to the quadratic gravitational action.
\end{subequations}
For nonlinear $f$ it is convenient to introduce $p=\delta F$ through the Legendre representation
\begin{equation}\label{eq:display034}
-f(T)=-FT+\mathcal U(F),\qquad \mathcal U=FT-f,\qquad \mathcal U_F=T.
\end{equation}
Varying the quadratic combination $-pT^{(1)}+p^2/(2f_{TT})$ with respect to $p$ gives $p=f_{TT}T^{(1)}$, which recovers the last term of Eq.~\eqref{directquad} with its overall minus sign. To isolate the Lorentz contribution while retaining $F$ as an auxiliary field, use $R=-T+2\nabla_\mu V^\mu$ and integrate the divergence by parts. The product rule gives
\begin{equation}\label{eq:display035}
-eFT=eFR-2F\partial_\mu(eV^\mu)
=eFR+2e V^\mu\partial_\mu F-2\partial_\mu(eFV^\mu).
\end{equation}
The last term is a boundary contribution. The metric and $e$ are unchanged by $\Lambda$, so the $eFR$ and $e\mathcal U$ terms are common to the two tetrads. Their action difference is therefore $\Mp^2\int\dd^4x\,e\Delta V^\mu\partial_\mu F$. Its quadratic integrand, divided by $\Mp^2$, consists of $\dot F(e\Delta V^0)^{(2)}$, $\dot p(e\Delta V^0)^{(1)}$ and $\partial_i p(e\Delta V^i)^{(1)}$. As derived in Appendix~C of the Supplemental Material, the latter two combine under spatial integration into $-a^2\partial_t(p\partial_i\beta_i)$. Time integration yields $2Ha^2p\partial_i\beta_i$. The first term gives $-2a^2\dot F\zeta\partial_i\beta_i$ and, after spatial integration by parts, $a^2\dot F\mathcal R_{ij}\partial_i\beta_j$. Inserting Eq.~\eqref{lor-dec} thus yields
\begin{equation}\label{boost}
 S_{\rm Lor}^{(2)}=\Mp^2\int\dd^4x\,a^2
 \left[2(Hp-\dot F\zeta)\Delta\chi+\dot F\,\bm\sigma\cdot(\bm\nabla\times\bm\chi)\right].
\end{equation}
As detailed in Appendix~C of the Supplemental Material, the longitudinal rotation drops out after spatial integration by parts, whereas the transverse rotation remains coupled to the transverse boost through the last term of Eq.~\eqref{boost}.

\subsection{Matter and radiation}
Since the primordial Galileon maximum occurs near
matter--radiation equality, we retain the perturbations
of both fluids. We adopt the Schutz--Sorkin variational
formulation \cite{Schutz1970,SchutzSorkin1977,Brown1993},
which keeps particle conservation explicit and facilitates
the elimination of velocity perturbations from the action.
Its application to cosmological perturbations in general
relativity is discussed in Ref.~\cite{DeFeliceGerardSuyama2010}.
Here radiation is treated as an ideal fluid, without a
Boltzmann hierarchy or anisotropic stress.

An advantage of keeping the particle current independent of the velocity potentials is that the pressureless limit can be taken without dividing by the sound speed. Moreover, the longitudinal and transverse parts of the current allow us to distinguish density fluctuations from vortical motion. We follow the treatment of the fluid sector in generalized Proca theories by De Felice \textit{et al.}~\cite{ProcaFluid2016,ProcaEffective2016} and in scalar--tensor cosmology by Kase and Tsujikawa \cite{KaseCoupled2020,KaseGeneral2020}. In our case both fluids are minimally coupled and separately conserved. For each barotropic component we write
\begin{equation}\label{schutzaction}
 S_I=-\int\dd^4x\,[e\rho_I(\mathfrak n_I)+J_I^\mu(\partial_\mu\ell_I+\mathcal A_{Ii}\partial_\mu\mathcal B_I^i)],\qquad
 \mathfrak n_I=\frac{\sqrt{-g_{\mu\nu}J_I^\mu J_I^\nu}}e .
\end{equation}
Here $\mathfrak n_I$ is the proper particle number density of fluid $I$, measured in its local rest frame. The index $I=m,r$ labels matter and radiation, respectively, with no sum over $I$ in Eq.~\eqref{schutzaction}. The scalar velocity potential $\ell_I$ acts as a Lagrange multiplier enforcing particle number conservation, while the three pairs of Clebsch potentials $(\mathcal A_{Ii},\mathcal B_I^i)$ allow for vortical motion. The repeated internal index $i$ is summed from 1 to 3. The current $J_I^\mu$ is a vector density of weight one constructed from $\mathfrak n_I$ and the four-velocity $u_I^\mu$,
\begin{equation}\label{denscurrent}
 J_I^\mu=e\,\mathfrak n_I u_I^\mu,\qquad
 g_{\mu\nu}u_I^\mu u_I^\nu=-1.
\end{equation}
Varying Eq.~\eqref{schutzaction} with respect to $\ell_I$
yields particle number conservation, which on the homogeneous
background reduces to
\begin{equation}\label{particlecons}
 \begin{aligned}
 \partial_\mu J_I^\mu&=0, &\bar J_I^\mu&=(\bar J_I,0,0,0),\\
 \bar J_I&=a^3\bar{\mathfrak n}_I, &\dot{\bar J}_I&=0.
 \end{aligned}
\end{equation}
For each barotropic fluid, we define the chemical potential
$\mu_I$, the enthalpy density $W_I$ and the adiabatic sound
speed $c_I$, with derivatives evaluated at the background
number density,
\begin{equation}\label{eq:display036}
\mu_I=\rho_{I,\mathfrak n_I},\qquad W_I=\rho_I+P_I=\bar{\mathfrak n}_I\mu_I,\qquad c_I^2=\frac{\bar{\mathfrak n}_I\rho_{I,\mathfrak n_I\mathfrak n_I}}{\mu_I}.
\end{equation}
Here $P_I=\bar{\mathfrak n}_I\mu_I-\rho_I$ is the pressure of fluid $I$.
Since $\bar J_I$ is conserved by virtue of Eq.~\eqref{particlecons}, we use it to normalize both the temporal and spatial perturbations when decomposing the particle current about its background value,
\begin{equation}\label{currentdef}
 J_I^\mu=\bar J_I^\mu+\delta J_I^\mu,\qquad
 \mathcal D_I\equiv\frac{\delta J_I^0}{\bar J_I},\qquad
 w_I^i\equiv\frac{\delta J_I^i}{\bar J_I}.
\end{equation}
The temporal and spatial components then read
\begin{equation}\label{eq:display037}
J_I^0=\bar J_I(1+\mathcal D_I),\qquad J_I^i=\bar J_I w_I^i.
\end{equation}
The perturbation $\mathcal D_I$ describes the fractional
variation of the temporal densitized current. Accounting
for the perturbed spatial volume element gives the first-order
proper number density perturbation, as derived in Appendix~D
of the Supplemental Material,
\begin{equation}\label{eq:display038}
\delta_I\equiv\frac{\delta^{(1)}\mathfrak n_I}{\bar{\mathfrak n}_I}=\mathcal D_I-3\zeta,\qquad \delta\rho_I=W_I\delta_I.
\end{equation}
This agrees with Eqs.~(3.6)--(3.8) of Ref.~\cite{KaseGeneral2020}
for $E=0$ and $\delta J_I/\mathcal N_I=\mathcal D_I$.
In particular, $\delta_r=3\delta\rho_r/(4\rho_r)$.
For each nonzero Fourier mode, we decompose the spatial
current into longitudinal and transverse components,
\begin{equation}\label{currentLT}
 w_I^i=w_{I,L}^i+w_{I,T}^i,\qquad
 w_{I,L}^i=\frac{1}{a^2}\partial^i w_{I,L},\qquad
 \partial_iw_{I,T}^i=0.
\end{equation}
Here $w_{I,L}$ is the scalar potential of the longitudinal part of the normalized spatial current, while $w_{I,T}^i$ is its divergence-free transverse component associated with vortical motion. We raise and lower spatial indices on the perturbation amplitudes with $\delta^{ij}$ and $\delta_{ij}$, respectively.

We choose the background Clebsch potentials to label fluid
elements by their comoving coordinates, allowing the internal
indices to be identified with spatial indices,
\begin{align}
 \overline{\mathcal A}_{Ii}&=0,\qquad
 \overline{\mathcal B}_I^i=x^i,\\
 \mathcal A_{Ii}&=A_{Ii},\qquad
 \mathcal B_I^i=x^i+\delta B_I^i.
 \label{clebschchoice}
\end{align}
The corresponding decomposition into scalar and vector perturbations is
\begin{align}
 A_{Ii}&=\partial_i A_{I,L}+A_{Ii}^{T},&
 \partial^i A_{Ii}^{T}&=0,\label{ALTs}\\
 \delta B_I^i&=\partial^i\delta B_{I,L}+\delta B_{I,T}^i,&
 \partial_i\delta B_{I,T}^i&=0.\label{BLTs}
\end{align}
At linear order, the spatial momentum decomposes into scalar
and transverse parts. Absorbing $A_{I,L}$ into the scalar
velocity potential $v_I$, we adopt the irrotational representation
\begin{equation}
 A_{I,L}=0,\qquad \delta\ell_I=-\mu_I v_I.
\end{equation}
The longitudinal part of the fluid displacement then drops out of the scalar action. In integrating the term containing $\dot v_I$ by parts we use the background identity
\begin{equation}\label{eq:display039}
\frac{\dot\mu_I}{\mu_I}=-3Hc_I^2.
\end{equation}
Eliminating the longitudinal spatial currents yields the following scalar fluid action. The background terms that cancel in the total action are displayed in Appendix~D of the Supplemental Material:
\begin{equation}\label{fluids}
 S_{I,S}^{(2)}=\int\dd^4x\,a^3W_I\left[-(\dot\delta_I+3\dot\zeta)v_I-n\delta_I-\frac{c_I^2}{2}\delta_I^2-\frac{(\partial_iv_I)^2}{2a^2}+v_Ib\right].
\end{equation}
For a vortical perturbation the transverse current couples to the vector part of the shift. Raising the index of $\mathcal N_i$ in Eq.~\eqref{admshift} with the background inverse spatial metric gives, to first order,
\begin{equation}\label{shiftLT}
 \mathcal N^i=\mathcal N_L^i+\mathcal N_T^i,\qquad
 \mathcal N_L^i=\frac{\partial^i\psi}{a^2},\qquad
 \mathcal N_T^i=\frac{S^i}{a}.
\end{equation}
The transverse perturbation $\delta B_{I,T}^i$ describes the change in the fluid labels, while $A_{Ii}^{T}$ determines the transverse momentum per particle. Projecting the current action onto this sector as detailed in Appendix~D of the Supplemental Material, we obtain
\begin{equation}\label{fluidvec}
 S_{I,V}^{(2)}=\int\dd^4x\left[
 \frac{a^5W_I}{2}\delta_{ij}
 \left(w_{I,T}^i+\frac{S^i}{a}\right)
 \left(w_{I,T}^j+\frac{S^j}{a}\right)
 -\bar J_I A_{Ii}^T(\delta\dot B_{I,T}^i+w_{I,T}^i)\right].
\end{equation}
Varying the transverse current and the two Clebsch potentials independently gives, in the same order,
\begin{align}
 a^5W_I\left(w_{I,T i}+\frac{S_i}{a}\right)&=\bar J_I A_{Ii}^{T},
 \label{vectorcurrent}\\
 \delta\dot B_{I,T}^i+w_{I,T}^i&=0,\label{labeltransport}\\
 \frac{\dd}{\dd t}\left(\bar J_I A_{Ii}^{T}\right)&=0.
 \label{vortmom}
\end{align}
Since the background current is conserved, Eq.~\eqref{vortmom} implies that $A_{Ii}^{T}$ is constant along the unperturbed flow. Eliminating it by means of Eq.~\eqref{vectorcurrent}, we arrive at the conservation law
\begin{equation}\label{vortcons}
 \frac{\dd}{\dd t}\left[a^5W_I\left(w_{I,T i}+\frac{S_i}{a}\right)\right]=0.
\end{equation}
The corresponding transverse peculiar velocity measured by observers normal to the spatial hypersurfaces is
\begin{equation}
 V_{I,T i}=a w_{I,T i}+S_i,\qquad
 a^4 W_I V_{I,T i}=\bar J_I A_{Ii}^{T}.
\end{equation}
The spatial covariant component of the four-velocity perturbation is $\delta u_{Ii}=-\partial_i v_I+aV_{I,T i}$, which identifies $v_I$ as the potential of its longitudinal part.
The enthalpy densities of pressureless matter and ideal radiation dilute as $a^{-3}$ and $a^{-4}$, respectively. Thus, in the absence of momentum exchange and anisotropic stress,
\begin{equation}\label{vortscaling}
 V_{m,T i}\propto a^{-1},\qquad V_{r,T i}\propto a^0.
\end{equation}
The transverse velocity of dust decays, whereas that of ideal radiation remains constant. In particular, initial data with vanishing transverse momentum remain irrotational at linear order.

\subsection{Full quadratic action}
The lapse and shift couple the fluid, Galileon and tetrad
perturbations. We introduce two background combinations entering
the scalar constraints,
\begin{equation}\label{theta-sigma}
 \Theta=H(F-s/2),\qquad \Sigma=H^2(-3F+6s-3rs/2).
\end{equation}
After eliminating the spatial scalar fluid currents (Appendix~D
of the Supplemental Material), we combine the three sectors using
the background equations, keeping the lapse, shift and Lorentz
variables for independent variation. In particular, retaining
$p\dot\zeta$, $pn$ and $p^2$ at finite wavelength gives the
total quadratic action
\begin{align}\label{totalquad}
 S_{\rm tot}^{(2)}={}&\Mp^2\int\dd^4x\,a^3\bigg\{
 -3F\dot\zeta^2+\frac F{a^2}(\partial_i\zeta)^2+\Sigma n^2+6\Theta n\dot\zeta\notag\\
 &+2b(F\dot\zeta-\Theta n+Hp)-\frac{2F}{a^2}n\Delta\zeta
 -6Hp\dot\zeta+6H^2pn+\frac{p^2}{4f_{TT}}\notag\\
 &+\frac2a(Hp-\dot F\zeta)\Delta\chi+\frac{F}{4a^2}(\partial_iS_j)^2
 +\frac{\dot F}{a}\bm\sigma\cdot(\bm\nabla\times\bm\chi)\notag\\
 &+\frac F8\left[\dot\gamma_{ij}^2-\frac{(\partial_k\gamma_{ij})^2}{a^2}\right]\bigg\}
 +\sum_{I=m,r}(S_{I,S}^{(2)}+S_{I,V}^{(2)}).
\end{align}
The $n\zeta$ and $\zeta^2$ terms cancel upon including the matter
contributions and using the background equations, as shown in
Appendix~D of the Supplemental Material. Equation~\eqref{totalquad}
holds without a short-wavelength approximation on the chosen FLRW
branch and in the adopted gauges. For $f_{TT}=0$, the Legendre
transformation becomes noninvertible, and the quadratic action follows
directly from Eq.~\eqref{directquad}.

\subsection{Lorentz constraints and tensor modes}
We first consider the terms which depend on the scalar part of the Lorentz boost. Varying the action independently with respect to $\chi$ and to $p$ yields
\begin{align}
 \Delta(Hp-\dot F\zeta)&=0,\\
 -6H\dot\zeta+6H^2n+2Hb+\frac{p}{2f_{TT}}+\frac{2H}{a}\Delta\chi&=0.
\end{align}
For $k\ne0$, $H>0$ and $f_{TT}\ne0$, we obtain
\begin{equation}\label{eq:display040}
p=(\dot F/H)\zeta=f_{TT}T^{(1)},\qquad T^{(1)}=12\dot H\zeta.
\end{equation}
The first-order torsion perturbation introduced in Eq.~\eqref{deltaT} thus reduces to $12\dot H\zeta$ once the scalar boost and auxiliary-field equations are imposed. The auxiliary-field equation also fixes the Laplacian of the boost potential,
\begin{equation}\label{eq:boostlaplacian}
 \frac{\Delta\chi}{a}=3(\dot\zeta-Hn)-b-3\frac{\dot H}{H}\zeta.
\end{equation}
Turning now to the vector sector, we vary the quadratic action with respect to $\chi_i$ and $\sigma_i$, which leads to
\begin{equation}\label{eq:display041}
\dot F\bm\nabla\times\bm\chi=\dot F\bm\nabla\times\bm\sigma=0.
\end{equation}
For transverse modes with $k\ne0$ and $\dot F\ne0$, these equations constrain both Lorentz vectors to vanish. To determine the transverse component of the shift vector, we vary Eq.~\eqref{totalquad} with respect to $S_i$, including the contributions of both fluids in Eq.~\eqref{fluidvec}. The resulting momentum constraint takes the form
\begin{equation}\label{shiftvector}
 -\frac{\Mp^2aF}{2}\Delta S_i+a^3\sum_I W_I V_{I,T i}=0.
\end{equation}
At fixed nonzero comoving wavenumber the conservation law \eqref{vortcons} therefore implies
\begin{equation}
 a^2 F S_i=-\frac{2}{\Mp^2 k^2}\sum_I\bar J_I A_{Ii}^{T}.
\end{equation}
The time dependence of $F$ modifies the vector metric perturbations
despite the separate conservation of transverse momenta. When $\dot F=0$,
the transverse Lorentz constraints become identically satisfied, while
the longitudinal rotation contributes only a spatial divergence for
any $\dot F$. These quadratic results do not determine the number of
nonlinear degrees of freedom. In TEGR, $F$ is identically constant,
the Lorentz contribution reduces to a boundary term, and no auxiliary
field is required.

\par For the tensor sector, we adopt the exponential parametrization
\begin{equation}\label{eq:display042}
g_{ij}=a^2(e^\gamma)_{ij},\qquad \partial_i\gamma_{ij}=\gamma_{ii}=0.
\end{equation}
Since the volume element remains equal to $a^3$, the homogeneous
scalar sector is independent of $\gamma_{ij}$. Moreover, the linear
torsion perturbation vanishes by tracelessness, so no independent
term proportional to $f_{TT}(\delta T)^2$ arises. The quadratic
tensor action therefore reduces to that of TEGR weighted by $F$,
since the temporal boundary term is independent of $\gamma_{ij}$,
\begin{equation}\label{tensor}
S_T^{(2)}=\frac18\int\dd t\,\dd^3x\,a^3\QT\left[\dot\gamma_{ij}^2-\frac{c_T^2}{a^2}(\partial_k\gamma_{ij})^2\right],\qquad \QT=\Mp^2F,\quad c_T^2=1.
\end{equation}
In the absence of tensor anisotropic stress, each Fourier
polarization $\gamma_\lambda(t,\mathbf k)$,
with $\lambda\in\{+,\times\}$, obeys
\begin{equation}\ddot\gamma_\lambda+\left(3H+\frac{\dot F}{F}\right)\dot\gamma_\lambda+\frac{k^2}{a^2}\gamma_\lambda=0.\end{equation}
Tensor modes propagate at the speed of light, in agreement with
multimessenger constraints
\cite{Baker2017,Creminelli2017,Ezquiaga2017}, while the time dependence
of $F$ modifies their damping \cite{Gubitosi2013,Bellini2014}.
In the geometric-optics limit, the canonically normalized amplitude
is proportional to $a\sqrt F\,\gamma_\lambda$. Assuming standard
gravitational-wave generation at the source, the gravitational-wave
and electromagnetic luminosity distances are related by
\cite{BelgacemDistance2018,Belgacem2018}
\begin{equation}\label{eq:display043}
\frac{d_L^{\rm GW}(z)}{d_L^{\rm EM}(z)}=\sqrt{\frac{F(0)}{F(z)}},
\end{equation}
where $F(0)$ is the present value of $F$. This ratio directly probes
the evolution of the effective Planck mass and reduces to unity in TEGR.

\subsection{Scalar constraints}\label{sec:pert}
To obtain the principal part of the scalar equations, we impose the constraints before taking the short-wavelength limit. Variation with respect to the scalar shift in Eq.~\eqref{totalquad} gives
\begin{equation}\label{nconstraint}
 n=A\dot\zeta+L\zeta+\sum_I j_Iv_I,\qquad
 A=F/\Theta,\quad L=\dot F/\Theta,\quad j_I=\frac{W_I}{2\Mp^2\Theta}.
\end{equation}
We assume $\Theta\ne0$, as holds on the regular branch studied here. After imposing the scalar boost equation, the remaining auxiliary-potential term is $\mathcal M_0\zeta^2$ with
\begin{equation}\label{eq:display044}
\mathcal M_0=36 f_{TT}\dot H^2.
\end{equation}
The $pn$ and $p\dot\zeta$ terms become $6H\dot F n\zeta$ and $-6\dot F\zeta\dot\zeta$, respectively. Substituting Eq.~\eqref{nconstraint} eliminates the shift. Collecting the remaining perturbations in the vector
\begin{equation}\label{eq:display045}
 \mathbf q=(\zeta,\delta_m,\delta_r)^T,
\end{equation}
we write the quadratic action for independent real Fourier modes, wherever the fluid velocities can be eliminated, as
\begin{equation}\label{matrixaction}
 S_{S,\rm red}^{(2)}=\frac{\Mp^2}{2}\int\dd t\,\dd^3k\,a^3\left[\dot{\mathbf q}^T\mathbf K\dot{\mathbf q}+2\dot{\mathbf q}^T\mathbf D\mathbf q-\mathbf q^T\mathbf V\mathbf q\right].
\end{equation}
Appendix~E of the Supplemental Material gives the reduction needed to extract the principal part. We denote the squared physical wavenumber by $P$ and normalize the fluid enthalpy densities by $\Mp^2$, so that Eq.~\eqref{eq:display007} gives
\begin{equation}\label{enthalpynorm}
 P=\frac{k^2}{a^2},\qquad w_I=\frac{W_I}{\Mp^2},\qquad
 w_m+w_r=\frac{\rho_m+4\rho_r/3}{\Mp^2}=H^2\mathcal B.
\end{equation}

At finite wavelength the elimination of the two fluid velocities also requires an invertible velocity block. Appendix~E of the Supplemental Material derives the condition $P\ne P_{\rm crit}$ in Eq.~(E.14). This restriction is automatically satisfied as $P$ becomes
large at fixed regular background. It is not a singularity of
the full first-order equations: Appendix~E of the Supplemental
Material constructs a regular Hamiltonian system by retaining
the density-conjugate momenta. When $P_{\rm crit}>0$, the kinetic
matrix in the density-only representation has a negative
direction for $0<P<P_{\rm crit}$. Its physical interpretation
requires the coupled finite-wavelength dynamics; the
short-wavelength stability analysis below does not establish
stability in that range.

\subsection{Scalar propagation speeds}
To determine the scalar propagation speeds, we consider the
sub-Hubble regime $k/a\gg H$, retaining the leading kinetic and
gradient terms without imposing the quasi-static approximation.
We rescale the perturbation variables so that the kinetic matrix
remains finite as $P\to\infty$ at fixed regular background,
\begin{equation}\label{eq:display047}
\mathbf Q=(\zeta,\delta_m/\sqrt P,\delta_r/\sqrt P)^T.
\end{equation}
The leading mixed time derivative terms are symmetric and reduce to a potential contribution by integration by parts. As shown in Appendix~E of the Supplemental Material, the limiting kinetic and gradient matrices are
\begin{align}
 \mathbf K_\infty&=\mathrm{diag}\left(\frac{2Q_S}{\Mp^2},w_m,w_r\right),\label{kininf}\\
 \mathbf G_\infty&=\mathrm{diag}\left(\frac{2\mathcal F_S}{\Mp^2},0,\frac{w_r}{3}\right).\label{gradinf}
\end{align}
Here $Q_S$ and $\mathcal F_S$ are the kinetic and spatial gradient coefficients of the curvature perturbation, respectively. In terms of the background quantities, we find
\begin{align}
 Q_S&=\Mp^2\left(3F+\frac{\Sigma F^2}{\Theta^2}\right),\label{qinter}\\
 \mathcal F_S&=\Mp^2\left[\frac1a\frac{\dd}{\dd t}\left(\frac{aF^2}{\Theta}\right)-F-\frac{2F\dot F}{\Theta}-\frac{F^2H^2\mathcal B}{2\Theta^2}\right].\label{finter}
\end{align}
The last term in Eq.~\eqref{finter} arises from eliminating the fluid velocities and involves the total fluid enthalpy through Eq.~\eqref{enthalpynorm}. Defining $c^2=\omega^2/P$, the squared propagation speeds are determined by
\begin{subequations}\label{charpoly}
\begin{equation}
 \det(c^2\mathbf K_\infty-\mathbf G_\infty)=0.
\end{equation}
Evaluating the determinant gives
\begin{equation}\label{charpoly-factor}
 \det(c^2\mathbf K_\infty-\mathbf G_\infty)=\frac{2Q_S}{\Mp^2}w_mw_r\,c^2
 \left(c^2-\frac13\right)(c^2-c_S^2).
\end{equation}
For positive fluid enthalpies and nonzero $Q_S$, the roots are
\begin{equation}
 c_m^2=0,\qquad c_r^2=\frac13,\qquad c_S^2=\frac{\mathcal F_S}{Q_S}.
\end{equation}
\end{subequations}
The first two roots correspond to dust and radiation, while the third is the squared Galileon propagation speed.
Using Eq.~\eqref{ray} and $Fh+F'=A_T h$, the curvature coefficients reduce to
\begin{align}\label{qfull}
 \QS&=\frac{3\Mp^2Fs[2F(2-r)+s]}{(2F-s)^2},\\
 \Fcal&=\frac{\Mp^2Fs[2F(4+2d-3r)-s]}{(2F-s)^2},\\
 \cS\label{csfull}&=\frac{2F(4+2d-3r)-s}{3[2F(2-r)+s]}.
\end{align}
Here $Q_S$ denotes the coefficient of $\dot\zeta^2$ without an
additional factor $1/2$. Since the dust propagation speed vanishes
in the absence of pressure, we require positivity of the squared
Galileon speed. These stability conditions concern the short-wavelength
limit, whereas finite-wavelength evolution also depends on the
remaining terms in the exact matrices.
\subsection{Fixed-metric scalar speed}
As an independent check of the Galileon propagation speed, we
consider the limit in which its mixing with metric perturbations
is negligible. The speed then follows directly from the
shift-current conservation equation $\nabla_\mu J^\mu=0$, with
\begin{equation}J^\mu=(c_1+c_2\Box\phi)\nabla^\mu\phi+c_2\nabla^\mu X.\end{equation}
Commuting covariant derivatives yields
\begin{equation}c_1\Box\phi+c_2[(\Box\phi)^2-(\nabla_\mu\nabla_\nu\phi)^2-R_{\mu\nu}\nabla^\mu\phi\nabla^\nu\phi]=0.\end{equation}
At fixed metric, linearizing the scalar equation about the homogeneous
solution $\bar\phi(t)$ gives $\mathcal Z^{\mu\nu}\nabla_\mu\nabla_\nu
\delta\phi$ as its principal part, with
\begin{equation}
 \mathcal Z^{\mu\nu}
 = (c_1+2c_2\Box\bar\phi)g^{\mu\nu}
 -2c_2\nabla^\mu\nabla^\nu\bar\phi.
\end{equation}
On the FLRW background, with $u=\dot{\bar\phi}$, the nonzero components are
\begin{equation}\label{eq:display048}
 \mathcal Z^{00}=-c_1+6c_2Hu,\qquad
 \mathcal Z^{ij}=(c_1-2c_2\dot u-4c_2Hu)g^{ij}.
\end{equation}
To determine the characteristic speed, we evaluate these coefficients
at a fixed epoch and take the perturbation to be a local plane wave,
$\delta\phi=\delta\phi_0 e^{i(\mathbf{k}\cdot\mathbf{x}-\omega t)}$.
With $g^{ij}k_i k_j=k^2/a^2$, the principal equation gives
\begin{subequations}\label{fixed}
\begin{align}
 -\mathcal Z^{00}\omega^2
 -(c_1-2c_2\dot u-4c_2Hu)\frac{k^2}{a^2}
 &=0,\\
 c_0^2
 =\frac{\omega^2}{(k/a)^2}
 =\frac{c_1-2c_2\dot u-4c_2Hu}{c_1-6c_2Hu}
 &=\frac{4+2d-3r}{3(2-r)}.
\end{align}
\end{subequations}
Using $c_1=3c_2Hu\,r$ and $\dot u=Hu\,d$, we recover
Eq.~\eqref{csfull} in the limit $s/F\to0$. In the subdominant
cubic regime, $d\to-1/2$ during radiation domination and
$d\to-3/4$ during matter domination, yielding $c_S^2\to1/2$
and $5/12$, respectively. These values differ by a factor of two
from those reported in Sec.~5.3 of Ref.~\cite{Boumaza2021}.
The fixed-metric calculation provides an independent check of
our results, although it does not establish the origin of the
discrepancy.

At the cubic EDE maximum, $d_c=-3/5$ and then
\begin{equation}\label{cspeak}c_{S,c}^2=\frac{28F_c-5f_c}{15(4F_c+f_c)}.\end{equation}
At the late-time solution we obtain
\begin{align}\label{csds}
\frac{Q_{S,d}}{\Mp^2}&=\frac{3F_d\alpha(F_d+\alpha)}{(F_d-\alpha)^2},& c_{S,d}^2&=\frac{F_d-\alpha}{3(F_d+\alpha)},\\
F_d&=\frac{1-m(1+\alpha)}{1-2m},& F_d-\alpha&=\frac{(1-m)(1-\alpha)}{1-2m}.
\end{align}
For $m<1/2$ and $0<\alpha<1$ the above expressions are positive. 

\subsection{Sufficient stability bounds}
Although the scalar gradient coefficient is positive in the
primordial and de Sitter limits, a transient instability cannot
be excluded. Before examining this possibility, we establish
kinetic stability and the regularity of the lapse constraint.
Since $y$ increases monotonically from zero to $1-\alpha$,
we have $F\geq1$ for $0\leq m<1/2$, while for $m<0$,
$F$ decreases towards $F_d>(1+\alpha)/2>1/2$.
Hence $\QT>0$ throughout the evolution. The Friedmann
constraint further gives
\begin{equation}\label{eq:display049}
s/2\leq(1-y)/(2-r)\leq1-y.
\end{equation}
This implies
\begin{equation}\label{thetaineq}\frac{\Theta}{H}=F-\frac s2\geq F-1+y=\frac{1-m}{1-2m}y>0.
\end{equation}
On the positive-torsion branch, $\Theta$ remains nonzero at every
finite $a$, while the numerator of Eq.~\eqref{qfull} ensures
$\QS>0$. In the early radiation era,
\begin{equation}\label{eq:display050}
\QS\simeq3\Mp^2s\propto a^{1/2},
\end{equation}
Thus, although positive, $\QS$ vanishes as $a\to0$.

To clarify the significance of this limit, we express the curvature
kinetic term in conformal time, $\dd t=a\,\dd\eta$,
\begin{subequations}\label{zkin13}
\begin{equation}
 \int\dd t\,\dd^3x\,a^3Q_S\dot\zeta^2
 =\int\dd\eta\,\dd^3x\,a^2Q_S(\partial_\eta\zeta)^2.
\end{equation}
We introduce the canonically normalized curvature variable
$v_\zeta=Z_\zeta\zeta$ and recall that under a linear time shift
$\xi^0$,
\begin{equation}
 \widetilde\zeta=\zeta-H\xi^0,\qquad
 \widetilde{\delta\phi}=\delta\phi-u\xi^0 .
\end{equation}
Choosing $\xi^0=\zeta/H$ to pass from unitary to spatially flat
gauge, we obtain
\begin{equation}
 Z_\zeta^2=2a^2Q_S,\qquad
 v_\zeta=Z_\zeta\zeta,\qquad
 \delta\phi_{\rm flat}=-\frac{u}{H}\zeta .
\end{equation}
\end{subequations}
During radiation domination, Eq.~\eqref{scaling} and charge
conservation give $|u|\propto a^{-1/2}$ and hence
$|u|/H\propto a^{3/2}$. The corresponding kinetic coefficient
for $\delta\phi_{\rm flat}$ in the principal curvature term scales as
\begin{equation}
 Q_S H^2/u^2\ \propto\ a^{-5/2}.
\end{equation}
The vanishing of $Q_S$ alone therefore does not establish strong
coupling, whose scale must be determined from the interactions
of canonically normalized modes, including the degenerate Lorentz
sector \cite{Heisenberg2024,Izumi2013}. Moreover, since
$k/(aH)\to0$ as $a\to0$ at fixed comoving $k$, the regularity
of primordial perturbations cannot be inferred from the
short-wavelength analysis.

It remains to establish scalar gradient stability independently
of the charge. For this purpose, we introduce the auxiliary
dimensionless variables
\begin{equation}\label{ztx} z=2-r,\qquad x=\frac{s}{2F},\qquad t=1-\frac{1-y}{F},\qquad \tau=\frac{A_T}{F}=1-2mt.
\end{equation}
Here $z$, $x$ and $t$ are auxiliary variables local to this stability analysis, not the redshift, wavelength parameter or cosmic time. The physical domain is $1\leq z\leq2$, $0<t<1$, $0<x\leq(1-t)/z$. Since $\tau>0$, positivity of $\cS$ is equivalent to positivity of $\mathcal P=3z-2+2d-x$. Eliminating $d$ with Eq.~\eqref{dsol} gives
\begin{equation}(\tau z+x)\mathcal P=(3z-2-x)(\tau z+x)-6(z-1)(\tau-x)+\frac{\mathcal B}{F}.
\end{equation}
The constraint implies
\begin{equation}\label{eq:display051}
\mathcal B/F=3(1-t-xz)+\Om_r/F.
\end{equation}
Dropping the nonnegative radiation term gives a lower bound
\begin{align}\label{pbound}
(\tau z+x)\mathcal P&\geq\mathscr P(z,x,t),\\
\mathscr P&=\tau(3z^2-8z+6)+3(1-t)+(6z-8-\tau z)x-x^2.
\end{align}
As a function of $x$, $\mathscr P$ is strictly concave. Its minimum over the allowed interval is consequently reached at an endpoint. At $x=0$, it is positive since
\begin{equation}\label{eq:display052}
3z^2-8z+6=3(z-4/3)^2+2/3.
\end{equation}
At the endpoint $x=(1-t)/z$, we set $v=z-1$ and define
$\mathscr Q(v,t)$ as the endpoint value of the lower bound $\mathscr P$
multiplied by $z^2$. As derived in Appendix~F of the Supplemental Material, this gives
\begin{align}\label{poly}
\mathscr Q(v,t)
&\equiv (1+v)^2\,
 \mathscr P\!\left(1+v,\frac{1-t}{1+v},t\right)\notag\\
&=3(1-2mt)v^4+4(1-2mt)v^3+2(1-t)(4+mt)v^2\notag\\
&\quad+4(1-t)(2+mt)v+t[2-(1+2m)t].
\end{align}
The factor $(1+v)^2$ is positive, so the sign of $\mathscr Q$ determines
the sign of the lower bound at this endpoint. For $-2\leq m<1/2$ and
$0<t<1$, all coefficients are positive. In particular, the constant
term ensures $\mathscr Q>0$ even at $v=0$. Together with positivity
at $x=0$ and concavity in $x$, this establishes $c_S^2>0$ throughout
the physical domain, independently of the scalar charge and the
primordial fractions.

The criterion can be extended to $m<-2$ without requiring a full trajectory scan. In this case $2+mt\geq0$ suffices for nonnegative coefficients of the terms in $v$ and $v^2$, while the constant term remains strictly positive. Since
\begin{equation}t=\frac{(1-m)y}{1-2m+my},\qquad \frac{\dd t}{\dd y}=\frac{(1-m)(1-2m)}{(1-2m+my)^2}>0,
\end{equation}
the sufficient condition $t\leq-2/m$ holds throughout the evolution if it holds at de Sitter. Evaluating the endpoint and multiplying positive denominators gives
\begin{equation}\label{bound} \alpha\geq\frac{(m+2)(m-1)}{m(m-3)},\qquad m<-2.
\end{equation}
Together, Eqs.~\eqref{poly} and \eqref{bound} provide a charge-independent sufficient domain for positive kinetic and gradient coefficients of the resolved modes:
\begin{equation}\label{domain}
\begin{cases}-2\leq m<1/2,&0<\alpha<1,\\[2pt]m<-2,&(m+2)(m-1)/[m(m-3)]\leq\alpha<1.\end{cases}
\end{equation}
The bound in Eq.~\eqref{pbound} includes algebraically admissible
states inaccessible to individual trajectories. A trajectory-specific
stability criterion would instead require imposing the
invariant~\eqref{leaf} and charge conservation, as illustrated
numerically in Sec.~\ref{sec:num}.

\subsection{Square-root torsion correction}\label{sec:sqrt}
The case $m=1/2$ requires separate treatment, since the square-root
correction drops out of the Friedmann constraint and renders
Eq.~\eqref{lagr} singular. The background evolution and primordial
EDE profile remain unchanged, whereas the perturbations can be modified.

Indeed, a correction $g(T)$ preserves the Friedmann constraint
for all $T>0$ if $Tg_T-g/2=0$, yielding $g(T)=\kappa\sqrt{T}$,
a degeneracy known in $f(T)$ reconstructions
\cite{Dent2011,Nesseris2013}. For the expanding FLRW tetrad,
this correction reduces to a minisuperspace boundary term
proportional to $\int\dd t\,a^2\dot a$, but not necessarily
for a general tetrad.

We therefore consider
\begin{equation}\label{sqrtaction}
 f(T)=T+\kappa\sqrt{T},\qquad \kappa>0.
\end{equation}
On the expanding FLRW background, this gives
\begin{equation}\label{eq:display053}
 y=0,\qquad A_T=1,\qquad F=1+\frac{\kappa}{2\sqrt{6}H}.
\end{equation}
For identical matter densities and scalar charge, the background
evolution coincides with that of the metric cubic Galileon, with
$\alpha=1$. Nevertheless, $F_d>1$. Introducing
$\beta_d=\kappa/(\sqrt6H_d)$, we have $F=1+\beta_d/(2E)$.
The tensor and scalar coefficients at de Sitter read
\begin{align}\label{sqrtds}
\frac{Q_{T,d}}{\Mp^2}&=1+\frac{\beta_d}{2},& \frac{Q_{S,d}}{\Mp^2}&=3\frac{(\beta_d+2)(\beta_d+4)}{\beta_d^2},& c_{S,d}^2&=\frac{\beta_d}{3(4+\beta_d)}.
\end{align}
At fixed $\beta_d>0$, the square-root correction keeps
$\Theta_d/H_d=\beta_d/2$ positive, so the scalar shift constraint
can still be solved for the lapse at the de Sitter point. For the complete trajectory, define $t=1-1/F$, $\tau=1/F=1-t$. The concavity argument of Sec.~\ref{sec:stable} remains valid, and the endpoint polynomial is
\begin{equation}\mathscr Q=(1-t)[3v^4+4v^3+(8+t)v^2+(8+2t)v+2t]>0.
\end{equation}
Hence this background-preserving family satisfies the global positivity conditions for the modes resolved by the quadratic action.

As $m\to1/2^-$, the de Sitter constraint admits two limiting
procedures, depending on whether we hold the Galileon fraction
$\alpha<1$ or the dimensionless torsion coupling $\beta$ fixed. With
\begin{equation}\label{eq:display054}
\epsilon=1-2m,\qquad \beta=\kappa(6H_d^2)^{m-1}
\end{equation}
we have
\begin{equation}\label{eq:display055}
1-\alpha=\epsilon\beta,\qquad F_d=1+m\beta.
\end{equation}
At fixed $\alpha<1$, $\beta$ and $F_d$ diverge as $\epsilon\to0^+$. The scalar coefficient tends to $3\Mp^2\alpha$ and its squared propagation speed approaches $1/3$. This is not a regular limit at fixed dimensionless coupling. At fixed finite positive $\beta$, $\alpha\to1$ and the coefficients instead tend to Eq.~\eqref{sqrtds} with $\beta_d=\beta$.

\section{Numerical cosmological solutions}\label{sec:num}
\subsection{Evolution at fixed EDE peak}
To isolate the effect of the late-time energy partition, we compare
solutions with the same primordial maximum. Given
$(m,\alpha,f_c,E_c,a_c)$, Eq.~\eqref{hier} fixes $r_c$ and $y_c$,
while Eq.~\eqref{rcpeak} and the Friedmann constraint determine
the radiation and matter fractions, respectively. The conserved
charge and density normalizations then follow from
\begin{equation}\label{initnum}
\gamma=\frac{E_cr_c^2}{a_c^3(1-r_c)},\qquad\widehat\Om_r=E_c^2a_c^4\Om_{r,c},\qquad\widehat\Om_m=E_c^2a_c^3\Om_{m,c}.
\end{equation}
The resulting stationary point is a primordial maximum for the examples below, close to the regular cubic maximum of Sec.~4. We adopt
\begin{equation}\label{eq:display056}
f_c=0.10,\qquad a_c=2\times10^{-4},\qquad E_c=4\times10^5.
\end{equation}
These specify a redshift $z_c=4999$ in the chosen normalization.

To follow the approach to the tracker over both the radiation and matter eras we introduce the logarithmic variables
\begin{equation}\label{eq:display057}
 R=\ln\frac{r}{1-r},\qquad S=\ln s,\qquad U_r=\ln\Om_r,\qquad \ell=\ln E.
\end{equation}
Their evolution follows from Eqs.~\eqref{aut} and \eqref{autsecond},
\begin{equation}\label{logsys}
R'=\frac{3-h}{2-r},\qquad S'=3d-h,\qquad U_r'=-2(2+h),\qquad\ell'=h.
\end{equation}
The torsion fraction can then be obtained at each epoch from
\begin{equation}\label{eq:display058}
 y=(1-\alpha)e^{-2(1-m)\ell}.
\end{equation}
To test for transient gradient instabilities, Table~\ref{tab:num} reports
the minimum of $c_S^2$ along each trajectory, including those
outside the sufficient analytical stability domain. We keep
the primordial maximum fixed while varying $m$ and $\alpha$.

\begin{table}[t]\centering
\caption{Minimum sampled squared Galileon propagation speed over $-16\leq N\leq4$ for the reference cosmologies. The last row corresponds to the square-root model with $\beta_d=1$.}\label{tab:num}
\begin{tabular}{rrr}\toprule
$m$ & $\alpha$ & $\min c_S^2$\\\midrule
$-2$ & 0.50 & 0.076924\\
$-0.5$ & 0.50 & 0.090911\\
0 & 0.50 & 0.111113\\
0.45 & 0.50 & 0.244447\\
$-10$ & 0.80 & 0.020485\\
$-10$ & 0.10 & 0.234043\\
$-100$ & 0.25 & 0.143263\\
$1/2$ & 1.00 & 0.066668\\\bottomrule
\end{tabular}\end{table}
\begin{figure}[htbp]\centering\includegraphics[width=\linewidth]{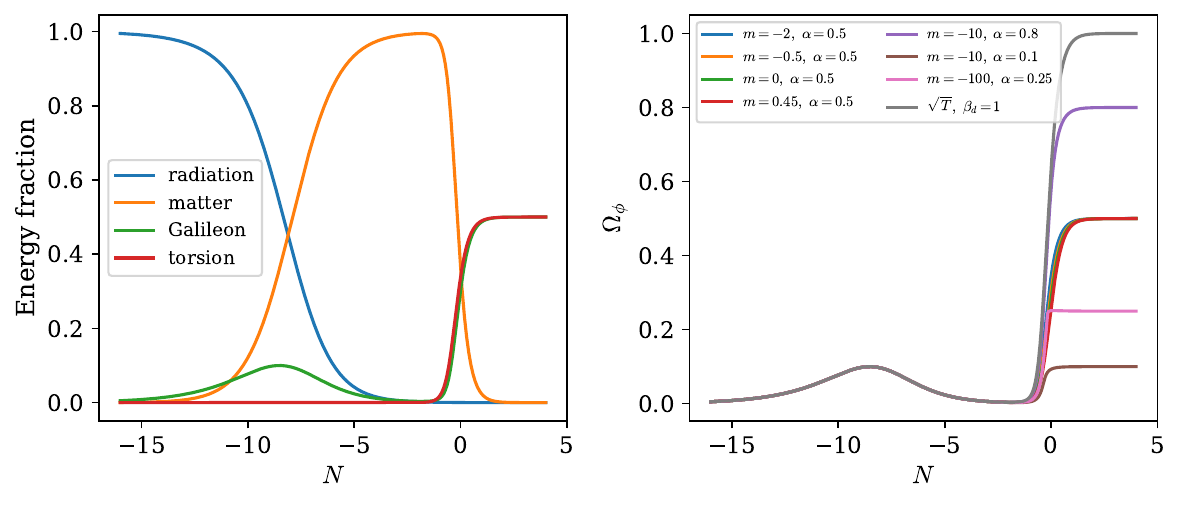}\caption{The left panel shows the energy fractions for $m=-0.5$, $\alpha=0.5$. The right panel compares the scalar fractions for the eight reference trajectories. The profiles coincide to high accuracy around the common EDE maximum and separate at late times, where the torsion contribution and the approach to the tracker become important.}\label{fig:frac}\end{figure}
\begin{figure}[htbp]\centering\includegraphics[width=.95\linewidth]{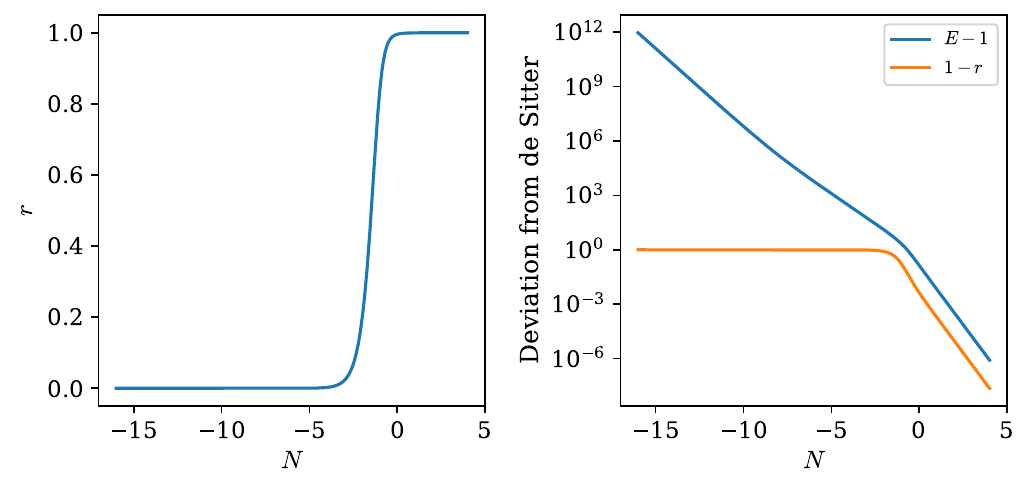}\caption{Approach to the tracker and de Sitter solution for $m=-0.5$, $\alpha=0.5$. The deviations $E-1$ and $1-r$ decay in the late-time regime, consistently with Eq.~\eqref{relax}. The scale factor is normalized as in Eq.~\eqref{initnum}.}\label{fig:tracker}\end{figure}
The profiles in Fig.~\ref{fig:frac} agree near their common maximum because both corrections in Eq.~\eqref{shiftnorm} are suppressed. They separate at late times as the torsion exponent and de Sitter energy partition become important. The common leading decay of the two deviations in Fig.~\ref{fig:tracker} follows from the asymptotic analysis of Sec.~6.

\subsection{Kinetic coefficients and propagation speeds}
\begin{figure}[htbp]\centering\includegraphics[height=.57\textheight,keepaspectratio]{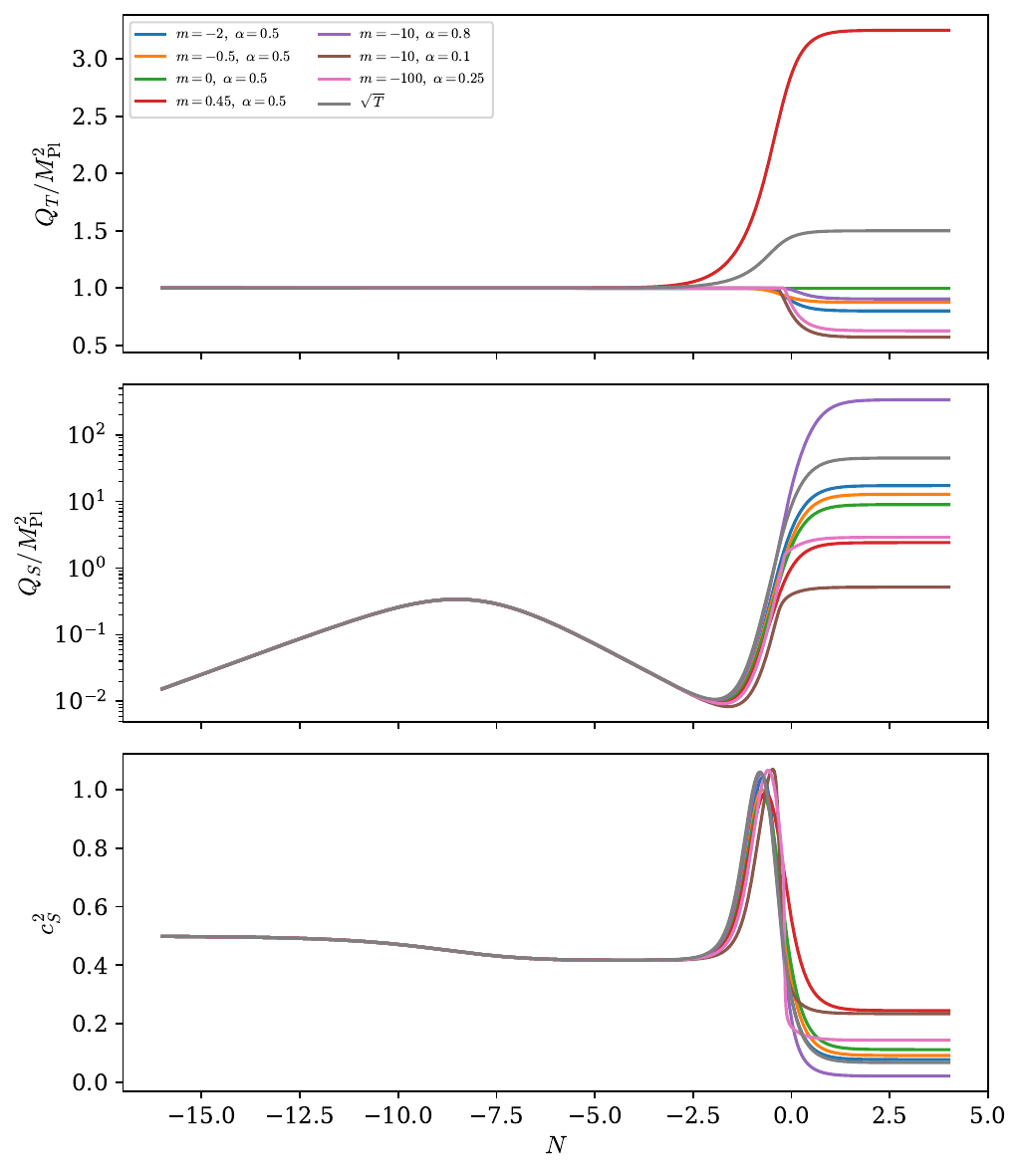}\caption{Tensor normalization, scalar kinetic coefficient and squared Galileon characteristic speed for the reference trajectories. The curves remain positive on the displayed interval. The square-root model has $\beta_d=1$. The plot does not probe the nonlinear teleparallel modes or the finite-wavelength scalar mass.}\label{fig:stab}\end{figure}

To complement the charge-independent stability conditions
in Eq.~\eqref{domain}, Fig.~\ref{fig:stab} shows the evolution
of $F$, $\QS/\Mp^2$ and $c_S^2$ along the reconstructed
trajectories. All eight models have positive scalar and tensor kinetic
coefficients and positive squared Galileon speeds at the sampled epochs, including the two examples
with $m<-2$ outside the sufficient analytical domain. At these epochs, $F>0$ and $\QS>8.3\times10^{-3}\Mp^2$, while the early-time
behaviour of $\QS$ follows Eq.~\eqref{eq:display050}.
For the square-root model with $\beta_d=1$, the numerical value
$c_S^2=0.06666794$ at $N=4$ closely agrees with the de Sitter
prediction $c_{S,d}^2=1/15$ in Eq.~\eqref{sqrtds}.

We evaluate the minimum of $c_S^2$ on a grid of 40 values of $m$ in $[-100,0.49]$ and 25 values of $\alpha$ in $[0.02,0.98]$, defining
\begin{equation}\label{eq:display059}
 \mathcal C(m,\alpha)=\min_{N_i}c_S^2(N_i;m,\alpha),
 \qquad -16\leq N_i\leq4.
\end{equation}
The minimum value found is $c_S^2\simeq0.00170114$ at
$m=-100$ and $\alpha=0.98$. As illustrated in the left panel
of Fig.~\ref{fig:scan}, trajectories outside the sufficient
stability domain~\eqref{domain} can retain positive $c_S^2$
by avoiding potentially unstable regions of phase space.
However, discrete sampling cannot exclude narrow intervals
of instability.

\subsection{Transient gradient instability}
\begin{figure}[htbp]\centering\includegraphics[width=\linewidth]{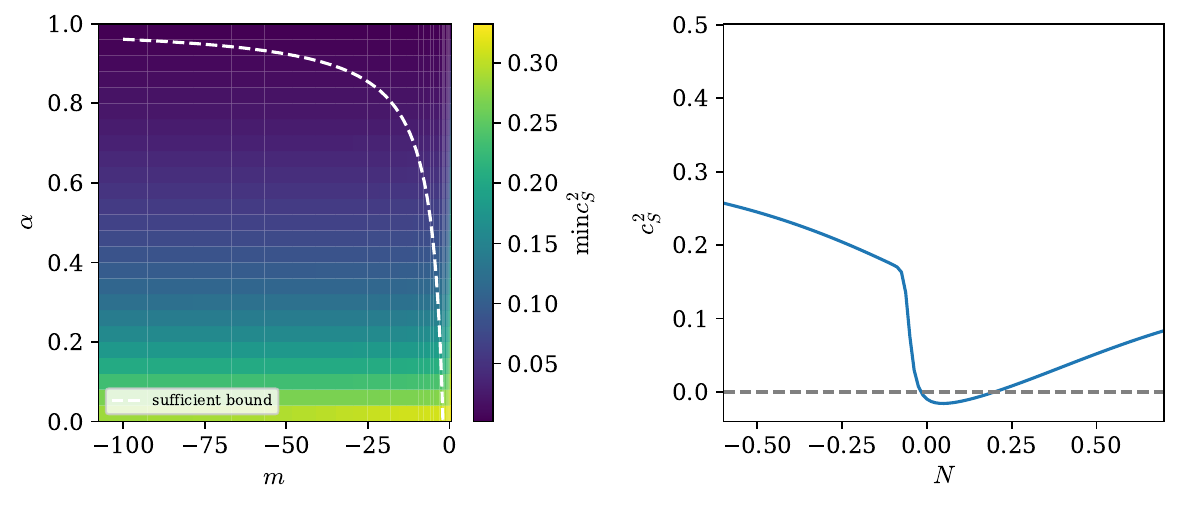}\caption{Left: minimum sampled $c_S^2$ along the reference EDE trajectories, with the sufficient analytical bound (dashed curve). Right: transient gradient instability along the trajectory passing through the state~\eqref{counterstate}. Its large early scalar fraction makes it unsuitable as a viable EDE cosmology.}\label{fig:scan}\end{figure}

To test whether a trajectory outside Eq.~\eqref{domain} can develop a gradient instability, we select an intermediate state with $c_S^2<0$ and reconstruct its evolution towards radiation domination and de Sitter. The chosen state is
\begin{equation}\label{counterstate}
(m,r,s,y,\Om_r,\Om_m)=(-100,0.70,1.37,0.10,0.003,0.0065).
\end{equation}
All fractions are positive and satisfy the Friedmann constraint,
with $F=0.9502488$, $A_T=11$ and $c_S^2<0$. To reconstruct
the physical trajectory through this state, we set $a=1$ and
obtain $\alpha=0.2445540491$ from Eq.~\eqref{leaf}. The remaining
parameters follow from
\begin{equation}\label{eq:display060}
 E=\left(\frac{2\alpha}{r^3s}\right)^{1/4},\qquad
 \gamma=\frac{Er^2}{1-r},\qquad \widehat\Om_I=E^2\Om_I.
\end{equation}
Along this trajectory, $c_S^2$ crosses zero at $N=-0.01744177$
and $0.19847690$, reaching a minimum of $-0.01553403$ at
$N=0.04737105$, as shown in Fig.~\ref{fig:scan} (right).

This example demonstrates that stability in the primordial and
de Sitter limits does not exclude a transient gradient instability.
Its absence from the preceding scan is consistent with the fixed
primordial maximum of $10\%$, whereas the scalar fraction along
this trajectory approaches unity. Assessing the phenomenological
relevance of such instabilities requires exploring a wider range
of primordial amplitudes, scalar charges and fluid densities.

\subsection{The square-root model}
\begin{figure}[htbp]\centering\includegraphics[width=.95\linewidth]{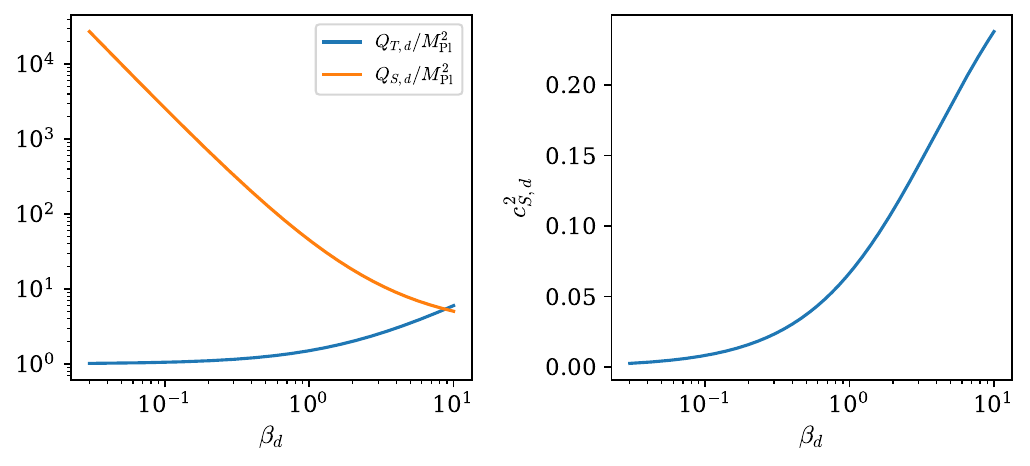}\caption{Asymptotic resolved perturbative coefficients for the background-preserving square-root torsion correction. Both kinetic coefficients and the scalar speed are positive for $\beta_d>0$, although the metric limit is degenerate in the scalar curvature variables. The background is identical for every $\beta_d$ at fixed conserved charge and densities.}\label{fig:sqrt}\end{figure}

Using the common background of Sec.~\ref{sec:sqrt}, Fig.~\ref{fig:sqrt} shows how the asymptotic perturbation coefficients depend on $\beta_d$. For a small positive $\beta_d$, the scalar speed is small while the reduced curvature kinetic coefficient grows as $24\Mp^2/\beta_d^2$. At larger coupling the scalar coefficient approaches $3\Mp^2$, while the tensor normalization increases linearly. The divergence as $\beta_d\to0$ reflects the degenerating lapse constraint in the curvature representation, and cannot be used by itself to diagnose a physical singularity. Similarly, the positivity of the displayed coefficients does not constrain the time scale for any finite-wavelength growth. The models in this figure have not been tested against observational limits on the effective Planck mass or structure formation.

\subsection{From early to late dark energy}
\label{ex39}
The preceding examples were constructed by prescribing the scalar fraction at the maximum. We now specify the charge and the parameters of the action directly and ask when the maximum occurs. We use the rate $H_{100}$ to express all dimensionful parameters in common units and introduce
\begin{equation}
 H_{100}=100\,\mathrm{km\,s^{-1}\,Mpc^{-1}},\qquad
 \omega_I=\frac{\rho_{I0}}{3\Mp^2 H_{100}^2},\qquad
 K=\kappa(6H_{100}^2)^{m-1}.
\end{equation}
Here $K$ denotes the dimensionless coupling in the background calculation. For a representative solution above the threshold $m=1/3$ we take
\begin{align}
 m&=0.39,\qquad K=1.39006028,\qquad
 H_{\rm G}/H_{100}=0.58983498,\\
 C_J/H_{100}&=329.20348,\qquad
 \omega_r=4.18\times10^{-5},\qquad \omega_m=\omega_r/(3\times10^{-4}).
\end{align}
The trajectory matches the reference acoustic angle at the adopted photon-decoupling redshift, and we evaluate the sound horizon at the adopted baryon-drag redshift.

\begin{figure}[tb]\centering
\includegraphics[width=.91\linewidth]{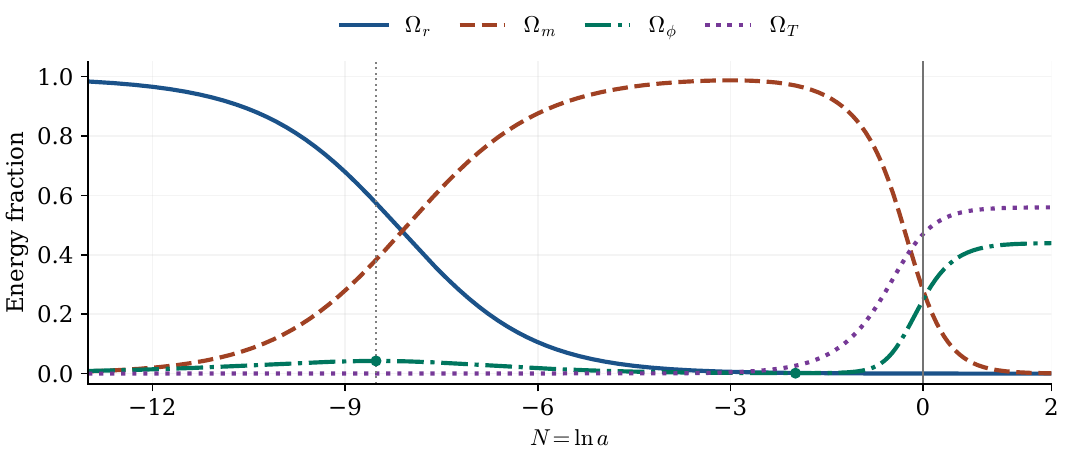}
\caption{Energy fractions for $m=0.39$, with $\Omega_T=y$. The dots indicate the extrema of the Galileon fraction. The dotted and solid vertical lines mark the primordial maximum and the present epoch, respectively, as in Figs.~\ref{fig:eos39} and \ref{fig:kin39}.}\label{fig:history39}
\end{figure}

At each scale factor, we substitute Eq.~\eqref{ralg} into
Eq.~\eqref{alg} and determine the positive root. The zeros of
$\Omega_\phi'$ locate the primordial maximum and the subsequent
minimum during matter domination,
\begin{align}
 z_c&\simeq4999.00016,\qquad f_c\simeq0.04264,\qquad y_c\simeq9.64\times10^{-8},\\
 z_{\rm min}&\simeq6.28,\qquad \Omega_\phi(z_{\rm min})\simeq1.44\times10^{-3}.
\end{align}
The numerical precision of $z_c$ resolves its displacement from
the cubic limit. Figure~\ref{fig:history39} shows that the scalar
fraction decreases by nearly a factor of thirty between these
extrema before rising again towards its asymptotic value.
Solving the constraint today and at de Sitter yields
\begin{align}
 \Omega_{m0}&\simeq0.28140,\qquad \Omega_{\phi0}\simeq0.24897,\qquad y_0\simeq0.46954,\\
 H_0/H_{100}&\simeq0.70366,\qquad H_d/H_{100}\simeq0.60900,\qquad \alpha\simeq0.43996.
\end{align}

\begin{figure}[tb]\centering
\includegraphics[width=.91\linewidth]{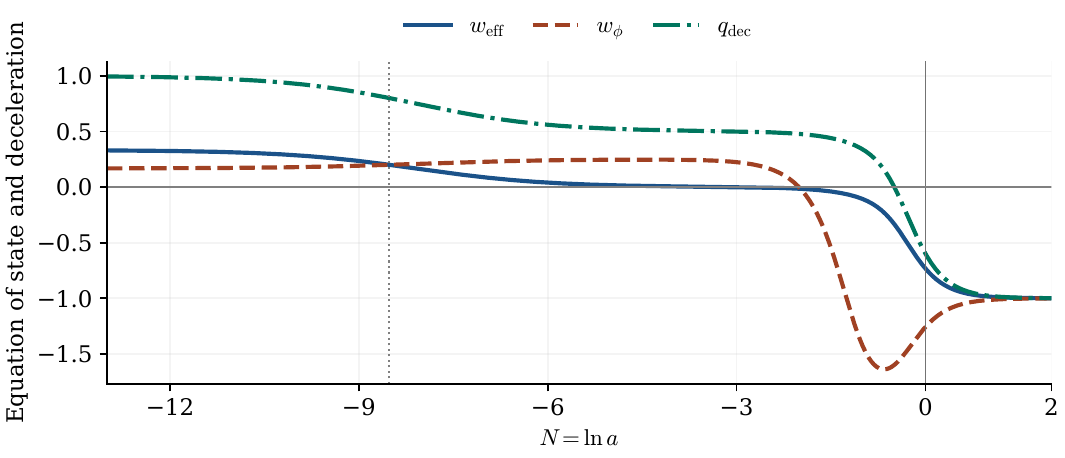}
\caption{Scalar and effective equations of state and deceleration parameter. The crossings of $w_\phi$ and $w_{\rm eff}$ locate the extrema of $\Omega_\phi$, while $q_{\rm dec}=0$ marks the onset of accelerated expansion.}\label{fig:eos39}
\end{figure}

To characterize the scalar evolution and the onset of acceleration,
we introduce the scalar and effective equations of state and the
deceleration parameter,
\begin{equation}
 w_\phi=-\frac{3r+2d}{3(2-r)},\qquad
 w_{\rm eff}=-1-\frac{2h}{3},\qquad
 q_{\rm dec}=-1-h .
\end{equation}
Scalar energy conservation implies
\begin{equation}
 \Omega_\phi'=3\Omega_\phi(w_{\rm eff}-w_\phi).
\end{equation}
The crossings of $w_\phi$ and $w_{\rm eff}$ in Fig.~\ref{fig:eos39}
therefore locate the extrema of the scalar fraction, while acceleration
begins at $z\simeq0.64$. Today, $w_{\phi0}\simeq-1.257$ and
$w_{{\rm eff},0}\simeq-0.734$. Despite the phantom behaviour
of the scalar component, the expansion rate decreases monotonically
towards $H_d$.

\begin{figure}[tb]\centering
\includegraphics[width=\linewidth]{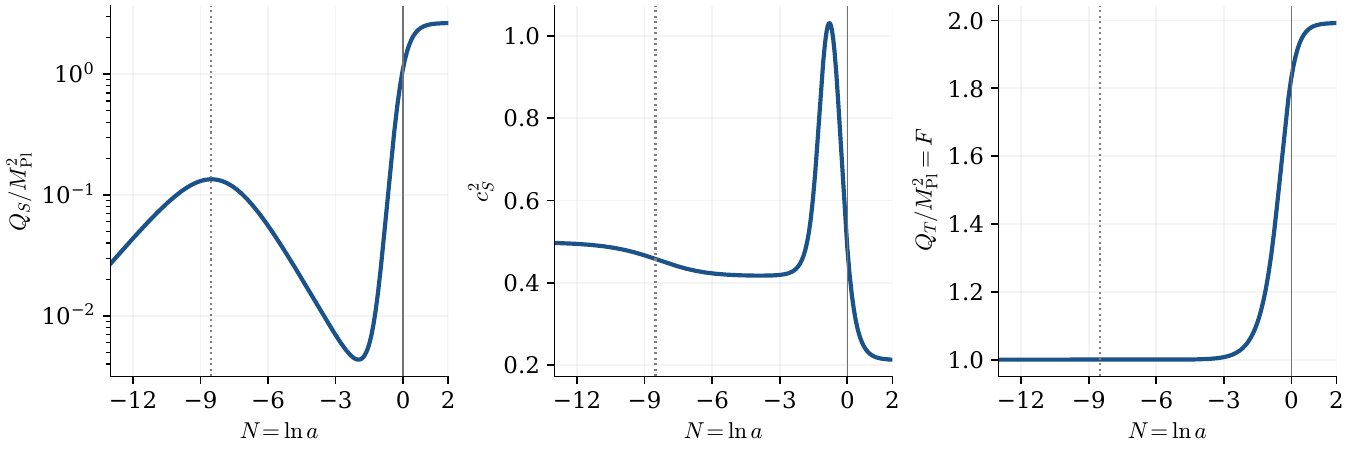}
\caption{Evolution of the scalar kinetic coefficient (logarithmic scale), squared Galileon propagation speed and tensor kinetic coefficient. The tensor normalization departs significantly from its TEGR value at late times.}\label{fig:kin39}
\end{figure}

The solution satisfies the sufficient stability conditions
in Eq.~\eqref{domain}. As shown in Fig.~\ref{fig:kin39},
the scalar kinetic coefficient decreases with the Galileon
fraction during matter domination, while $c_S^2$ remains positive.
At the present epoch,
\begin{equation}
 Q_{S0}/\Mp^2\simeq1.135,\qquad c_{S0}^2\simeq0.485,\qquad
 Q_{T0}/\Mp^2=F_0\simeq1.832 .
\end{equation}
The substantial departure of $F_0$ from unity motivates a closer
investigation of gravitational-wave damping and structure growth.

\subsection{Torsion normalization}
\begin{figure}[tb]\centering
\includegraphics[width=.98\linewidth]{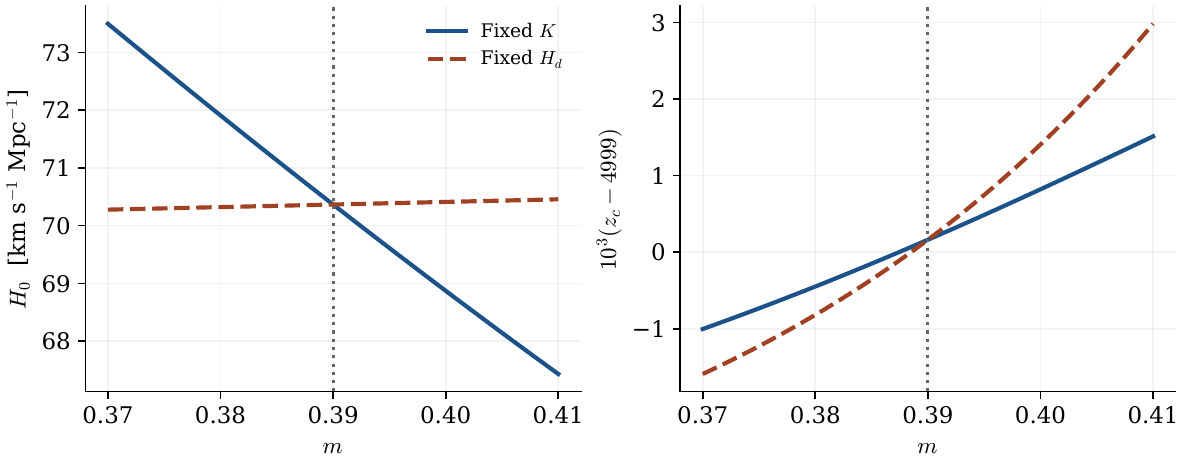}
\caption{Present expansion rate and primordial peak displacement at fixed $K$ and fixed $H_d$. The two families intersect at $m=0.39$. The redshift displacement is multiplied by $10^3$ to resolve the competing canonical and torsion contributions.}\label{fig:slope39}
\end{figure}

Since the mass dimension of $\kappa$ depends on $m$, we compare
two families with fixed fluid densities, $H_{\rm G}$ and $C_J$:
one with fixed $K$, and another with $H_d$ fixed to its value
at $m=0.39$. In the latter case, Eq.~\eqref{dsroot} determines
the coupling through
\begin{equation}
 K(m)=\frac{1-\alpha}{1-2m}
 \left(\frac{H_d}{H_{100}}\right)^{2(1-m)},\qquad
 \alpha=\frac{H_{\rm G}^4}{2H_d^4}.
\end{equation}
The dependence of $H_0$ on $m$ follows from the Friedmann equation. At fixed $a$ its right-hand side in Eq.~\eqref{alg} decreases with $H$, so the sign of the response of the root to $m$ is the sign of the explicit variation of $y$ at fixed $H$. The two logarithmic derivatives are
\begin{align}
 \left.\partial_m\ln y\right|_{H,K}
 &=2\ln(H/H_{100})-\frac{2}{1-2m},\\
 \left.\partial_m\ln y\right|_{H,H_d}
 &=2\ln(H/H_d).
\end{align}
The first derivative is negative today for the models considered,
whereas the second is positive since $H_0>H_d$, explaining the
opposite slopes in Fig.~\ref{fig:slope39}. Both families share
the same equality scale, and the displacement of $z_c$ remains
below $0.004$ in magnitude despite their different late-time
expansion histories.

At $m=0.39$, the canonical and torsion contributions to the
displacement of $q_c$ in Eq.~\eqref{shift} are
$5.927\times10^{-7}$ and $-6.144\times10^{-7}$, respectively.
Their near cancellation explains the small redshift shift.
To determine the exact cancellation, we solve the Friedmann
constraint at $a=2a_{\rm eq}/3$ and impose the primordial
maximum condition (including the sign change of $\Om_\phi'$).
Keeping the fluid densities, $C_J$ and $H_{\rm G}$ fixed, we obtain
\begin{equation}\label{exactbalance}
 m_{\rm bal}\simeq
 \begin{cases}
 0.38742 & \text{at fixed } K,\\
 0.38850 & \text{at fixed } H_d.
 \end{cases}
\end{equation}
The first-order condition~\eqref{balance13} reproduces these
values to the quoted precision. The cancellation thus depends
on the chosen normalization.

\section{Cosmological implications of emergent early dark energy}\label{sec:acoustic}

As shown in Sec.~\ref{sec:ede}, the Galileon fraction peaks before
matter--radiation equality, whereas acoustic waves propagate
until near recombination. We therefore use the nonlinear profile
to quantify the sound-horizon reduction before and after the peak,
and subsequently examine the implications for matter clustering
and the $H_0$ and $S_8$ tensions.

\subsection{Expansion rate before recombination}

We compare two backgrounds with the same physical matter and radiation densities. As a reference for the early Universe we retain only these two components and define
\begin{equation}\label{earlyref}
 H_{\rm ref}^2(a)=\frac{\rho_{r0}a^{-4}+\rho_{m0}a^{-3}}{3\Mp^2}.
\end{equation}
The Friedmann constraint relates the expansion rates through
\begin{equation}\label{earlyH}
 \frac{H}{H_{\rm ref}}=\frac{1}{\sqrt{1-\varepsilon(a)}},
 \qquad \varepsilon(a)=\Om_\phi(a)+y(a).
\end{equation}
On the cubic boundary the scalar contribution reduces to $s$. For the reference peak of Sec.~\ref{sec:num}, neglecting $y_c$ gives
\begin{equation}
 \frac{H_c}{H_{\rm ref}(a_c)}=\frac{1}{\sqrt{1-f_c}}\simeq1.0541,
 \qquad f_c=0.10.
\end{equation}
The acoustic scale, however, integrates this enhancement over the entire period of tight photon--baryon coupling.

\subsection{Sound horizon and acoustic scale}

We now distinguish the photon density from the total radiation density entering Eq.~\eqref{earlyref}. Restoring the speed of light, we write the sound speed of the tightly coupled plasma as
\begin{equation}
 c_{\gamma b}(a)=\frac{c}{\sqrt{3(1+R_b)}},
 \qquad R_b=\frac{3\rho_b}{4\rho_\gamma}=\frac{3\rho_{b0}}{4\rho_{\gamma0}} a.
\end{equation}
At a given scale factor $a_f$ the comoving sound horizon is 
\begin{equation}\label{rsdef}
 r_s(a_f)=\int_0^{a_f}\frac{c_{\gamma b}(a)}{a^2H(a)}\,\dd a.
\end{equation}
Its values at photon decoupling and baryon drag are denoted by $r_*=r_s(a_*)$ and $r_d=r_s(a_d)$, respectively.

To express the fractional reduction in the sound horizon as an
average over the expansion history before decoupling, we weight each
interval in scale factor by its contribution to the reference sound
horizon. The weight and the corresponding normalized average are
given by
\begin{equation}
 W(a)=\frac{c_{\gamma b}(a)}{a^2 H_{\rm ref}(a)},\qquad
 \langle X\rangle_f=\frac{\int_0^{a_f}W(a)X(a)\,\dd a}
 {\int_0^{a_f}W(a)\,\dd a}.
\end{equation}
Using Eqs.~\eqref{earlyH} and \eqref{rsdef} we obtain
\begin{equation}\label{acratio}
 \mathcal R_f\equiv\frac{r_s(a_f)}{r_s^{\rm ref}(a_f)}
 =\left\langle\sqrt{1-\varepsilon}\right\rangle_f.
\end{equation}
For a uniformly small additional fraction the fractional decrease is therefore
\begin{equation}\label{acseries}
 1-\mathcal R_f=\frac12\langle\varepsilon\rangle_f+
 \frac18\langle\varepsilon^2\rangle_f+O(\|\varepsilon\|_\infty^3).
\end{equation}
At leading order, the reduction in the sound horizon depends on
the weighted average of the extra energy fraction before decoupling.
For two profiles with the same peak fraction and the same evolution
up to equality, the profile that dilutes more slowly after equality
gives a larger reduction in the sound horizon.

In a spatially flat universe, the acoustic angle $\theta_*$ is
determined by the comoving sound horizon and the comoving distance
to photon decoupling, given respectively by
\begin{equation}\label{thetaac}
 \theta_*=\frac{r_*}{D_M(z_*)},\qquad
 D_M(z_*)=\frac{c}{H_0}\,\mathcal I_*,\qquad
 \mathcal I_*=\int_0^{z_*}\frac{\dd z}{H(z)/H_0}.
\end{equation}
Here we normalize the expansion rate to its present value, whereas
in Sec.~\ref{sec:desitter-normalization} we used the future de Sitter rate. Comparing two cosmologies at fixed $\theta_*$ and $z_*$, with a reference cosmology whose early expansion is given by Eq.~\eqref{earlyref}, we find
\begin{equation}\label{Hratio}
 \frac{H_0}{H_0^{\rm ref}}=\frac{1}{\mathcal R_*}
 \frac{\mathcal I_*}{\mathcal I_*^{\rm ref}}.
\end{equation}
The distance integral is particularly relevant here, since the same conserved charge which fixes the primordial peak also enters the late-time expansion rate. Setting the ratio of distance integrals to unity isolates the inverse acoustic scaling. We denote the corresponding illustrative scale by
\begin{equation}\label{hgeom}
 H_{\rm geom}=\frac{H_0^{\rm ref}}{\mathcal R_*}.
\end{equation}
The actual value of $H_0$ in a given solution follows from $H_d E(1)$. 

\subsection{EDE amplitude and duration}

We evaluate Eq.~\eqref{acratio} on the cubic metric boundary, where
$a_c=2a_{\rm eq}/3$. In terms of $\xi=a/a_c$, the Jacobian and the
overall normalization of the weight cancel in the ratio of integrals.
The weight from Eq.~(9.6) then takes the dimensionless form
\begin{equation}\label{acweight}
\frac{W(a_c\xi)}{W(0)}
=\frac{1}{\sqrt{(1+2\xi/3)(1+B a_c\xi)}},
\qquad
B=\frac{3\rho_{b0}}{4\rho_{\gamma0}}.
\end{equation}
Varying $f_c$ also changes the width of the profile, as shown in Eq.~\eqref{width}. To quantify the combined effect, we differentiate the logarithm of Eq.~\eqref{profile} at fixed $\xi$. We obtain
\begin{equation}
 \left(\frac1s+\frac{5}{4(1-s)}\right)\frac{\partial s}{\partial f_c}
 =\frac1{f_c}+\frac{5}{4(1-f_c)}.
\end{equation}
Solving for the derivative and inserting it under the integral in Eq.~\eqref{acratio} gives
\begin{align}
 \frac{\partial s}{\partial f_c}
 &=\frac{s(1-s)(4+f_c)}{f_c(1-f_c)(4+s)},\\
 \frac{\partial(1-\mathcal R_f)}{\partial f_c}
 &=\frac{4+f_c}{2f_c(1-f_c)}
 \left\langle\frac{s\sqrt{1-s}}{4+s}\right\rangle_f>0.
 \label{acresponse}
\end{align}
Thus, at fixed matter--radiation equality scale, baryon-to-photon density
parameter $B$ and upper integration limit $a_f$, the reduction in
the sound horizon increases monotonically with the peak fraction $f_c$.

To exhibit the contribution accumulated up to an intermediate epoch, we normalize the distance already lost by the full reference sound horizon at decoupling,
\begin{equation}\label{cumdef}
 \mathcal D(\xi)=\frac{\int_0^\xi w(u)[1-\sqrt{1-s(u)}]\,\dd u}
 {\int_0^{\xi_*}w(u)\,\dd u},\qquad
 \mathcal D(\xi_*)=1-\mathcal R_*.
\end{equation}
In Table~\ref{tab:acoustic}, we show how the acoustic quantities
vary across four profiles with different scalar charges at a common
matter--radiation equality scale. For this comparison we use
\begin{equation}
a_c=2\times10^{-4},\qquad B=680,\qquad z_*=1090,\qquad z_d=1060.
\end{equation}
We fix the decoupling and drag redshifts to isolate the effect
of the modified expansion history on the sound horizon, adopting
the Planck base-$\Lambda$CDM value
$H_0^{\rm ref}=67.4\,\mathrm{km\,s^{-1}\,Mpc^{-1}}$
\cite{Planck:2018vyg}. As shown in Table~\ref{tab:acoustic},
for $f_c=0.10$ the Galileon fraction remains at $7.31\%$ at
decoupling, reducing the sound horizon by $4.46\%$ and $4.45\%$
at decoupling and baryon drag, respectively.

\begin{table}[tb]
\centering
\caption{Acoustic scales on the cubic metric boundary. The middle columns show percentage reductions relative to the matter--radiation reference at fixed decoupling and drag epochs. The last column gives the geometric rescaling $H_{\rm geom}$ of Eq.~\eqref{hgeom} in $\mathrm{km\,s^{-1}\,Mpc^{-1}}$.}\label{tab:acoustic}
\centering
\begin{tabular}{rrrrr}
$f_c$ & $s(a_*)$ & $100(1-\mathcal R_*)$ & $100(1-\mathcal R_d)$ & $H_{\rm geom}$\\
\hline
0.01 & 0.0071 & 0.43 & 0.43 & 67.69\\
0.05 & 0.0359 & 2.19 & 2.18 & 68.91\\
0.10 & 0.0731 & 4.46 & 4.45 & 70.55\\
0.15 & 0.1117 & 6.82 & 6.80 & 72.34\\
\end{tabular}

\end{table}

\begin{figure}[tb]
\centering
\includegraphics[width=\linewidth]{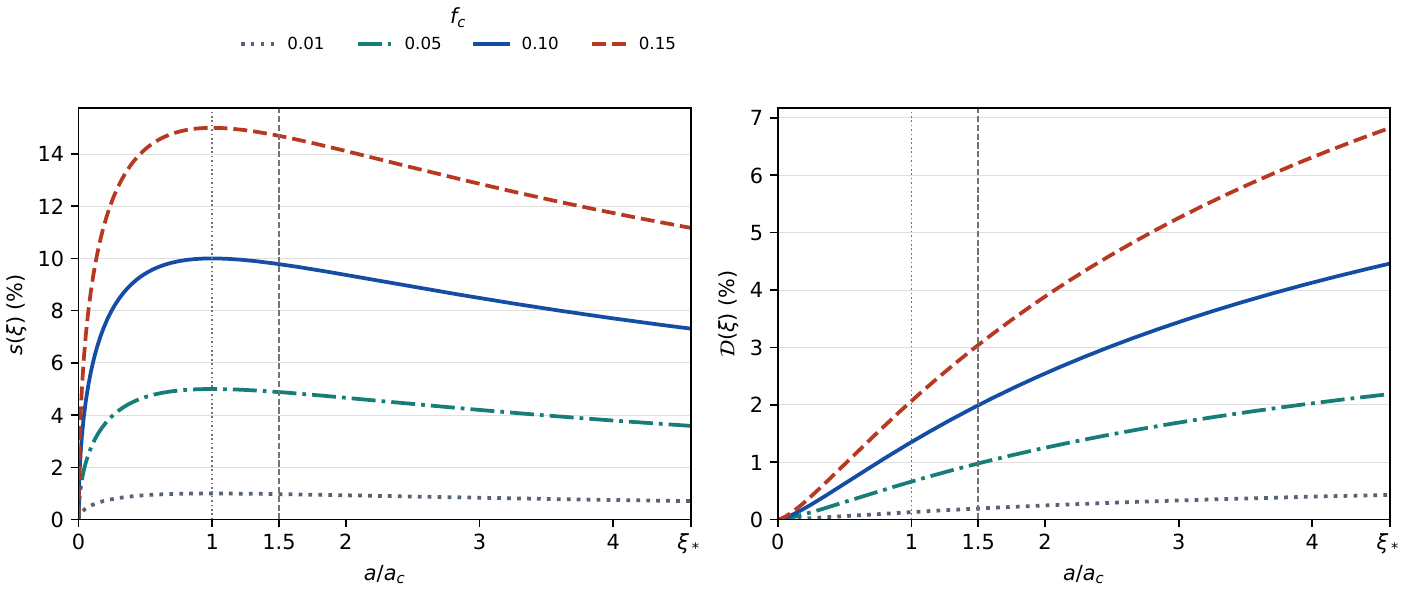}
\caption{Galileon fraction (left) and cumulative sound-horizon reduction defined in Eq.~\eqref{cumdef} (right). The dotted and dashed lines mark the primordial maximum and matter--radiation equality, respectively. All curves end at photon decoupling.}\label{fig:acoustic}
\end{figure}

Figure~\ref{fig:acoustic} illustrates the accumulation of the
sound-horizon reduction. For $f_c=0.10$, we find
\begin{equation}
\frac{\mathcal D(1)}{\mathcal D(\xi_*)}\simeq 0.303.
\end{equation}
Nearly $70\%$ of the reduction thus occurs after the maximum.
The gradual decline of the Galileon fraction sustains an enhanced
expansion rate relative to the reference until decoupling, highlighting
the importance of the duration of the EDE episode and motivating an
investigation of its impact on CMB perturbations.

\subsection{Torsion and matter clustering}

Given the dependence of clustering constraints on data and
cosmological assumptions \cite{WrightKiDSLegacy,DESY6Clustering},
we examine whether a higher $H_0$ can accompany weaker matter
clustering. To distinguish the reduced Hubble constant from
the logarithmic derivative $h$, we define
\begin{equation}
 h_0=\frac{H_0}{100\,\mathrm{km\,s^{-1}\,Mpc^{-1}}},\qquad
 \omega_m=\Omega_{m0}h_0^2,\qquad
 S_8=\sigma_8\sqrt{\frac{\Omega_{m0}}{0.3}}.
\end{equation}
In terms of the present linear matter power spectrum the variance is
\begin{equation}
 \sigma_8^2=\frac{1}{2\pi^2}\int_0^\infty k^2P_m(k,0)
 W_{\rm TH}^2(kR_8)\,\dd k,
\end{equation}
where the smoothing radius and the top-hat window function are
\begin{equation}
 R_8=8h_0^{-1}\,\mathrm{Mpc},\qquad
 W_{\rm TH}(x)=3\,\frac{\sin x-x\cos x}{x^3}.
\end{equation}
Eliminating $\Omega_{m0}$ between the above definitions gives the exact relation
\begin{equation}\label{Sratio}
 \frac{S_8}{S_8^{\rm ref}}=
 \frac{\sigma_8}{\sigma_8^{\rm ref}}
 \left(\frac{\omega_m}{\omega_m^{\rm ref}}\right)^{1/2}
 \frac{H_0^{\rm ref}}{H_0}.
\end{equation}
Consequently, for $H_0>H_0^{\rm ref}$ the clustering amplitude decreases relative to the reference cosmology if and only if
\begin{equation}\label{Scondition}
 \frac{\sigma_8}{\sigma_8^{\rm ref}}
 \left(\frac{\omega_m}{\omega_m^{\rm ref}}\right)^{1/2}
 <\frac{H_0}{H_0^{\rm ref}}.
\end{equation}
At fixed physical matter density, $\Omega_m\propto H_0^{-2}$.
A higher $H_0$ therefore lowers $S_8$ only if the fractional
increase in $\sigma_8$ is smaller than that in $H_0$.
Enhanced small-scale matter power can compensate for the
reduction in $\Omega_m$ \cite{Hill2020,Ivanov2020}.

Although $Q_T/\Mp^2>1$ in Fig.~\ref{fig:kin39}, the
Galileon contribution to $\Theta$ prevents us from identifying
the effective gravitational coupling governing matter growth
with $G/F$. The parameter $G$ in Eq.~\eqref{act} is the bare
coupling; its relation to the locally measured Newton constant
requires a separate analysis of the scalar gravitational
response and possible screening. The physical-density
normalization employed here is therefore conditional on
the chosen bare coupling.

To isolate the background effect on matter growth, we evolve
dust perturbations in general relativity with a smooth effective
component reproducing each reconstructed $H(a)$. At fixed
acoustic angle and $u_J=1.25$, the models with $m=0.37$, $0.39$
and $0.41$ yield present-day reductions in $D^2$ of $14.69\%$,
$14.96\%$ and $15.25\%$, respectively, for common initial
conditions $D(a_i)=D'(a_i)=1$ at $a_i=0.01$, where the prime
denotes differentiation with respect to $\ln a$.
For $m=0.39$, the reduction reaches about $5.0\%$ at $z=3$.
The corresponding growth equations and results are presented
in Appendix~H of the Supplemental Material.

A full determination of $S_8$, however, requires the matter
transfer function evolved from consistent primordial initial
conditions and the density variance on the comoving scale
$R_8=8\,h_0^{-1}\,\mathrm{Mpc}$.

\subsection{Connection with imperfect dark energy at equality}\label{sec:idee}

Zumalac\'arregui \cite{Zumalacarregui2020} suggested that the
imperfect dark energy at equality (IDEE) mechanism could extend
beyond Horndeski gravity. In our model, the cubic Galileon drives
this mechanism, while the torsion correction shifts the primordial
maximum and modifies the perturbations.

In the cubic metric limit, varying the conserved charge at fixed
fluid densities and $c_2$ changes the right-hand side of
Eq.~\eqref{implicit} by a factor proportional to $|J_0|^{3/2}$.
Since $q_c=2/3$ independently of the charge, logarithmic
differentiation at the maximum gives
\begin{equation}
 \left(1+\frac{5f_c}{4(1-f_c)}\right)\dd\ln f_c
 =\frac32\,\dd\ln|J_0|.
\end{equation}
The corresponding sensitivities are
\begin{equation}\label{chargeresponse}
 \frac{\partial\ln a_c}{\partial\ln|J_0|}=0,\qquad
 \frac{\partial\ln f_c}{\partial\ln|J_0|}
 =\frac{6(1-f_c)}{4+f_c}.
\end{equation}
For $f_c=0.10$, a $1\%$ increase in $|J_0|$ raises the peak
fraction by approximately $1.32\%$. Thus, the matter--radiation
transition fixes the epoch of the maximum, while its amplitude
depends on the initial scalar velocity.

Restoring the canonical term leads to the asymptotic de Sitter
state, whose normalization constrains the torsion-induced peak
displacement through Eq.~\eqref{hier}. Unlike the enhanced early
gravity mechanism of Ref.~\cite{Zumalacarregui2020}, the square-root
correction leaves the entire background evolution unchanged,
with $F\to1$ at early times. Varying $\kappa$ therefore modifies
the perturbations without further reducing the sound horizon
at fixed acoustic endpoints.

\subsection{Primordial modes and observables}
\label{sec:primordial}

The main restriction on the metric cubic Galileon arises near
horizon entry, when scalar fluctuations induce scale-dependent
modifications of the CMB anisotropies. For the minimally coupled
IDEE models of Ref.~\cite{Zumalacarregui2020}, Planck and BAO
constraints restrict the initial Galileon abundance sufficiently
to prevent a substantial alleviation of the Hubble tension.
This initial abundance should be distinguished from the peak
fraction $f_c$. Extending these constraints to nonlinear torsion
gravity requires a separate perturbation analysis.

Although Eq.~\eqref{hier} establishes the early-time suppression
of the torsion fraction for fixed $m<1/2$, its contribution to
the perturbation equations need not be negligible.
For the square-root model, during radiation domination
($H\propto a^{-2}$), we have
\begin{equation}
F-1=\frac{\kappa}{2\sqrt{6}\,H}\propto a^2,
\qquad
\left(\frac{k}{aH}\right)^2\propto a^2.
\end{equation}
At fixed nonzero comoving wavenumber, their ratio remains finite,
\begin{equation}
\frac{F-1}{(k/aH)^2}
=\frac{\kappa a^2H}{2\sqrt{6}\,k^2}
=\mathcal O(a^0).
\end{equation}
Such a contribution may survive in the primordial limit,
depending on the antisymmetric constraints and the admissible
initial conditions. The short-wavelength stability conditions
of Sec.~\ref{sec:stable} alone cannot exclude tachyonic
amplification near horizon entry.

To examine primordial regularity, we introduce $x=k/(aH)$
and use $\Delta\chi=-k^2\chi$ in the antisymmetric
constraint~\eqref{eq:boostlaplacian}. For $f_{TT}\ne0$, we obtain
\begin{equation}\label{eq:longboost}
-xk\chi=3(\zeta'-n-h\zeta)-\frac{b}{H},
\end{equation}
where $k\chi$ is the longitudinal boost amplitude. Since
$x\to0$ during radiation domination towards the past,
boundedness of $k\chi$ in the chosen frame requires the right-hand
side to vanish at least as $\mathcal O(x)$. Otherwise, a nonzero
limiting value induces a divergence proportional to $x^{-1}$.
Primordial regularity therefore constrains the combined
evolution of the curvature, lapse and shift perturbations.

This constraint is absent in TEGR, where the scalar boost
variation vanishes identically. Since Eq.~\eqref{eq:longboost}
was obtained by cancelling $f_{TT}$, the linear torsion case
must be derived directly from the original action.
For nonlinear $f(T)$, boundedness of the longitudinal boost
is a necessary, but not sufficient, condition for regular
primordial perturbations in the chosen frame. In particular, the
existence of a nontrivial regular adiabatic mode has not been
established by these conditions. It requires solving the full
finite-wavelength system with consistent primordial data;
the nonlinear Lorentz sector requires a separate analysis.

\subsection{Comparison with the tracker}\label{comparison13}

To distinguish the primordial reduction of the sound horizon
from the late-time expansion response, we vary the scalar charge
at fixed $m=0.39$, $H_{\rm G}$ and physical fluid densities.
Since $C_J\propto|J_0|^{-1}$ at fixed scalar couplings, we write
\begin{equation}
 u_J=\frac{|J_0|}{|J_{0,\rm fid}|},\qquad
 r=\frac{2}{1+\sqrt{1+4u_J H/(C_{J,\rm fid}a^3)}} .
\end{equation}
where $\mathrm{fid}$ denotes the reference solution of
Sec.~\ref{ex39}. For $u_J=0$, we recover the nontrivial tracker
$r=1$, on which $\Omega_\phi\propto H^{-4}$ grows monotonically.
The primordial maximum therefore disappears, while the scalar
contribution to late-time acceleration persists.

Using the acoustic parameters of Table~\ref{tab:acoustic},
we adopt a flat $\Lambda$CDM reference with identical physical
densities and $H_0^{\rm ref}=67.4\,\mathrm{km\,s^{-1}\,Mpc^{-1}}$.
The charged solution reproduces the reference acoustic angle
$100\theta_*=1.03623$. We then reduce the charge either at fixed
torsion coupling $K=\kappa(6H_{100}^2)^{m-1}$ or at fixed
acoustic angle, adjusting $K$ in the latter case.

\begin{table}[htbp]
\centering
\begin{tabular}{lrrrrr}
\toprule
Background & $K$ & $H_0$ & $r_*$ & $D_M(z_*)$ & $100\theta_*$\\
\midrule
Flat $\Lambda$CDM & --- & 67.400 &145.199 &14012.33 &1.03623\\
Charged solution &1.39006 &70.366 &142.498 &13751.65 &1.03623\\
Tracker, fixed $K$ &1.39006 &70.296 &145.199 &13776.13 &1.05399\\
Tracker, fixed $\theta_*$ &1.03708 &66.498 &145.199 &14012.33 &1.03623\\
\bottomrule
\end{tabular}
\caption{Background comparison at fixed decoupling redshift. Distances are in Mpc and $H_0$ is in $\mathrm{km\,s^{-1}\,Mpc^{-1}}$. The last two rows differ only in the torsion coupling.}\label{tab:tracker13}
\end{table}

At fixed $K$, removing the charge increases the sound horizon
by $2.70$ Mpc and the acoustic angle by approximately $1.7\%$,
while lowering $H_0$ by only $0.070\,\mathrm{km\,s^{-1}\,Mpc^{-1}}$.
Restoring the reference angle requires a smaller torsion coupling
on the tracker, yielding a difference in $H_0$ of
$3.87\,\mathrm{km\,s^{-1}\,Mpc^{-1}}$ between the charged and
tracker solutions. Thus, although $H_0$ is nearly insensitive
to the charge at fixed couplings, the primordial episode
allows a higher $H_0$ at fixed acoustic angle for this comparison.

\begin{figure}[tb]\centering
\includegraphics[width=\linewidth]{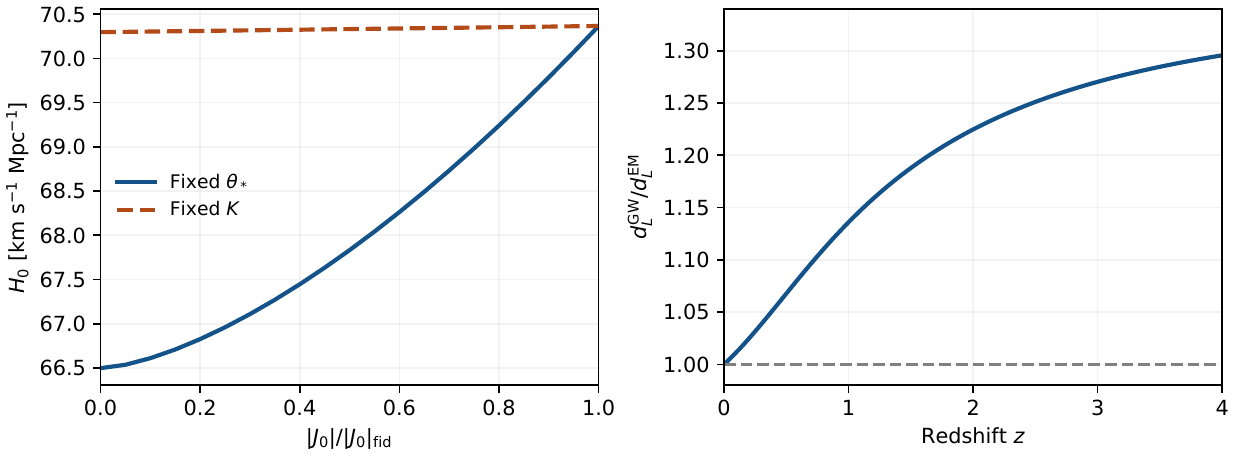}
\caption{Left: present expansion rate as a function of the scalar charge at fixed torsion coupling and fixed acoustic angle. Both curves intersect at the charged reference solution. Right: gravitational-wave to electromagnetic luminosity-distance ratio for the charged reference solution, accounting only for propagation effects. The horizontal line denotes the TEGR limit.}\label{fig:control13}
\end{figure}

\subsection{Gravitational-wave propagation}

The right panel of Fig.~\ref{fig:control13} shows the modified
gravitational-wave propagation along the charged reference
solution, for which $r_d\simeq145.14\,\mathrm{Mpc}$ and
$F(0)\simeq1.832$. Equation~\eqref{eq:display043} gives
\begin{equation}
\left.\frac{d_L^{\rm GW}}{d_L^{\rm EM}}\right|_{z=1}\simeq1.136,
\qquad
\left.\frac{d_L^{\rm GW}}{d_L^{\rm EM}}\right|_{z=2}\simeq1.225.
\end{equation}
The ratio departs significantly from unity and approaches
$\sqrt{F(0)}\simeq1.354$ at high redshift. This prediction
assumes standard gravitational-wave generation and geometric-optics
propagation. Its comparison with standard-siren observations
also requires matching the gravitational coupling to local
measurements and consistently calibrating the sources.

\subsection{Scalar propagation near the tracker}
\label{sec:luminal}

The scalar charge controls both the primordial maximum and the
approach to the tracker, thereby affecting scalar propagation.
Setting $Z=2-r$, Eq.~\eqref{csfull} and current conservation give
\begin{align}
c_S^2-1&=\frac{4F(d-1-s/F)}{3(2FZ+s)},\\
Zd&=3r-3-h.
\end{align}
Since $F>0$ and $2FZ+s>0$, we obtain
\begin{equation}\label{eq:luminal}
c_S^2\leq1
\quad\Longleftrightarrow\quad
4r\leq 5+h+Zs/F,
\end{equation}
with equality when the scalar and matter characteristic cones
coincide in the short-wavelength limit. In the limit of negligible
scalar and torsion fractions, luminal propagation occurs at
$r=3/4$ during radiation domination and $r=7/8$ during matter
domination. Once acceleration begins, $h>-1$ ensures strict
subluminality on the physical branch.

For the charged reference solution, the scalar speed exceeds
unity over $0.9023<z<1.5880$, reaching $c_S^2=1.03125$
at $a=0.45093$, while the kinetic and gradient coefficients
remain positive. Increasing the charge delays the approach
to the tracker and reduces the maximum speed near this solution.

To determine the luminal threshold at fixed acoustic angle,
we vary $(m,u_J)$ while keeping the physical fluid densities
and $H_{\rm G}/H_{100}$ fixed and adjusting $K$ accordingly.
Table~\ref{tab:luminal} reports the critical charges for which
the maximum of $c_S^2$ equals unity.

\begin{table}[tb]
\centering
\begin{tabular}{rrrrrr}
\toprule
\(m\)&\(u_{J,\mathrm{crit}}\)&\(K\)&\(100 f_{\rm EDE}\)&\(H_0\)&\(z(c_S^2=1)\)\\
\midrule
0.35&1.17596&1.10669&5.360&72.180&1.201\\
0.37&1.20234&1.28069&5.529&72.005&1.184\\
0.39&1.23257&1.51941&5.724&71.844&1.166\\
0.41&1.26779&1.86670&5.953&71.706&1.145\\
0.43&1.30978&2.41707&6.228&71.600&1.122\\
\bottomrule
\end{tabular}
\caption{Luminal thresholds obtained by imposing $\max(c_S^2)=1$ at fixed acoustic angle $100\theta_*=1.036226$ and decoupling redshift $z_*=1090$. The expansion rate $H_0$ is in $\mathrm{km\,s^{-1}\,Mpc^{-1}}$.}\label{tab:luminal}
\end{table}

For $m=0.39$ and $u_J=1.25$, acoustic-angle matching gives
$K=1.52959166$, $H_0=71.9623\,\mathrm{km\,s^{-1}\,Mpc^{-1}}$
and $f_{\rm EDE}\simeq5.84\%$, with a numerical maximum
$c_S^2\simeq0.99774$. To check subluminality beyond the
sampled epochs, we use the background equations and
$\mathcal B=3\Omega_m+4\Omega_r$ to rewrite
Eq.~\eqref{eq:luminal} as
\begin{equation}
 c_S^2\leq1\quad\Longleftrightarrow\quad
 \mathcal B-3(1-r)(2A_T-s)-(1+s/F)(2A_TZ+s)\leq0 .
 \label{eq:luminal-sign}
\end{equation}
At early times, the identity
\begin{equation}
 (2A_T Z+s)(2+h)= Z[4(1-m)y+\Omega_m]+s(5-Z^2)>0 .
\end{equation}
implies $h>-2$. Since $r$ increases monotonically and
$r(0.2)=0.49643$, Eq.~\eqref{eq:luminal} ensures subluminality
for $a\leq0.2$.

For $a\geq1$, the Friedmann constraint bounds the expression
in Eq.~\eqref{eq:luminal-sign} from above by
$2-2(2-m)y-(2+r)s$. Using $r^3s=(H_{\rm G}/H)^4$ and $r\geq3/4$,
a sufficient condition is
\begin{equation}
 (2-m)y+\frac{11}{8}(H_{\rm G}/H)^4>1 .
\end{equation}
The left-hand side equals $1.430$ at $a=1$ and increases
thereafter.

On the intermediate interval, the monotonicity of $H$ and $r$
provides the bounds
\begin{equation}
 s_-=\frac{(H_{\rm G}/H_i)^4}{r_{i+1}^3}\leq s\leq
 \frac{(H_{\rm G}/H_{i+1})^4}{r_i^3}=s_+
\end{equation}
on each cell $[a_i,a_{i+1}]$. Denoting by $\mathcal B_+$ the
upper bound obtained from the weighted fluid density at $a_i$
divided by $3\Mp^2H_{i+1}^2$, we bound the expression
in Eq.~\eqref{eq:luminal-sign} by
\begin{equation}
 \mathcal B_+-6(1-r_{i+1})A_{T,i+1}+3(1-r_i)s_+
 -(1+s_-/F_{i+1})[2A_{T,i+1}(2-r_{i+1})+s_-].
\end{equation}
The largest upper bound over $0.2\leq a\leq1$ is
$-5.86\times10^{-3}$. Combined with the early- and late-time
analytical bounds and the stability conditions of
Sec.~\ref{sec:stable}, this supports $0<c_S^2<1$ throughout
the trajectory. The values of $H_0$ in Table~\ref{tab:luminal}
are obtained from background acoustic-angle matching.

For the subluminal solution with $m=0.39$ and $u_J=1.25$,
the present tensor normalization and its logarithmic derivative are
\begin{equation}\label{eq:benchmarkF}
 F_0\simeq1.89119,\qquad
 \left.\frac{\dd\ln F}{\dd N}\right|_0\simeq0.22724.
\end{equation}
The sizeable departure from the TEGR tensor normalization
reinforces the need for an independent determination of
the local gravitational coupling.

\section{Discussion and conclusions}\label{sec:conclusion}
We have studied the non-tracker branch of a shift-symmetric
cubic Galileon in $f(T)$ gravity, in which a conserved scalar
charge links the primordial EDE episode to late-time acceleration.

In the cubic-dominated metric limit the scalar fraction reaches
its maximum at $a_c=2a_{\rm eq}/3$, independently of the amplitude,
even when scalar backreaction is retained. Increasing the peak
fraction broadens the episode without shifting its maximum.
The canonical kinetic term delays the peak, whereas positive
power-law torsion advances it and narrows the cubic profile.
At fixed de Sitter normalization the respective displacements
scale as $(H_d/H_c)^{4/3}$ and $(H_d/H_c)^{2(1-m)}$.
Their asymptotic hierarchy therefore changes at $m=1/3$,
but both are suppressed at large $H_c/H_d$ for fixed $m<1/2$.
The exact cancellation at finite hierarchy depends on the
normalization adopted.

The Friedmann constraint and the conserved charge determine a
unique positive Hubble rate at each scale factor. On the selected
expanding branch, it decreases monotonically towards the unique
de Sitter attractor. The leading charge-dependent correction
scales as $a^{-3}$ and is therefore degenerate with pressureless
matter at the background level; the clustering properties need
not coincide.

Retaining all six Lorentz components in the quadratic tetrad
action reveals the scalar boost constraint, transverse
boost--rotation mixing and the spatial boundary contribution of
the longitudinal rotation. The reduced action yields the
charge-independent sufficient stability conditions in
Eq.~\eqref{domain}. These constrain the resolved short-wavelength
modes, not the full nonlinear degrees of freedom or the
finite-wavelength mass terms. The first-order Hamiltonian
formulation remains regular at the velocity-matrix degeneracy,
without implying positivity of the density-only kinetic matrix
at all wavelengths. Numerical examples outside the
sufficient domain can retain positive coefficients at the sampled
epochs, while Fig.~\ref{fig:scan} exhibits a transient gradient
instability despite positive primordial and de Sitter limits.
The square-root correction $f(T)=T+\kappa\sqrt T$ is particularly
instructive: it preserves the entire homogeneous expansion
while modifying the kinetic and gradient coefficients.

The acoustic analysis shows that the sound-horizon reduction
depends on the duration of EDE as well as its peak abundance. On the cubic metric boundary,
$f_c=0.10$ reduces the sound horizon by $4.46\%$ at fixed
decoupling redshift, with nearly $70\%$ of that reduction
accumulated after the peak. The comparison with the tracker
demonstrates that the charge can enable a higher $H_0$ at fixed
acoustic angle when the torsion coupling is adjusted, although
the effect on $H_0$ at fixed couplings is small. The modified
damping of tensor modes supplies an independent probe of the
late-time gravitational normalization.

The scalar charge also controls the onset of the tracker regime.
For $m=0.39$, increasing the charge and matching the reference
acoustic angle gives an illustrative solution with
$f_c\simeq5.84\%$ and
$H_0\simeq71.96\,\mathrm{km\,s^{-1}\,Mpc^{-1}}$ whose
short-wavelength scalar speed remains subluminal throughout
the trajectory according to the bounds in Sec.~\ref{sec:luminal}.
This is a background acoustic comparison, not a joint
observational fit or a determination of the locally measured
Hubble constant.

Whether this extension alleviates the observational difficulties
of minimal IDEE \cite{Zumalacarregui2020} remains open. It requires
regular primordial initial conditions, finite-wavelength
predictions for the CMB and matter power spectra, and a
consistent treatment of the gravitational normalization.
The nonlinear Lorentz constraint structure also warrants
a separate analysis.
\begin{acknowledgments}
\textbf{AI disclosure.} ChatGPT 6.2 (OpenAI) was used to assist with LaTeX preparation, manuscript editing, selected numerical calculations, and the preparation of Python scripts for plotting. The author takes responsibility for the final manuscript, the code, and the reported results.
\end{acknowledgments}

\section*{Code Availability Statement}
The Python scripts used to reproduce the background evolution,
stability analysis and acoustic comparisons are available from
the author upon reasonable request.

\section*{Data Availability Statement}
The numerical data underlying the tables and figures presented
in this work are available from the author upon reasonable request.

\bibliographystyle{jsty3-author}
\bibliography{references}

@article{Planck:2018vyg,
  author        = {Aghanim, N. and others},
  collaboration = {Planck},
  title         = {{Planck 2018 results. VI. Cosmological parameters}},
  journal       = {Astron. Astrophys.},
  volume        = {641},
  pages         = {A6},
  year          = {2020},
  doi           = {10.1051/0004-6361/201833910},
  eprint        = {1807.06209},
  archivePrefix = {arXiv},
  primaryClass  = {astro-ph.CO}
}

@article{Riess:2021jrx,
  author        = {Riess, Adam G. and others},
  title         = {{A Comprehensive Measurement of the Local Value of the Hubble Constant with 1 km s$^{-1}$ Mpc$^{-1}$ Uncertainty from the Hubble Space Telescope and the SH0ES Team}},
  journal       = {Astrophys. J. Lett.},
  volume        = {934},
  number        = {1},
  pages         = {L7},
  year          = {2022},
  doi           = {10.3847/2041-8213/ac5c5b},
  eprint        = {2112.04510},
  archivePrefix = {arXiv},
  primaryClass  = {astro-ph.CO}
}

@article{DiValentino:2021izs,
  author        = {Di Valentino, Eleonora and others},
  title         = {{In the realm of the Hubble tension---a review of solutions}},
  journal       = {Class. Quant. Grav.},
  volume        = {38},
  number        = {15},
  pages         = {153001},
  year          = {2021},
  doi           = {10.1088/1361-6382/ac086d},
  eprint        = {2103.01183},
  archivePrefix = {arXiv},
  primaryClass  = {astro-ph.CO}
}

@article{Abdalla:2022yfr,
  author        = {Abdalla, Elcio and others},
  title         = {{Cosmology intertwined: A review of the particle physics, astrophysics, and cosmology associated with the cosmological tensions and anomalies}},
  journal       = {JHEAp},
  volume        = {34},
  pages         = {49--211},
  year          = {2022},
  doi           = {10.1016/j.jheap.2022.04.002},
  eprint        = {2203.06142},
  archivePrefix = {arXiv},
  primaryClass  = {astro-ph.CO}
}

@article{Karwal:2016vyq,
  author        = {Karwal, Tanvi and Kamionkowski, Marc},
  title         = {{Early dark energy, the Hubble-parameter tension, and the string axiverse}},
  journal       = {Phys. Rev. D},
  volume        = {94},
  number        = {10},
  pages         = {103523},
  year          = {2016},
  doi           = {10.1103/PhysRevD.94.103523},
  eprint        = {1608.01309},
  archivePrefix = {arXiv},
  primaryClass  = {astro-ph.CO}
}

@article{Poulin:2018cxd,
  author        = {Poulin, Vivian and Smith, Tristan L. and Karwal, Tanvi and Kamionkowski, Marc},
  title         = {{Early Dark Energy Can Resolve the Hubble Tension}},
  journal       = {Phys. Rev. Lett.},
  volume        = {122},
  number        = {22},
  pages         = {221301},
  year          = {2019},
  doi           = {10.1103/PhysRevLett.122.221301},
  eprint        = {1811.04083},
  archivePrefix = {arXiv},
  primaryClass  = {astro-ph.CO}
}

@article{Agrawal:2019lmo,
  author        = {Agrawal, Prateek and Cyr-Racine, Francis-Yan and Pinner, David and Randall, Lisa},
  title         = {{Rock 'n' Roll Solutions to the Hubble Tension}},
  journal       = {Phys. Dark Univ.},
  volume        = {42},
  pages         = {101347},
  year          = {2023},
  doi           = {10.1016/j.dark.2023.101347},
  eprint        = {1904.01016},
  archivePrefix = {arXiv},
  primaryClass  = {astro-ph.CO}
}

@article{Niedermann:2019olb,
  author        = {Niedermann, Florian and Sloth, Martin S.},
  title         = {{New Early Dark Energy}},
  journal       = {Phys. Rev. D},
  volume        = {102},
  number        = {6},
  pages         = {063527},
  year          = {2020},
  doi           = {10.1103/PhysRevD.102.063527},
  eprint        = {1910.10739},
  archivePrefix = {arXiv},
  primaryClass  = {astro-ph.CO}
}

@article{Poulin:2023lkg,
  author        = {Poulin, Vivian and Smith, Tristan L. and Karwal, Tanvi},
  title         = {{The Ups and Downs of Early Dark Energy solutions to the Hubble tension: A review of models, hints and constraints circa 2023}},
  journal       = {Phys. Dark Univ.},
  volume        = {42},
  pages         = {101348},
  year          = {2023},
  doi           = {10.1016/j.dark.2023.101348},
  eprint        = {2302.09032},
  archivePrefix = {arXiv},
  primaryClass  = {astro-ph.CO}
}

@article{Geng:2011aj,
  author        = {Geng, Chao-Qiang and Lee, Chung-Chi and Saridakis, Emmanuel N. and Wu, Yi-Peng},
  title         = {{``Teleparallel'' Dark Energy}},
  journal       = {Phys. Lett. B},
  volume        = {704},
  pages         = {384--387},
  year          = {2011},
  doi           = {10.1016/j.physletb.2011.09.082},
  eprint        = {1109.1092},
  archivePrefix = {arXiv},
  primaryClass  = {hep-th}
}

@article{Bahamonde:2015hza,
  author        = {Bahamonde, Sebastian and B{\"o}hmer, Christian G. and Wright, Matthew},
  title         = {{Modified teleparallel theories of gravity}},
  journal       = {Phys. Rev. D},
  volume        = {92},
  number        = {10},
  pages         = {104042},
  year          = {2015},
  doi           = {10.1103/PhysRevD.92.104042},
  eprint        = {1508.05120},
  archivePrefix = {arXiv},
  primaryClass  = {gr-qc}
}

@article{Bahamonde:2021gfp,
  author        = {Bahamonde, Sebastian and Dialektopoulos, Konstantinos F. and Escamilla-Rivera, Celia and Farrugia, Gabriel and Gakis, Viktor and Hendry, Martin and Hohmann, Manuel and Levi Said, Jackson and Mifsud, Jurgen and Di Valentino, Eleonora},
  title         = {{Teleparallel Gravity: From Theory to Cosmology}},
  journal       = {Rept. Prog. Phys.},
  volume        = {86},
  number        = {2},
  pages         = {026901},
  year          = {2023},
  doi           = {10.1088/1361-6633/ac9cef},
  eprint        = {2106.13793},
  archivePrefix = {arXiv},
  primaryClass  = {gr-qc}
}

@article{Nicolis:2008in,
  author        = {Nicolis, Alberto and Rattazzi, Riccardo and Trincherini, Enrico},
  title         = {{The Galileon as a local modification of gravity}},
  journal       = {Phys. Rev. D},
  volume        = {79},
  pages         = {064036},
  year          = {2009},
  doi           = {10.1103/PhysRevD.79.064036},
  eprint        = {0811.2197},
  archivePrefix = {arXiv},
  primaryClass  = {hep-th}
}

@article{Deffayet:2009wt,
  author        = {Deffayet, C. and Esposito-Farese, G. and Vikman, A.},
  title         = {{Covariant Galileon}},
  journal       = {Phys. Rev. D},
  volume        = {79},
  pages         = {084003},
  year          = {2009},
  doi           = {10.1103/PhysRevD.79.084003},
  eprint        = {0901.1314},
  archivePrefix = {arXiv},
  primaryClass  = {hep-th}
}

@article{Deffayet:2010qz,
  author        = {Deffayet, C. and Pujolas, Oriol and Sawicki, Ignacy and Vikman, Alexander},
  title         = {{Imperfect Dark Energy from Kinetic Gravity Braiding}},
  journal       = {JCAP},
  volume={2010}, number={10},
  pages         = {026},
  year          = {2010},
  doi           = {10.1088/1475-7516/2010/10/026},
  eprint        = {1008.0048},
  archivePrefix = {arXiv},
  primaryClass  = {hep-th}
}

@article{DeFelice:2010pv,
  author        = {De Felice, Antonio and Tsujikawa, Shinji},
  title         = {{Cosmology of a covariant Galileon field}},
  journal       = {Phys. Rev. Lett.},
  volume        = {105},
  pages         = {111301},
  year          = {2010},
  doi           = {10.1103/PhysRevLett.105.111301},
  eprint        = {1007.2700},
  archivePrefix = {arXiv},
  primaryClass  = {astro-ph.CO}
}

@article{Boumaza2021,author={Boumaza, Hamza},title={Cosmology of cubic galileon in modified teleparallel gravity},journal={Eur. Phys. J. C},volume={81},pages={114},year={2021},doi={10.1140/epjc/s10052-021-08916-0}}

@article{Zumalacarregui2020,author={Zumalac\'arregui, Miguel},title={Gravity in the era of equality: Towards solutions to the Hubble problem without fine-tuned initial conditions},journal={Phys. Rev. D},volume={102},pages={023523},year={2020},doi={10.1103/PhysRevD.102.023523},eprint={2003.06396},archivePrefix={arXiv}}

@article{Chow2009,author={Chow, Nathan and Khoury, Justin},title={Galileon cosmology},journal={Phys. Rev. D},volume={80},pages={024037},year={2009},doi={10.1103/PhysRevD.80.024037}}

@article{Dent2011,author={Dent, James B. and Dutta, Sourish and Saridakis, Emmanuel N.},title={f(T) gravity mimicking dynamical dark energy. Background and perturbation analysis},journal={JCAP},volume={2011}, number={01},pages={009},year={2011},doi={10.1088/1475-7516/2011/01/009},eprint={1010.2215},archivePrefix={arXiv}}

@article{Heisenberg2024,author={Heisenberg, Lavinia and Hohmann, Manuel and Kuhn, Simon},title={Cosmological teleparallel perturbations},journal={JCAP},volume={2024}, number={03},pages={063},year={2024},doi={10.1088/1475-7516/2024/03/063},eprint={2311.05495},archivePrefix={arXiv}}

@article{Davlataliev2026,author={Davlataliev, Akbar and Nosirov, Abdurakhmon and Yunusov, Odil and Ahmedov, Bobomurat and Said, Jackson Levi},title={Cosmological Constraints on Minimal Cubic Galileon Models in Teleparallel Gravity},journal={Phys. Rev. D (accepted)},year={2026},doi={10.1103/vvxq-hbzz},eprint={2606.19905},archivePrefix={arXiv}}

@article{Kobayashi2011,author={Kobayashi, Tsutomu and Yamaguchi, Masahide and Yokoyama, Jun'ichi},title={Generalized G-inflation: Inflation with the most general second-order field equations},journal={Prog. Theor. Phys.},volume={126},pages={511--529},year={2011},doi={10.1143/PTP.126.511},eprint={1105.5723},archivePrefix={arXiv}}

@article{Horndeski1974,author={Horndeski, Gregory Walter},title={Second-order scalar-tensor field equations in a four-dimensional space},journal={Int. J. Theor. Phys.},volume={10},pages={363--384},year={1974},doi={10.1007/BF01807638}}

@article{Linder2010,author={Linder, Eric V.},title={Einstein's other gravity and the acceleration of the Universe},journal={Phys. Rev. D},volume={81},pages={127301},year={2010},doi={10.1103/PhysRevD.81.127301}}

@article{Schutz1970,author={Schutz, Bernard F.},title={Perfect Fluids in General Relativity: Velocity Potentials and a Variational Principle},journal={Phys. Rev. D},volume={2},pages={2762--2773},year={1970},doi={10.1103/PhysRevD.2.2762}}

@article{Krsak2016,author={Kr\v{s}\v{s}\'ak, Martin and Saridakis, Emmanuel N.},title={The covariant formulation of f(T) gravity},journal={Class. Quant. Grav.},volume={33},pages={115009},year={2016},doi={10.1088/0264-9381/33/11/115009},eprint={1510.08432},archivePrefix={arXiv}}

@article{Renk2017,author={Renk, Janina and Zumalac\'arregui, Miguel and Montanari, Francesco and Barreira, Alexandre},title={Galileon Gravity in Light of ISW, CMB, BAO and $H_0$ data},journal={JCAP},year={2017},volume={2017}, number={10},pages={020},doi={10.1088/1475-7516/2017/10/020},eprint={1707.02263},archivePrefix={arXiv}}

@article{Barreira2014,author={Barreira, Alexandre and Li, Baojiu and Baugh, Carlton M. and Pascoli, Silvia},title={The observational status of Galileon gravity after Planck},journal={JCAP},volume={2014}, number={08},pages={059},year={2014},doi={10.1088/1475-7516/2014/08/059}}

@article{Nesseris2010,author={Nesseris, Savvas and De Felice, Antonio and Tsujikawa, Shinji},title={Observational constraints on Galileon cosmology},journal={Phys. Rev. D},volume={82},pages={124054},year={2010},doi={10.1103/PhysRevD.82.124054}}

@article{DeFeliceKase2011,author={De Felice, Antonio and Kase, Ryotaro and Tsujikawa, Shinji},title={Matter perturbations in Galileon cosmology},journal={Phys. Rev. D},volume={83},pages={043515},year={2011},doi={10.1103/PhysRevD.83.043515}}

@article{DeFelice2011,author={De Felice, Antonio and Tsujikawa, Shinji},title={Generalized Galileon cosmology},journal={Phys. Rev. D},volume={84},pages={124029},year={2011},doi={10.1103/PhysRevD.84.124029},eprint={1008.4236},archivePrefix={arXiv}}

@article{Hill2020,author={Hill, J. Colin and McDonough, Evan and Toomey, Michael W. and Alexander, Stephon},title={Early dark energy does not restore cosmological concordance},journal={Phys. Rev. D},volume={102},pages={043507},year={2020},doi={10.1103/PhysRevD.102.043507}}

@article{Ivanov2020,author={Ivanov, Mikhail M. and McDonough, Evan and Hill, J. Colin and Simonovi\'c, Marko and Toomey, Michael W. and Alexander, Stephon and Zaldarriaga, Matias},title={Constraining early dark energy with large-scale structure},journal={Phys. Rev. D},volume={102},pages={103502},year={2020},doi={10.1103/PhysRevD.102.103502}}

@article{Golovnev2018,author={Golovnev, Alexey and Koivisto, Tomi},title={Cosmological perturbations in modified teleparallel gravity models},journal={JCAP},volume={2018}, number={11},pages={012},year={2018},doi={10.1088/1475-7516/2018/11/012}}

@article{Izumi2013,author={Izumi, Keisuke and Ong, Yen Chin},title={Cosmological perturbation in $f(T)$ gravity revisited},journal={JCAP},volume={2013}, number={06},pages={029},year={2013},doi={10.1088/1475-7516/2013/06/029},eprint={1212.5774},archivePrefix={arXiv}}

@article{Jimenez2021,author={Beltr\'an Jim\'enez, Jose and Golovnev, Alexey and Koivisto, Tomi and Veerm\"ae, Hardi},title={Minkowski space in $f(T)$ gravity},journal={Phys. Rev. D},volume={103},pages={024054},year={2021},doi={10.1103/PhysRevD.103.024054}}

@article{BDLS2019,author={Bahamonde, Sebastian and Dialektopoulos, Konstantinos F. and Levi Said, Jackson},title={Can Horndeski theory be recast using teleparallel gravity?},journal={Phys. Rev. D},volume={100},pages={064018},year={2019},doi={10.1103/PhysRevD.100.064018}}

@article{BDLS2020,author={Bahamonde, Sebastian and Dialektopoulos, Konstantinos F. and Gakis, Viktor and Levi Said, Jackson},title={Reviving Horndeski theory using teleparallel gravity after GW170817},journal={Phys. Rev. D},volume={101},pages={084060},year={2020},doi={10.1103/PhysRevD.101.084060}}

@article{Bellini2014,author={Bellini, Emilio and Sawicki, Ignacy},title={Maximal freedom at minimum cost: linear large-scale structure in general modifications of gravity},journal={JCAP},volume={2014}, number={07},pages={050},year={2014},doi={10.1088/1475-7516/2014/07/050}}

@article{Gubitosi2013,author={Gubitosi, Giulia and Piazza, Federico and Vernizzi, Filippo},title={The effective field theory of dark energy},journal={JCAP},volume={2013}, number={02},pages={032},year={2013},doi={10.1088/1475-7516/2013/02/032},eprint={1210.0201},archivePrefix={arXiv}}

@article{Belgacem2018,author={Belgacem, Enis and Dirian, Yves and Foffa, Stefano and Maggiore, Michele},title={Modified gravitational-wave propagation and standard sirens},journal={Phys. Rev. D},volume={98},pages={023510},year={2018},doi={10.1103/PhysRevD.98.023510}}

@article{BelgacemDistance2018,author={Belgacem, Enis and Dirian, Yves and Foffa, Stefano and Maggiore, Michele},title={Gravitational-wave luminosity distance in modified gravity theories},journal={Phys. Rev. D},volume={97},pages={104066},year={2018},doi={10.1103/PhysRevD.97.104066}}

@article{Ezquiaga2017,author={Ezquiaga, Jose Mar\'ia and Zumalac\'arregui, Miguel},title={Dark Energy After GW170817: Dead Ends and the Road Ahead},journal={Phys. Rev. Lett.},volume={119},pages={251304},year={2017},doi={10.1103/PhysRevLett.119.251304},eprint={1710.05901},archivePrefix={arXiv}}

@article{Creminelli2017,author={Creminelli, Paolo and Vernizzi, Filippo},title={Dark energy after GW170817 and GRB170817A},journal={Phys. Rev. Lett.},volume={119},pages={251302},year={2017},doi={10.1103/PhysRevLett.119.251302},eprint={1710.05877},archivePrefix={arXiv}}

@article{Baker2017,author={Baker, T. and Bellini, E. and Ferreira, P. G. and Lagos, M. and Noller, J. and Sawicki, I.},title={Strong constraints on cosmological gravity from GW170817 and GRB170817A},journal={Phys. Rev. Lett.},volume={119},pages={251301},year={2017},doi={10.1103/PhysRevLett.119.251301},eprint={1710.06394},archivePrefix={arXiv}}

@article{Bengochea2009,author={Bengochea, Gabriel R. and Ferraro, Rafael},title={Dark torsion as the cosmic speed-up},journal={Phys. Rev. D},volume={79},pages={124019},year={2009},doi={10.1103/PhysRevD.79.124019},eprint={0812.1205},archivePrefix={arXiv}}

@article{Cai2016,author={Cai, Yi-Fu and Capozziello, Salvatore and De Laurentis, Mariafelicia and Saridakis, Emmanuel N.},title={$f(T)$ teleparallel gravity and cosmology},journal={Rept. Prog. Phys.},volume={79},pages={106901},year={2016},doi={10.1088/0034-4885/79/10/106901}}

@article{Maluf2013,author={Maluf, Jos\'e W.},title={The teleparallel equivalent of general relativity},journal={Ann. Phys. (Berlin)},volume={525},pages={339--357},year={2013},doi={10.1002/andp.201200272}}

@article{Chen2011,author={Chen, Shih-Hung and Dent, James B. and Dutta, Sourish and Saridakis, Emmanuel N.},title={Cosmological perturbations in $f(T)$ gravity},journal={Phys. Rev. D},volume={83},pages={023508},year={2011},doi={10.1103/PhysRevD.83.023508}}

@article{Li2011,author={Li, Baojiu and Sotiriou, Thomas P. and Barrow, John D.},title={$f(T)$ gravity and local Lorentz invariance},journal={Phys. Rev. D},volume={83},pages={064035},year={2011},doi={10.1103/PhysRevD.83.064035}}

@article{Sotiriou2011,author={Sotiriou, Thomas P. and Li, Baojiu and Barrow, John D.},title={Generalizations of teleparallel gravity and local Lorentz symmetry},journal={Phys. Rev. D},volume={83},pages={104030},year={2011},doi={10.1103/PhysRevD.83.104030}}

@article{Ong2013,author={Ong, Yen Chin and Izumi, Keisuke and Nester, James M. and Chen, Pisin},title={Problems with propagation and time evolution in $f(T)$ gravity},journal={Phys. Rev. D},volume={88},pages={024019},year={2013},doi={10.1103/PhysRevD.88.024019}}

@article{HeisenbergGauge2024,author={Heisenberg, Lavinia and Hohmann, Manuel},title={Gauge-invariant cosmological perturbations in general teleparallel gravity},journal={Eur. Phys. J. C},volume={84},pages={462},year={2024},doi={10.1140/epjc/s10052-024-12810-w}}

@article{BahamondeCurved2023,author={Bahamonde, Sebastian and others},title={Perturbations in non-flat cosmology for $f(T)$ gravity},journal={Eur. Phys. J. C},volume={83},pages={193},year={2023},doi={10.1140/epjc/s10052-023-11322-3}}

@article{Nesseris2013,author={Nesseris, Savvas},title={Can the degeneracies in the gravity sector be broken?},journal={Phys. Rev. D},volume={88},pages={123003},year={2013},doi={10.1103/PhysRevD.88.123003}}

@article{Smith2020,author={Smith, Tristan L. and Poulin, Vivian and Amin, Mustafa A.},title={Oscillating scalar fields and the Hubble tension: A resolution with novel signatures},journal={Phys. Rev. D},volume={101},pages={063523},year={2020},doi={10.1103/PhysRevD.101.063523}}

@article{HillACT2022,author={Hill, J. Colin and others},title={Atacama Cosmology Telescope: Constraints on prerecombination early dark energy},journal={Phys. Rev. D},volume={105},pages={123536},year={2022},doi={10.1103/PhysRevD.105.123536}}

@article{SchutzSorkin1977,author={Schutz, B. F. and Sorkin, R.},title={Variational aspects of relativistic field theories, with application to perfect fluids},doi={10.1016/0003-4916(77)90200-7},journal={Ann. Phys.},volume={107},pages={1},year={1977}}

@article{DeFeliceGerardSuyama2010,author={De Felice, Antonio and Gerard, Jean-Marc and Suyama, Teruaki},title={Cosmological perturbations of a perfect fluid and noncommutative variables},journal={Phys. Rev. D},volume={81},pages={063527},year={2010},doi={10.1103/PhysRevD.81.063527},eprint={0908.3439},archivePrefix={arXiv}}

@article{Brown1993,author={Brown, J. David},title={Action functionals for relativistic perfect fluids},journal={Class. Quantum Grav.},volume={10},pages={1579--1606},year={1993},doi={10.1088/0264-9381/10/8/017},eprint={gr-qc/9304026},archivePrefix={arXiv}}

@article{ProcaFluid2016,author={De Felice, Antonio and Heisenberg, Lavinia and Kase, Ryotaro and Mukohyama, Shinji and Tsujikawa, Shinji and Zhang, Ying-li},title={Cosmology in generalized {Proca} theories},journal={JCAP},volume={2016},number={06},pages={048},year={2016},doi={10.1088/1475-7516/2016/06/048},eprint={1603.05806},archivePrefix={arXiv}}

@article{ProcaEffective2016,author={De Felice, Antonio and Heisenberg, Lavinia and Kase, Ryotaro and Mukohyama, Shinji and Tsujikawa, Shinji and Zhang, Ying-li},title={Effective gravitational couplings for cosmological perturbations in generalized {Proca} theories},journal={Phys. Rev. D},volume={94},pages={044024},year={2016},doi={10.1103/PhysRevD.94.044024},eprint={1605.05066},archivePrefix={arXiv}}

@article{KaseCoupled2020,author={Kase, Ryotaro and Tsujikawa, Shinji},title={Scalar-field dark energy nonminimally and kinetically coupled to dark matter},journal={Phys. Rev. D},volume={101},pages={063511},year={2020},doi={10.1103/PhysRevD.101.063511},eprint={1910.02699},archivePrefix={arXiv}}

@article{KaseGeneral2020,author={Kase, Ryotaro and Tsujikawa, Shinji},title={General formulation of cosmological perturbations in scalar-tensor dark energy coupled to dark matter},journal={JCAP},volume={2020},number={11},pages={032},year={2020},doi={10.1088/1475-7516/2020/11/032},eprint={2005.13809},archivePrefix={arXiv}}

@article{FreedmanCCHP2025,
  author = {Freedman, Wendy L. and Madore, Barry F. and Hoyt, Taylor J. and Jang, In Sung and Lee, Abigail J. and Owens, Kayla A.},
  title = {{Status Report on the Chicago-Carnegie Hubble Program (CCHP): Measurement of the Hubble Constant Using the Hubble and James Webb Space Telescopes}},
  journal = {Astrophys. J.},
  volume = {985},
  pages = {203},
  year = {2025},
  doi = {10.3847/1538-4357/adce78},
  eprint = {2408.06153},
  archivePrefix = {arXiv}
}

@article{CalabreseACTDR6,
  author = {Calabrese, Erminia and Hill, J. Colin and Jense, Hidde T. and others},
  title = {{The Atacama Cosmology Telescope: DR6 Constraints on Extended Cosmological Models}},
  year = {2025},
  eprint = {2503.14454},
  archivePrefix = {arXiv}
}

@article{WrightKiDSLegacy,
  author = {Wright, Angus H. and St{\"o}lzner, Benjamin and Asgari, Marika and others},
  title = {{KiDS-Legacy: Cosmological constraints from cosmic shear with the complete Kilo-Degree Survey}},
  journal = {Astron. Astrophys.},
  volume = {703},
  pages = {A158},
  doi = {10.1051/0004-6361/202554908},
  year = {2025},
  eprint = {2503.19441},
  archivePrefix = {arXiv}
}

@article{DESY6Clustering,
  author = {{DES Collaboration}},
  title = {{Dark Energy Survey Year 6 Results: Cosmological Constraints from Galaxy Clustering and Weak Lensing}},
  year = {2026},
  eprint = {2601.14559},
  archivePrefix = {arXiv}
}
\end{document}


\appendix

\section{Variation of the homogeneous action}\label{app:bg}
We first consider the homogeneous Galileon action with an arbitrary lapse. Substituting $X=u_{\mathcal N}^2/2$ and the homogeneous d'Alembertian into the scalar sector, before integrating by parts, gives
\begin{align}
S_\phi=\Mp^2\int\dd t\,\mathcal Na^3\left[\frac{c_1u_{\mathcal N}^2}{2}-\frac{c_2u_{\mathcal N}^2}{2}\left(\frac{\dot u_{\mathcal N}}{\mathcal N}+3H_{\mathcal N}u_{\mathcal N}\right)\right].
\end{align}
Using
\begin{equation}\label{eq:display064}
u_{\mathcal N}^2\dot u_{\mathcal N}=\dd(u_{\mathcal N}^3)/(3\dd t),
\end{equation}
the first cubic term becomes $+(c_2/2)\mathcal Na^3 H_{\mathcal N}u_{\mathcal N}^3$ after integration by parts. Combining this with the second cubic term leaves $-c_2\mathcal Na^3H_{\mathcal N}u_{\mathcal N}^3$, which gives Eq.~(2.10) and the reduced action (2.11) of the main text. Differentiation with respect to the lapse uses
\begin{equation}\frac{\partial T}{\partial\mathcal N}=-\frac{2T}{\mathcal N},\quad\frac{\partial H_{\mathcal N}}{\partial\mathcal N}=-\frac{H_{\mathcal N}}{\mathcal N},\quad\frac{\partial u_{\mathcal N}}{\partial\mathcal N}=-\frac{u_{\mathcal N}}{\mathcal N}.
\end{equation}
Thus the variation of the minisuperspace action is
\begin{equation}\frac{\delta S}{\delta\mathcal N}=a^3\left[\Mp^2\left(-\frac f2+Tf_T-\frac{c_1u_{\mathcal N}^2}{2}+3c_2H_{\mathcal N}u_{\mathcal N}^3\right)-\rho_m-\rho_r\right].\end{equation}
Setting it to zero and choosing $\mathcal N=1$ gives Eq.~(2.12). The scalar conjugate momentum is
\begin{equation}\label{eq:display065}
\Mp^2a^3(c_1u_{\mathcal N}-3c_2H_{\mathcal N}u_{\mathcal N}^2).
\end{equation}
Shift symmetry makes the homogeneous scalar momentum conserved, as in Eq.~(2.14). Expressing that conservation law in cosmic time yields
\begin{equation}c_1\dot u-3c_2\dot H u^2-6c_2Hu\dot u+3H(c_1u-3c_2Hu^2)=0.\end{equation}
To identify the pressure associated with this current, we differentiate the scalar energy density in Eq.~(2.13), obtaining
\begin{equation}\label{eq:display066}
\dot\rho_\phi/\Mp^2=c_1u\dot u-3c_2\dot Hu^3-9c_2Hu^2\dot u.
\end{equation}
Multiplying the current equation by $u$ and subtracting the resulting expression from this derivative gives
\begin{equation}\frac{\dot\rho_\phi}{\Mp^2}=-3H(c_1u^2-3c_2Hu^3+c_2u^2\dot u).\end{equation}
The scalar pressure in Eq.~(2.13) follows from separate scalar conservation. Differentiating the left-hand side of Eq.~(2.12) yields
\begin{equation}\label{eq:display067}
(f_T/2+Tf_{TT})\dot T=6HA_T\dot H.
\end{equation}
This gives Eq.~(2.16) upon using the conservation laws. No independent assumption about an effective scalar equation of state is needed.

To derive Eqs.~(2.25) and (2.26), note that
\begin{equation}\label{eq:display068}
c_1u^2/H^2=-3rs,\qquad -3c_2Hu^3/H^2=3s,\qquad c_2u^2\dot u/H^2=-sd.
\end{equation}
Introducing the dimensionless fluid enthalpy
$\mathcal B=3\Omega_m+4\Omega_r$, the two equations determining
$h$ and $d$ take the form
\begin{equation}
 \begin{pmatrix}
  1 & 2-r\\
  2A_T & -s
 \end{pmatrix}
 \begin{pmatrix} h\\ d \end{pmatrix}
 =
 \begin{pmatrix}
  -3(1-r)\\
  -\mathcal B-3s(1-r)
 \end{pmatrix}.
\end{equation}
The determinant of the coefficient matrix is $-[2A_T(2-r)+s]$.
Solving this system gives the expressions for $h$ and $d$ used
in the main text.

\section{Further properties of the EDE maximum}\label{app:peak}
At the primordial maximum of the Galileon energy fraction,
$\Omega_\phi=s$ on the cubic branch, we have $a=a_c$ and $s'(N_c)=0$,
where $N_c=\ln a_c$. The curvature and asymmetry of the profile about
this maximum are determined by the first two derivatives of the
logarithmic expansion rate $h=\dd\ln H/\dd N$ evaluated at $N_c$.
We obtain these derivatives directly from the background equation.
In the cubic regime, we set
\begin{equation}\label{eq:display069}
\mathcal P_H=6+2\Om_r+3s-6y,\qquad D_H=4+s-4my.
\end{equation}
The background equation is $hD_H+\mathcal P_H=0$. The first derivative obeys
\begin{equation}h'=-\frac{2\Om_r'+(3+h)s'-(6+4mh)y'}{D_H}.\end{equation}
At the maximum
\begin{equation}\label{eq:display070}
s_c'=0,\qquad h_c=-9/5,\qquad \Om_{r,c}'=-2\Om_{r,c}/5,\qquad y_c'=18(1-m)y_c/5.
\end{equation}
Substituting these derivatives and Eq.~(4.24) gives Eq.~(4.29). Differentiating the background equation a second time gives
\begin{equation} h_c''=-\frac{2\Om_{r,c}''+(3+h_c)s_c''-(6+4mh_c)y_c''-8mh_c'y_c'}{D_{H,c}}.\end{equation}
The remaining derivatives are
\begin{align}
\Om_{r,c}''&=(4/25-2h_c')\Om_{r,c},\\
y_c''&=[324(1-m)^2/25-2(1-m)h_c']y_c,\\
s_c''&=-5f_ch_c'/2.
\end{align}
In particular $s_c'''=-5f_ch_c''/2$ follows from differentiating $s'/s=-(9+5h)/2$ twice. The torsion-dependent local asymmetry is $\mathscr A_{c,T}=h_c''/h_c'$, with every quantity on the right determined by $m,f_c,y_c$. With the torsion correction switched off ($\kappa=0$, so $y=0$),
substituting
\begin{equation}\label{eq:display071}
\Om_{r,c}=3(1-f_c)/5,\qquad h_c'=12(1-f_c)/[25(4+f_c)]
\end{equation}
yields $h_c''=h_c'/5$, thereby recovering Eq.~(4.13).

To follow the effect of torsion on the duration of the episode, we locate the half-height points by evaluating Eq.~(4.20) at $s=f_c/2$, which gives
\begin{align}
\xi_\pm^2\left(\frac{1+q_c}{1+q_c\xi_\pm}\right)^5&=\frac1{16}\left(\frac{1-f_c-y_c}{1-f_c/2-y_\pm}\right)^5,\\
\frac{y_\pm}{y_c}&=\left[\xi_\pm^{-4}\frac{1+q_c\xi_\pm}{1+q_c}\frac{1-f_c-y_c}{1-f_c/2-y_\pm}\right]^{m-1}.
\end{align}
These relations apply when both points remain within the cubic regime. At first order in $y_c$, write $q_\pm=q_\pm^{(0)}e^{\delta_\pm}$, with $q_\pm^{(0)}$ the metric half-height points. Expansion of the logarithmic form of Eq.~(4.17) gives
\begin{equation}\delta_\pm=\frac{5(1+q_\pm^{(0)})}{2-3q_\pm^{(0)}}\left[\frac{y_\pm}{1-f_c/2}-\frac{y_c}{1-f_c}\right]+O(y_c^2),\end{equation}
At leading order in the torsion correction, we evaluate the ratio
$y_\pm/y_c=(H_\pm/H_c)^{2(m-1)}$ using the Hubble rates of the
cubic metric solution at the two half-height points $a_\pm$ and
at the maximum $a_c$. The correction to the full width is $\delta_+-\delta_-$, but the expansion is reliable only if the torsion fraction is small at both half-height points. This condition can be more restrictive on the decaying side of the maximum.

\subsection{Canonical correction and reconstruction of the primordial profile}
To reconstruct the profiles in the absence of torsion corrections,
we normalize the algebraic background equations of Sec.~3 of the
main text at the primordial maximum. Let
$\mathcal E=H/H_c$ and $\xi=a/a_c$. For nonzero $r_c$,
dividing the conserved-charge relation (3.3) and the invariant
(3.1) by their values at the maximum gives
\begin{align}
 \frac{r^2}{1-r}&=\frac{r_c^2}{1-r_c}
 \frac{\xi^3}{\mathcal E},
 \label{app:canonical_charge}\\
 \Om_\phi&=f_c\frac{2-r}{2-r_c}
 \left(\frac{r_c}{r}\right)^3\mathcal E^{-4}.
 \label{app:canonical_fraction}
\end{align}
The root on the rolling branch with $C_J>0$ is therefore
\begin{equation}\label{app:canonical_root}
 r(\xi,\mathcal E)=
 \frac{2}{1+\sqrt{1+4(1-r_c)\mathcal E/(r_c^2\xi^3)}}.
\end{equation}
At $y=0$, the separately conserved matter and radiation densities
give the normalized Friedmann constraint
\begin{equation}\label{app:canonical_friedmann}
 1=\frac{1-f_c}{\mathcal E^2\xi^4}
 \frac{1+q_c\xi}{1+q_c}+\Om_\phi(\xi,\mathcal E).
\end{equation}
For prescribed $f_c$ and $r_c$, the value of $q_c$ is obtained
from Eqs.~(5.3)--(5.5). Substituting
Eqs.~\eqref{app:canonical_fraction} and \eqref{app:canonical_root}
into Eq.~\eqref{app:canonical_friedmann} leaves a single algebraic
equation for the positive expansion rate at each scale factor.
The horizontal coordinate is fixed by
$N-N_{c,0}=\ln\xi+\ln(3q_c/2)$.
The case $r_c=0$ is treated separately using Eq.~(4.10),
rather than by dividing by $r_c$ in the normalized invariant.
For the nonzero values of $r_c$ displayed in the main text,
the primordial extrema satisfy $\Om_{\phi,c}=f_c$,
$\Om_{\phi,c}'=0$ and $\Om_{\phi,c}''<0$; the subsequent minima
are found along the same charged solutions. The scripts for the numerical
reconstruction of both profiles are available from the author upon
reasonable request.

\section{Second-order tetrad and torsion expansions}\label{app:quad}
Below, we derive the individual contributions to Eq.~(7.50). Our purpose is to identify at which stage each Lorentz component enters the action and which terms disappear upon integration by parts before any constraint is imposed. 
\subsection{Inverse tetrad, determinant and torsion}
The inverse of Eq.~(7.1) is
\begin{equation}\label{eq:display072}
e_A{}^\mu=E_B{}^\mu(\Lambda^{-1})^B{}_A,
\end{equation}
with
\begin{equation}\label{eq:display073}
E_0{}^0=1/\mathcal N,\qquad E_0{}^i=-\mathcal N^i/\mathcal N,\qquad E_a{}^0=0,\qquad E_a{}^i=h_a{}^i.
\end{equation}
The Lorentz matrix and its inverse are
\begin{align}
 \Lambda&=1+\lambda+\tfrac12\lambda^2+O(3),\quad \Lambda^{-1}=1-\lambda+\tfrac12\lambda^2+O(3),\\
 \lambda^2&=\begin{pmatrix}\beta_b\beta_b&\beta_c\mathcal R^c{}_b\\\mathcal R^a{}_c\beta^c&\beta^a\beta_b+\mathcal R^a{}_c\mathcal R^c{}_b\end{pmatrix}.
\end{align}
The spatial triad and its inverse are expanded using
\begin{equation}\label{eq:display074}
e^{\zeta}e^{\gamma/2}=1+\zeta+\gamma/2+\zeta^2/2+\zeta\gamma/2+\gamma^2/8+O(3)
\end{equation}
and the corresponding expression with the signs of the linear terms reversed. The volume element is
\begin{equation}\label{eq:display075}
a^3[1+n+3\zeta+3n\zeta+9\zeta^2/2]+O(3)
\end{equation}
because both $\det\Lambda$ and $\det e^\gamma$ equal unity.

Substituting $e=\Lambda E$ into the torsion tensor~(7.11) gives the exact formula
\begin{equation}
 T^\rho{}_{\mu\nu}[e]=T^\rho{}_{\mu\nu}[E]+E_A{}^\rho(\Omega_\mu{}^A{}_B E^B{}_{\nu}-\Omega_\nu{}^A{}_B E^B{}_{\mu}).
\end{equation}
At first order the independent components in the chosen coordinate gauges are
\begin{align}
 T^{0(1)}{}_{0i}&=a\dot\beta_i-\partial_i n,& T^{0(1)}{}_{ij}&=a(\partial_i\beta_j-\partial_j\beta_i),\\
 T^{i(1)}{}_{0j}&=\dot\zeta\delta^i_j+\tfrac12\dot\gamma^i{}_j+\dot{\mathcal R}^i{}_j-\frac{\partial_j\beta^i}{a}-\frac{\partial_j\partial^i\psi}{a^2}-\frac{\partial_j S^i}{a},\\
 T^{i(1)}{}_{jk}&=\delta^i_k\partial_j\zeta-\delta^i_j\partial_k\zeta+\tfrac12(\partial_j\gamma^i{}_k-\partial_k\gamma^i{}_j)+\partial_j\mathcal R^i{}_k-\partial_k\mathcal R^i{}_j.
\end{align}
The only nonzero background components are $\bar T^i{}_{0j}=H\delta^i_j$ and their antisymmetric counterparts. These formulae yield Eq.~(7.22a) on contraction with the perturbed inverse metric. To keep all Lorentz components in the second-order expansion,
we first obtain the exact expression for the change in the torsion
vector. Taking the trace $V_\mu=T^\nu{}_{\nu\mu}$ of the torsion
relation above and using $\Omega_\nu{}^A{}_A=0$ from Eq.~(7.16),
we find
\begin{equation}\label{eq:display077}
 \Delta V^\mu=E_A{}^\nu E^{B\mu}\Omega_\nu{}^A{}_B.
\end{equation}
In particular,
\begin{align}
 (e\Delta V^0)^{(1)}&=-a^2\partial_i\beta_i,\\
 (e\Delta V^i)^{(1)}&=a^2\dot\beta_i+a\partial_j\mathcal R_{ji},\\
 (e\Delta V^0)^{(2)}&=-a^2\left[2\zeta\partial_i\beta_i-\tfrac12\gamma_{ij}\partial_i\beta_j
 +\tfrac12(\partial_i\mathcal R_{ij})\beta_j-\tfrac12\mathcal R_{ij}\partial_i\beta_j\right].
\end{align}
The time component follows from the exact identity
\begin{equation}\label{eq:display078}
e\Delta V^0=-\sqrt{g^{(3)}}h_a{}^i\Omega_i{}^a{}_0.
\end{equation}
For the spatial component, the inverse ADM tetrad gives the
exact identity
\begin{align}\label{app:lorentz-current-spatial-exact}
e\Delta V^i={}&\sqrt{g^{(3)}}\big[
 h_b{}^i(\Omega_0{}^0{}_b-\mathcal N^j\Omega_j{}^0{}_b)
 +\mathcal N^i h_a{}^j\Omega_j{}^a{}_0
 \notag\\
 &\hspace{32mm}
 +\mathcal N h_a{}^j h_b{}^i\Omega_j{}^a{}_b\big].
\end{align}
Using the first-order combinations
\begin{align}
\sqrt{g^{(3)}}h_b{}^i
 & = a^2[(1+2\zeta)\delta_{bi}-\gamma_{ib}/2]+O(2),\\
\mathcal N\sqrt{g^{(3)}}h_a{}^j h_b{}^i
 & = a[(1+n+\zeta)\delta_{aj}\delta_{bi}
 -\gamma_{ja}\delta_{bi}/2-\delta_{aj}\gamma_{ib}/2]+O(2)
\end{align}
in Eq.~\eqref{app:lorentz-current-spatial-exact}, together with
\begin{equation}
\Omega_\mu^{(2)}=\frac12[\partial_\mu\lambda,\lambda],
\end{equation}
we obtain
\begin{align}
(e\Delta V^i)^{(2)}
={}&a^2\left[
2\zeta\dot\beta_i
-\frac12\gamma_{ij}\dot\beta_j
+\frac12(\dot{\mathcal R}_{ij}\beta_j
-\mathcal R_{ij}\dot\beta_j)
\right]
\notag\\
&+a^2\left(
\mathcal N_{(1)}^i\partial_j\beta_j
-\mathcal N_{(1)}^j\partial_j\beta_i
\right)
\notag\\
&+a\left[
(n+\zeta)\partial_j\mathcal R_{ji}
-\frac12\gamma_{jk}\partial_j\mathcal R_{ki}
-\frac12\gamma_{ik}\partial_j\mathcal R_{jk}
\right]
\notag\\
&+\frac{a}{2}\left[
(\partial_j\beta_j)\beta_i
-\beta_j\partial_j\beta_i
+(\partial_j\mathcal R_{jk})\mathcal R_{ki}
-\mathcal R_{jk}\partial_j\mathcal R_{ki}
\right].
\label{app:lorentz-current-space}
\end{align}
Here $\mathcal N_{(1)}^i=a^{-2}\partial^i\psi+S^i/a$.
Since the background coefficient $F$ depends only on time,
the term $F\partial_i(e\Delta V^i)^{(2)}$ contributes only a
spatial boundary term to the quadratic action.
Expanding the exact divergence relation gives the second-order
Lorentz contribution to the torsion scalar,
\begin{equation}\label{eq:display079}
2a^{-3}\partial_\mu(e\Delta V^\mu)^{(2)}-e_1\Delta T^{(1)},
\end{equation}
where
\begin{equation}\label{eq:display080}
\Delta T^{(1)}=-4H\partial_i\beta_i/a.
\end{equation}
This representation retains the entire second-order contribution under the integral.

\subsection{Quadratic action of the reference tetrad}
Having separated the Lorentz contribution, we evaluate the auxiliary
action for the tetrad adapted to the spatial hypersurfaces. The trace of
the torsion of its spatial triad $h^a{}_i$ is
\begin{equation}\label{eq:display081}
\mathcal V_i
={}^{(3)}T^j{}_{ji}
=h_a{}^j\bigl(\partial_j h^a{}_i-\partial_i h^a{}_j\bigr).
\end{equation}
With this convention, the spatial Ricci and torsion scalars satisfy
\begin{equation}
{}^{(3)}R=-{}^{(3)}T+2D_i\mathcal V^i,
\end{equation}
where $D_i$ is the Levi-Civita derivative associated with the spatial
metric. Substituting this identity into the spatial torsion term and
integrating the divergence by parts gives
\begin{equation}
-\mathcal N\sqrt{g^{(3)}}\,F\,{}^{(3)}T
\simeq
\mathcal N\sqrt{g^{(3)}}\,F\,{}^{(3)}R
+2\sqrt{g^{(3)}}\,\mathcal V^i\partial_i(\mathcal N F),
\end{equation}
where $\simeq$ denotes equality up to boundary terms in the action.
Expanding the derivative, the term proportional to $\partial_i\mathcal N$
cancels the lapse-gradient contribution from the torsion scalar of the
adapted tetrad, so that the ADM form of the auxiliary action becomes
\begin{equation}
S_{g,E}\simeq
\frac{\Mp^2}{2}\int\dd^4x\,\mathcal N\sqrt{g^{(3)}}
\left[
F\bigl({}^{(3)}R+K_{ij}K^{ij}-K^2\bigr)
+\mathcal U+2\mathcal V^i\partial_iF
\right].
\end{equation}
For the scalar triad $h^a{}_i=ae^\zeta\delta^a{}_i$, the two spatial
quantities entering this action reduce to
\begin{equation}\label{eq:display082}
\mathcal V_i=-2\partial_i\zeta,
\qquad
{}^{(3)}R=a^{-2}e^{-2\zeta}
\left[-4\Delta\zeta-2\delta^{ij}\partial_i\zeta\,\partial_j\zeta\right],
\end{equation}
where $\Delta=\delta^{ij}\partial_i\partial_j$ is the flat Laplacian in
comoving coordinates.
The terms $-4p\Delta\zeta$ and $-4\partial_i p\partial_i\zeta$ in the spatial integrand cancel on integration. The surviving quadratic spatial action is
\begin{equation}\label{eq:display083}
\Mp^2\int\dd^4x\,a[F(\partial_i\zeta)^2-2Fn\Delta\zeta].
\end{equation}
To evaluate the torsion scalar directly, we use the scalar triad
 and write the covariant shift as
$\mathcal N_i=\partial_i\psi$. With $g^{(3)}_{ij}=a^2e^{2\zeta}\delta_{ij}$,
the extrinsic curvature takes the form
\begin{equation}\label{eq:scalar-Kij}
\begin{aligned}
K_{ij}=\frac{1}{\mathcal N}\Big[
 &a^2e^{2\zeta}(H+\dot\zeta)\delta_{ij}
 -\partial_i\partial_j\psi\\
 &+\partial_i\zeta\,\partial_j\psi
 +\partial_j\zeta\,\partial_i\psi
 -\delta_{ij}\delta^{kl}\partial_k\zeta\,\partial_l\psi
\Big].
\end{aligned}
\end{equation}
In terms of $K_{ij}$ and its trace $K=g_{(3)}^{ij}K_{ij}$, the torsion
scalar of the adapted tetrad is
\begin{equation}
\begin{aligned}
T[E]={}&K^2-K_{ij}K^{ij}
-\frac{2e^{-2\zeta}}{a^2}\delta^{ij}
  \partial_i\zeta\,\partial_j\zeta\\
&-\frac{4e^{-2\zeta}}{a^2\mathcal N}\delta^{ij}
  \partial_i\zeta\,\partial_j\mathcal N .
\end{aligned}
\end{equation}
The shift enters the trace through the spatial divergence
\begin{equation}
D_i\mathcal N^i
=\frac{1}{\sqrt{g^{(3)}}}
  \partial_i\bigl(\sqrt{g^{(3)}}\,\mathcal N^i\bigr)
=\frac{e^{-2\zeta}}{a^2}
  \left(\Delta\psi+\delta^{ij}\partial_i\zeta\,\partial_j\psi\right).
\end{equation}
Denoting the linear and quadratic parts of this divergence by $b$ and
$b_2$, respectively, we obtain
\begin{equation}
\begin{aligned}
b&=a^{-2}\Delta\psi,\\
b_2&=a^{-2}\left(
\delta^{ij}\partial_i\zeta\,\partial_j\psi-2\zeta\Delta\psi
\right),\\
K&=\frac{3(H+\dot\zeta)-b-b_2}{\mathcal N}
+\mathcal O(3).
\end{aligned}
\end{equation}
Using Eq.~\eqref{eq:scalar-Kij} and this expansion of the trace, the
extrinsic-curvature combination becomes
\begin{align}
\mathcal N^2\bigl(K^2-K_{ij}K^{ij}\bigr)
={}&6(H+\dot\zeta)^2-4(H+\dot\zeta)(b+b_2)\notag\\
&+a^{-4}\left[(\Delta\psi)^2
-\delta^{ik}\delta^{jl}
 (\partial_i\partial_j\psi)(\partial_k\partial_l\psi)\right]
+\mathcal O(3).
\end{align}
The final two terms in square brackets integrate to zero at this order. Expanding $\mathcal N^{-2}=1-2n+3n^2$ then yields
\begin{align}
 T_E^{(1)}={}&12H(\dot\zeta-Hn)-4Hb,\\
 T_E^{(2)}={}&6\dot\zeta^2-4\dot\zeta b-24Hn\dot\zeta+8Hnb+18H^2n^2-4Hb_2\notag\\
 &+a^{-4}[(\Delta\psi)^2-(\partial_i\partial_j\psi)^2]-\frac{2}{a^2}(\partial_i\zeta)^2-\frac4{a^2}\partial_i n\partial_i\zeta.
\end{align}
Thus the direct expansion of Eq.~(7.21) gives the same spatial action as the auxiliary representation. For the time-dependent terms we expand
\begin{equation}\label{eq:display084}
e^{3\zeta}/\mathcal N=1+3\zeta-n+9\zeta^2/2-3n\zeta+n^2.
\end{equation}
Using
\begin{equation}\label{eq:display085}
b_2+3\zeta b=a^{-2}\partial_i(\zeta\partial_i\psi),
\end{equation}
the quadratic extrinsic contribution becomes
\begin{align}\label{eq:display0851}
 \frac{\mathcal L_{g,K}^{(2)}}{\Mp^2a^3}={}&-3F\dot\zeta^2+2F\dot\zeta b+6HFn\dot\zeta-2HFnb-3FH^2n^2\notag\\
 &-18HF\zeta\dot\zeta+9FH^2n\zeta-\tfrac{27}{2}FH^2\zeta^2\notag\\
 &-6Hp\dot\zeta+2Hpb+3H^2pn-9H^2p\zeta.
\end{align}
The auxiliary potential has the expansion
\begin{equation}\label{eq:display086}
\mathcal U(F+p)=\mathcal U+6H^2p+p^2/(2f_{TT}).
\end{equation}
Its quadratic contribution is
\begin{equation}\label{eq:display0861}
 \frac{\mathcal L_{\mathcal U}^{(2)}}{\Mp^2a^3}=\tfrac94\mathcal U\zeta^2+\tfrac32\mathcal U n\zeta+3H^2pn+9H^2p\zeta+\frac{p^2}{4f_{TT}}.
\end{equation}
Combining Eqs.~\eqref{eq:display0851} and \eqref{eq:display0861}, we
find that the $p\zeta$ contributions cancel, while the $pn$
contributions add.

\subsection{Galileon and Lorentz terms}
The terms mixing the lapse and the extrinsic curvature receive a further contribution from the cubic Galileon interaction. We denote the time-dependent cubic coefficient by
\begin{equation}\label{cubiccoef}
 \mathcal C_{\phi}(t)=c_2u^3=-Hs.
\end{equation} In unitary gauge
\begin{equation}\label{eq:display087}
\nabla_\mu\phi=-u_{\mathcal N}\nu_\mu,\qquad u_{\mathcal N}=u/\mathcal N
\end{equation}
and $\nu^\mu$ is the future unit normal. We have
\begin{equation}\label{eq:display088}
X\Box\phi=-u_{\mathcal N}^2\nu^\mu\nabla_\mu u_{\mathcal N}/2-Ku_{\mathcal N}^3/2\simeq-Ku_{\mathcal N}^3/3.
\end{equation}
The quadratic canonical term is therefore
\begin{equation}
 \frac{\mathcal L_{c_1}^{(2)}}{\Mp^2a^3}=\frac{c_1u^2}{2}(n^2-3n\zeta+9\zeta^2/2).
\end{equation}
The cubic action before expansion is
\begin{equation}\label{eq:display089}
-\Mp^2\int\dd^4x\,a^3 {\mathcal C}_{\phi} e^{3\zeta}[3(H+\dot\zeta)-b-b_2]/(3\mathcal N^3).
\end{equation}
Expanding
\begin{equation}\label{eq:display090}
e^{3\zeta}/\mathcal N^3=1+3\zeta-3n+9\zeta^2/2-9n\zeta+6n^2,
\end{equation}
and dropping only $b_2+3\zeta b$ as a spatial divergence, we obtain
\begin{equation}
 \frac{\mathcal L_{c_2}^{(2)}}{\Mp^2a^3}=-6{\mathcal C}_{\phi}Hn^2+3{\mathcal C}_{\phi}n\dot\zeta-{\mathcal C}_{\phi}nb-3{\mathcal C}_{\phi}\zeta\dot\zeta+9{\mathcal C}_{\phi}Hn\zeta-\tfrac92 {\mathcal C}_{\phi}H\zeta^2.
\end{equation}
The combination with the gravitational terms gives $\Theta$ and $\Sigma$ in Eq.~(7.49), using $c_1u^2=-3rsH^2$.

For the Lorentz part the exact difference of the auxiliary actions is
\begin{equation}\label{eq:display091}
\Mp^2\int\dd^4x\,e\Delta V^\mu\partial_\mu F.
\end{equation}
At second order the three contributions are
\begin{equation}\label{eq:display092}
\dot F(e\Delta V^0)^{(2)},\qquad \dot p(e\Delta V^0)^{(1)},\qquad \partial_ip(e\Delta V^i)^{(1)}.
\end{equation}
The terms with $p$ combine into $-a^2\partial_t(p\partial_i\beta_i)$ after spatial integration. Time integration then produces $2Ha^2p\partial_i\beta_i$. The $p\mathcal R$ term integrates to zero by antisymmetry and the $\gamma\beta$ term vanishes by transversality. The rotation--boost terms combine as
\begin{equation}
 \frac{a^2\dot F}{2}[-(\partial_i\mathcal R_{ij})\beta_j+\mathcal R_{ij}\partial_i\beta_j]\simeq a^2\dot F\mathcal R_{ij}\partial_i\beta_j.
\end{equation}
Writing the longitudinal boost as $\beta_j^{\mathrm L}=\partial_j\beta$,
we see that its contribution to $\mathcal R_{ij}\partial_i\beta_j$
vanishes because the Hessian $\partial_i\partial_j\beta$ is symmetric
and $\mathcal R_{ij}$ is antisymmetric. The pseudoscalar rotation
$\sigma$ couples to the transverse boost $\chi_j$ through
\begin{equation}\label{eq:display093}
\epsilon_{ijk}(\partial_k\sigma)(\partial_i\chi_j)
=\partial_k\bigl(\epsilon_{ijk}\sigma\,\partial_i\chi_j\bigr),
\end{equation}
where the term containing $\partial_k\partial_i\chi_j$ vanishes upon
contraction with $\epsilon_{ijk}$. The coefficient $a^2\dot F$ depends
only on time, so the divergence gives a spatial boundary term and
the Lorentz mixing in Eq.~(7.25) involves only the transverse boost
and rotation.

In the metric vector sector, the transverse shift $S_i$ enters the
extrinsic curvature through
\begin{equation}\label{eq:display094}
\delta K^i{}_j=-\frac{1}{2a}
  \bigl(\partial_i S_j+\partial_j S_i\bigr).
\end{equation}
Transversality implies $\delta K^i{}_i=0$ and makes the mixed
contraction $(\partial_i S_j)(\partial_j S_i)$ vanish under spatial
integration by parts. The resulting contribution to the quadratic
Lagrangian density is $\Mp^2 aF(\partial_i S_j)^2/4$. In the tensor
sector, the exponential of the traceless tensor perturbation has
unit determinant, so the spatial volume element is independent of
this perturbation and the expansion yields the two-derivative
tensor action in Eq.~(7.59).

\section{Schutz--Sorkin expansion and background cancellations}\label{app:matter}
\subsection{Proper number density in ADM variables}

We first derive the expression for the proper number density before eliminating any component of the particle current. This step is useful because the fractional perturbation of the temporal current depends on the spatial volume element even for a fluid at rest. Contracting Eq.~(7.27) with the metric and using the normalization of the four-velocity gives
\begin{align}
 g_{\mu\nu}J_I^\mu J_I^\nu
 &=e^2\mathfrak n_I^2 g_{\mu\nu}u_I^\mu u_I^\nu
 =-e^2\mathfrak n_I^2,\\
 \mathfrak n_I&=\frac{\sqrt{-g_{\mu\nu}J_I^\mu J_I^\nu}}{\sqrt{-g}}.
 \label{propernumber}
\end{align}
With the sign convention for the shift in Eq.~(7.2), the line element reads
\begin{align}
 \dd s^2&=-\mathcal N^2\dd t^2+
 g_{ij}(\dd x^i+\mathcal N^i\dd t)(\dd x^j+\mathcal N^j\dd t)\notag\\
 &=(-\mathcal N^2+g_{ij}\mathcal N^i\mathcal N^j)\dd t^2
 +2g_{ij}\mathcal N^j\dd x^i\dd t+g_{ij}\dd x^i\dd x^j .
\end{align}
The temporal and mixed components are consequently
\begin{equation}
 g_{00}=-\mathcal N^2+g_{ij}\mathcal N^i\mathcal N^j,\qquad
 g_{0i}=g_{ij}\mathcal N^j.
\end{equation}
Subtracting $\mathcal N^i$ times each spatial row from the temporal row of the metric matrix leaves only $-\mathcal N^2$ in that row. For positive lapse we thus obtain
\begin{equation}\label{voladm}
 g^{(3)}=\det(g_{ij}),\qquad
 g=-\mathcal N^2g^{(3)},\qquad e=\mathcal N\sqrt{g^{(3)}}.
\end{equation}
Separating the temporal and spatial components of the current, we find
\begin{align}
 g_{\mu\nu}J_I^\mu J_I^\nu
 &=g_{00}(J_I^0)^2+2g_{0i}J_I^0J_I^i+g_{ij}J_I^iJ_I^j\\
 &=-\mathcal N^2(J_I^0)^2+g_{ij}\mathcal N^i\mathcal N^j(J_I^0)^2
 +2g_{ij}\mathcal N^jJ_I^0J_I^i+g_{ij}J_I^iJ_I^j\\
 &=-\mathcal N^2(J_I^0)^2+
 g_{ij}(J_I^i+\mathcal N^iJ_I^0)(J_I^j+\mathcal N^jJ_I^0).
\end{align}
The last step uses the symmetry of the spatial metric. Factoring out the temporal contribution gives
\begin{equation}
 -g_{\mu\nu}J_I^\mu J_I^\nu
 =\mathcal N^2(J_I^0)^2
 \left[1-\frac{g_{ij}}{\mathcal N^2}
 \left(\frac{J_I^i}{J_I^0}+\mathcal N^i\right)
 \left(\frac{J_I^j}{J_I^0}+\mathcal N^j\right)\right].
\end{equation}
For a future-directed current the square root of the prefactor is $\mathcal N J_I^0$. The lapse in this factor cancels against the lapse in Eq.~\eqref{voladm}. Substituting into Eq.~\eqref{propernumber}, we arrive at the exact expression
\begin{equation}\label{numberADM}
 \mathfrak n_I=\frac{J_I^0}{\sqrt{g^{(3)}}}\left[1-\frac{g_{ij}}{\mathcal N^2}\left(\frac{J_I^i}{J_I^0}+\mathcal N^i\right)\left(\frac{J_I^j}{J_I^0}+\mathcal N^j\right)\right]^{1/2}.
\end{equation}

\subsection{Expansion about the comoving background}

To expand Eq.~\eqref{numberADM} we first use the tracelessness of $\gamma_{ij}$ in the exponential parametrization of the spatial metric. It implies
\begin{equation}
 \det(e^\gamma)=e^{\mathrm{tr}\gamma}=1,\qquad
 g^{(3)}=a^6e^{6\zeta},\qquad \sqrt{g^{(3)}}=a^3e^{3\zeta}.
\end{equation}
The perturbations of the temporal current change the number density already at first order. Their contribution is
\begin{align}
 \frac{J_I^0}{\sqrt{g^{(3)}}}
 &=\bar{\mathfrak n}_I(1+\mathcal D_I)e^{-3\zeta}\\
 &=\bar{\mathfrak n}_I\left(1+\mathcal D_I-3\zeta+
 \frac92\zeta^2-3\zeta\mathcal D_I\right)+O(3).
\end{align}
In the square root the two velocity factors vanish on the background. Each is therefore required only to first order,
\begin{equation}
 \frac{J_I^i}{J_I^0}+\mathcal N^i
 =\frac{w_I^i}{1+\mathcal D_I}+\mathcal N^i
 =w_I^i+\mathcal N^i+O(2).
\end{equation}
Writing the Euclidean contraction of a spatial amplitude as $X^2=\delta_{ij}X^iX^j$, we obtain
\begin{equation}
 \frac{g_{ij}}{\mathcal N^2}
 \left(\frac{J_I^i}{J_I^0}+\mathcal N^i\right)
 \left(\frac{J_I^j}{J_I^0}+\mathcal N^j\right)
 =a^2(w_I^i+\mathcal N^i)^2+O(3).
\end{equation}
In particular, the linear correction to $\mathcal N^{-2}$ multiplies a term which is already quadratic. The lapse perturbation $n$ thus enters the number density only from third order onwards, although it enters the fluid action at lower orders through the volume element. Expanding the square root and multiplying the two factors gives
\begin{align}
 \frac{\mathfrak n_I}{\bar{\mathfrak n}_I}
 &=(1+\mathcal D_I)\left(1-3\zeta+\frac92\zeta^2\right)
 \left[1-\frac{a^2}{2}(w_I^i+\mathcal N^i)^2\right]+O(3)\\
 &=1+\mathcal D_I-3\zeta+\frac92\zeta^2-3\zeta\mathcal D_I
 -\frac{a^2}{2}(w_I^i+\mathcal N^i)^2+O(3).
\end{align}
Identifying the coefficients of the first and second powers of the perturbation amplitude, we finally obtain
\begin{equation}\label{eq:display095}
 \frac{\delta^{(1)}\mathfrak n_I}{\bar{\mathfrak n}_I}=\mathcal D_I-3\zeta,
\end{equation}
\begin{equation}\label{numbersecond}
 \frac{\delta^{(2)}\mathfrak n_I}{\bar{\mathfrak n}_I}=
 \frac92\zeta^2-3\zeta\mathcal D_I-\frac{a^2}{2}(w_I^i+\mathcal N^i)^2.
\end{equation}
We compare Eq.~\eqref{numbersecond} with the scalar number-density
expansion in Eq.~(3.7) of Ref.~\cite{KaseGeneral2020}, taking $E=0$ to
match our spatial gauge. We denote by $\zeta_{\rm lin}$ the curvature
variable entering their metric linearly, without restricting it to
first order. Matching the two spatial metrics gives
\begin{equation}
\begin{aligned}
1+2\zeta_{\rm lin}&=e^{2\zeta}=1+2\zeta+2\zeta^2+\mathcal O(\zeta^3),\\
\zeta_{\rm lin}&=\zeta+\zeta^2+\mathcal O(\zeta^3).
\end{aligned}
\end{equation}
Their background current $N_I$ is our $\bar J_I^0$, so that the
fractional perturbation of the temporal current is
$\mathcal D_I=\delta J_I/N_I$. Here $P_I=\bar{\mathfrak n}_I\mu_I-\rho_I$
is the pressure of fluid $I$, with $\mu_I=\rho_{I,\mathfrak n_I}$
evaluated at the background number density. At first order, the
density variable defined in their Eq.~(3.8) is
\begin{equation}
\frac{\delta\rho_I}{\rho_I+P_I}
=\mathcal D_I-3\zeta_{\rm lin}.
\end{equation}
Their spatial current potential $\delta j_I$ and shift potential
$\chi$ enter the quadratic velocity term through the combination
\begin{equation}
w_I^i+\mathcal N^i
=a^{-2}\partial^i\left(\frac{\delta j_I}{N_I}+\chi\right)
+\mathcal O(2),
\end{equation}
where $\partial^i=\delta^{ij}\partial_j$. The linear relation suffices
because this combination enters the density quadratically.

With these identifications, the terms quadratic in the perturbations
in their Eq.~(3.7) give
\begin{align}
\frac{\delta^{(2)}\mathfrak n_I}{\bar{\mathfrak n}_I}
&=\frac{15}{2}\zeta_{\rm lin}^2
  -3\zeta_{\rm lin}\mathcal D_I
  -\frac{a^2}{2}(w_I^i+\mathcal N^i)^2
  -3\zeta^2 \notag\\
&=\frac92\zeta^2-3\zeta\mathcal D_I
  -\frac{a^2}{2}(w_I^i+\mathcal N^i)^2 .
\end{align}
The term $-3\zeta^2$ in the first line comes from expressing the linear
term $-3\zeta_{\rm lin}$ in the exponential parametrization. The
result therefore agrees with the scalar restriction of
Eq.~\eqref{numbersecond}, including the curvature, current--curvature
and velocity contributions.

\subsection{Quadratic fluid action and longitudinal current}
Here $w_I^i$ denotes the current perturbation, not the background normalized enthalpy $w_I$. Expanding the fluid energy density, up to second order, gives
\begin{equation}\label{eq:display096}
\delta^{(2)}\rho_I=\mu_I\delta^{(2)}\mathfrak n_I+\rho_{I,\mathfrak n_I\mathfrak n_I}(\delta^{(1)}\mathfrak n_I)^2/2.
\end{equation}
Substitution into the full fluid action, including $\mathcal B_I^i=x^i+\delta B_I^i$ and $\mathcal A_{Ii}=A_{Ii}$, gives
\begin{align}
 S_I^{(2)}={}&\int\dd^4x\,a^3\left[P_I(9\zeta^2/2+3n\zeta)-W_In\mathcal D_I-\tfrac12 W_Ic_I^2(\mathcal D_I-3\zeta)^2\right.\notag\\
 &\left.\hspace{25mm}+\tfrac12 W_Ia^2(w_I^i+\mathcal N^i)^2\right]\notag\\
 &-\int\dd^4x\,\bar J_I[\mathcal D_I\delta\dot\ell_I+w_I^i\partial_i\delta\ell_I+A_{Ii}(\delta\dot B_I^i+w_I^i)].
\end{align}
To eliminate the longitudinal current, we write the irrotational
perturbation as $\delta\ell_I=-\mu_I v_I$, where $v_I$ is the velocity
potential of fluid $I$. The spatial current equation gives
\begin{equation}\label{eq:display097}
w_{I,L}^i+\mathcal N_L^i=-a^{-2}\partial^i v_I.
\end{equation}
Substituting this relation into the quadratic action and factoring
out the background volume $a^3$, we obtain
\begin{equation}\label{eq:display098}
-\frac{W_I}{2a^2}\delta^{ij}\partial_i v_I\,\partial_j v_I
-W_I\mathcal N_L^i\partial_i v_I.
\end{equation}
Since $W_I$ is spatially homogeneous and the linear shift divergence
is $\partial_i\mathcal N_L^i=b$, spatial integration by parts puts the
second term in the form $W_I v_I b$.

Now we consider the Schutz--Sorkin term
$-J_I^0\partial_t\ell_I$. Writing
$J_I^0=\bar J_I^0(1+\mathcal D_I)$ and
$\ell_I=\bar\ell_I+\delta\ell_I$, the quadratic contribution comes
from the product of the temporal current perturbation with
$\partial_t\delta\ell_I$. With $\delta\ell_I=-\mu_I v_I$ and
$\bar J_I^0\mu_I=a^3W_I$, this product becomes
\begin{equation}\label{eq:temporal-current-vdot}
\begin{aligned}
-\bar J_I^0\mathcal D_I\,\partial_t\delta\ell_I
&=\bar J_I^0\mathcal D_I
  \bigl(\mu_I\dot v_I+\dot\mu_I v_I\bigr)\\
&=a^3W_I\mathcal D_I
  \left(\dot v_I+\frac{\dot\mu_I}{\mu_I}v_I\right).
\end{aligned}
\end{equation}
Background energy conservation and $\dot P_I=c_I^2\dot\rho_I$ give
\begin{equation}\label{eq:display099}
\frac{\dd}{\dd t}(a^3W_I)=-3Hc_I^2a^3W_I.
\end{equation}
The conservation of $\bar J_I^0$ then implies
$\dot\mu_I/\mu_I=-3Hc_I^2$. Integrating by parts in time and using
$\mathcal D_I=\delta_I+3\zeta$, we obtain
\begin{equation}\label{eq:display100}
\begin{aligned}
a^3W_I\mathcal D_I(\dot v_I-3Hc_I^2v_I)
&=\mathcal D_I\frac{\dd}{\dd t}(a^3W_Iv_I)\\
&\simeq-a^3W_I(\dot\delta_I+3\dot\zeta)v_I,
\end{aligned}
\end{equation}
where $\simeq$ denotes equality up to a total time derivative.
Combining the spatial and temporal contributions recovers
Eq.~(7.40), together with the terms
\begin{equation}\label{eq:display101}
-3\rho_I n\zeta+\frac92 P_I\zeta^2,
\end{equation}
which are combined with the corresponding gravitational terms
in the quadratic action.
\subsection{Transverse current and fluid coordinates}

To derive the vector part of the action, consider first the Clebsch contribution in Eq.~(7.26). Separating the temporal and spatial derivatives gives
\begin{equation}
 S_{I,\rm Cl}=-\int\dd^4x\,\mathcal A_{Ii}
 \left(J_I^0\dot{\mathcal B}_I^i+J_I^j\partial_j\mathcal B_I^i\right).
\end{equation}
The background choice in Eq.~(7.35) implies
\begin{equation}
 \dot{\mathcal B}_I^i=\delta\dot B_I^i,\qquad
 \partial_j\mathcal B_I^i=\delta_j^i+\partial_j\delta B_I^i.
\end{equation}
Substitution of the perturbed current therefore yields
\begin{equation}
 S_{I,\rm Cl}=-\int\dd^4x\,\bar J_I A_{Ii}
 \left[(1+\mathcal D_I)\delta\dot B_I^i+w_I^i+w_I^j\partial_j\delta B_I^i\right].
\end{equation}
Since $A_{Ii}$ has no background value, the terms containing $\mathcal D_I\delta\dot B_I^i$ and $w_I^j\partial_j\delta B_I^i$ first contribute at cubic order. Hence
\begin{equation}
 S_{I,\rm Cl}^{(2)}=-\int\dd^4x\,\bar J_I A_{Ii}(\delta\dot B_I^i+w_I^i).
\end{equation}
For periodic perturbations or fields decaying sufficiently rapidly at spatial infinity, the longitudinal and transverse components are orthogonal under the spatial integral. For example, for any scalar $X$,
\begin{equation}
 \int\dd^3x\, A_{Ii}^T\partial^iX
 =-\int\dd^3x\,X\partial^i A_{Ii}^T=0.
\end{equation}
Orthogonality also removes the contraction of the transverse current with the gradient of $\delta\ell_I$. The remaining terms describe the transport of the transverse fluid coordinates, and their contribution is
\begin{equation}\label{ClV}
 S_{I,\rm Cl,V}^{(2)}
 =-\int\dd^4x\,\bar J_I A_{Ii}^T(\delta\dot B_{I,T}^i+w_{I,T}^i).
\end{equation}
In the purely transverse sector, the number-density perturbation
vanishes at first order. Its second-order contribution therefore
comes from the squared spatial current in Eq.~\eqref{numbersecond}.
Using $\mathcal N_T^i=S^i/a$ from Eq.~(7.41), we obtain
\begin{equation}
\left.\delta^{(2)}\mathfrak n_I\right|_V
=-\frac{a^2\bar{\mathfrak n}_I}{2}\,
\delta_{ij}
\left(w_{I,T}^i+\frac{S^i}{a}\right)
\left(w_{I,T}^j+\frac{S^j}{a}\right).
\end{equation}
Let $S_{I,\rho,V}^{(2)}$ denote the part of the action quadratic in
vector perturbations that comes from the fluid energy-density term.
In the transverse-shift parametrization, the volume element is $a^3$,
so this contribution is obtained by multiplying the second-order
number-density perturbation by $\mu_I=\rho_{I,\mathfrak n_I}$.
Using $W_I=\bar{\mathfrak n}_I\mu_I$, we find
\begin{align}
S_{I,\rho,V}^{(2)}
&=-\int\dd^4x\,a^3\mu_I
  \left.\delta^{(2)}\mathfrak n_I\right|_V\notag\\
&=\frac12\int\dd^4x\,a^5W_I\,\delta_{ij}
  \left(w_{I,T}^i+\frac{S^i}{a}\right)
  \left(w_{I,T}^j+\frac{S^j}{a}\right).
\label{rhoV}
\end{align}

Adding Eqs.~\eqref{ClV} and \eqref{rhoV} recovers Eq.~(7.42). The positive sign of the current term follows from the two minus signs in the matter action and the number-density perturbation.

\subsection{Cancellation of the background terms}

To exhibit the cancellations explicitly, the ordinary $\zeta\dot\zeta$, $n\zeta$ and $\zeta^2$ coefficients in units of $\Mp^2a^3$ from the gravitational and Galileon sectors are, respectively,
\begin{align}
 \mathcal A_1&=-18HF-3{\mathcal C}_{\phi},\\
 \mathcal A_2&=9FH^2+\tfrac32\mathcal U-\tfrac32c_1u^2+9{\mathcal C}_{\phi}H,\\
 \mathcal A_3&=-\tfrac{27}{2}FH^2+\tfrac94\mathcal U+\tfrac94c_1u^2-\tfrac92{\mathcal C}_{\phi}H.
\end{align}
Using $\mathcal U=6FH^2-f$ in the Friedmann equation
\begin{equation}\label{eq:display102}
6FH^2-f/2=\sum_I\rho_I/\Mp^2+c_1u^2/2-3{\mathcal C}_{\phi}H
\end{equation}
gives $\mathcal A_2=3\sum_I\rho_I/\Mp^2$. This cancels the matter term. After integrating $\mathcal A_1\zeta\dot\zeta$ by parts, the coefficient of the ordinary $\zeta^2$ term is
\begin{align}
 \mathcal C_\zeta&=\mathcal A_3-\tfrac12(\dot{\mathcal A}_1+3H\mathcal A_1)+\frac9{2\Mp^2}\sum_IP_I\notag\\
 &=\frac92\left[\sum_Iw_I+c_1u^2-3{\mathcal C}_{\phi}H\right]+9A_T\dot H+\tfrac32\dot{\mathcal C}_{\phi}.
\end{align}
The acceleration equation gives
\begin{equation}\label{eq:display103}
-2A_T\dot H=\sum_Iw_I+c_1u^2-3{\mathcal C}_{\phi}H+{\mathcal C}_{\phi}\dot u/u,\qquad \dot{\mathcal C}_{\phi}=3{\mathcal C}_{\phi}\dot u/u.
\end{equation}
Therefore $\mathcal C_\zeta=0$. The cancellation of the derivative-free terms $n\zeta$ and $\zeta^2$
is consistent with the form of the scalar action in
Eqs.~(3.18)--(3.20) of Ref.~\cite{KaseGeneral2020}, where their lapse
perturbation $\alpha$ corresponds to our $n$. Here the Friedmann
constraint cancels the $n\zeta$ terms between the gravitational and
matter sectors, while the acceleration equation cancels the
$\zeta^2$ terms after the $\zeta\dot\zeta$ term has been integrated
by parts. The terms involving the auxiliary perturbation $p$,
namely $p\dot\zeta$, $pn$ and $p^2$, remain in the quadratic action
and enter the constraint reduction at finite wavelength.

\section{Derivation of the scalar propagation speeds}\label{app:matrices}
In the following, we derive the terms that survive in the principal part of the scalar action. At a fixed regular epoch with positive fluid enthalpies, we write
$w_I=W_I/\Mp^2$ for the normalized enthalpy of fluid $I$. In the
fluid basis ordered as matter and radiation, we introduce the
diagonal matrix $\mathbf W$ and the column vectors $\mathbf w$
and $\mathbf j$,
\begin{equation}\label{eq:display104}
\mathbf W=
\begin{pmatrix}
w_m & 0\\
0 & w_r
\end{pmatrix},
\qquad
\mathbf w=
\begin{pmatrix}
w_m\\
w_r
\end{pmatrix},
\qquad
\mathbf j=\frac{\mathbf w}{2\Theta}.
\end{equation}
Following Eq.~(7.64) of the main text, we collect the curvature
perturbation and the two fluid density contrasts in the column
vector $\mathbf q=(\zeta,\delta_m,\delta_r)^T$.
In this basis we introduce
\begin{equation}\label{eq:display105}
 \mathbf e=(1,0,0)^T,\qquad \mathbf u=(0,w_m,w_r)^T,\qquad
 \mathbf C_3=\mathrm{diag}(0,0,w_r/3).
\end{equation}
We further define
\begin{align}
 \mathcal B_k&=2FP+6H\dot F,&\mathcal J&=2\Sigma L+\mathcal B_k,\\
 \mathcal K_0&=3F+\Sigma A^2,&\lambda&=\Sigma F/\Theta^2,\\
 \mathcal D_0&=A\mathcal J,&\mathcal V_0&=\Sigma L^2+\mathcal B_k L+FP+\mathcal M_0,
 \qquad \mathcal M_0=36f_{TT}\dot H^2.
\end{align}
For the metric limit $f_{TT}=0$ these formulae follow directly with $p=0$, $\dot F=L=\mathcal M_0=0$. There is no auxiliary constraint to divide by. In the nonlinear theory the scalar Lorentz constraint has already been imposed in these expressions.

\subsection{Elimination of the density-conjugate velocities}
Substituting
\begin{equation}\label{eq:display106}
n=A\dot\zeta+L\zeta+\mathbf j^T\mathbf v
\end{equation}
into the action, with $\mathbf v=(v_m,v_r)^T$, gives the normalized Lagrangian density (in units of $\Mp^2a^3$)
\begin{align}\label{mixL}
 \mathscr L={}&\mathcal K_0\dot\zeta^2+\mathcal D_0\zeta\dot\zeta+\mathcal V_0\zeta^2
 -A\dot\zeta\mathbf u^T\mathbf q-L\zeta\mathbf u^T\mathbf q-\tfrac12\mathbf q^T\mathbf C_3\mathbf q\notag\\
 &-\tfrac12\mathbf v^T\mathbf R\mathbf v+\mathbf v^T(\mathbf B_v\dot{\mathbf q}+\mathbf B_q\mathbf q),\\
 \mathbf R&=P\mathbf W-2\Sigma\mathbf j\mathbf j^T,\\
 \mathbf B_v&=\begin{pmatrix}\lambda w_m&-w_m&0\\\lambda w_r&0&-w_r\end{pmatrix},\qquad
 \mathbf B_q=\begin{pmatrix}j_m\mathcal J&-j_mw_m&-j_mw_r\\j_r\mathcal J&-j_rw_m&-j_rw_r\end{pmatrix}.
\end{align}
For example, the coefficient of $v_I\dot\zeta$ comes from
\begin{equation}\label{eq:display107}
2\Sigma A j_I+6\Theta j_I-3w_I=\lambda w_I.
\end{equation}
The remaining terms linear in $\mathbf v$ are
\begin{equation}\label{eq:display108}
\mathbf j^T\mathbf v(\mathcal J\zeta-\mathbf u^T\mathbf q)-\mathbf v^T\mathbf W\dot{\boldsymbol\delta},
\end{equation}
where $\boldsymbol\delta=(\delta_m,\delta_r)^T$. These identities explain the form of the two rectangular matrices.
The velocities conjugate to the density perturbations enter algebraically after the integration by parts. Their variation gives
\begin{equation}\label{eq:display109}
\mathbf R\mathbf v=\mathbf B_v\dot{\mathbf q}+\mathbf B_q\mathbf q.
\end{equation}
The range of validity of this elimination follows directly from the rank-one form of $\mathbf R$. For nonzero fluid enthalpies and $P>0$, the determinant lemma gives
\begin{align}
 \mathbf j^T\mathbf W^{-1}\mathbf j&=\frac{w_m+w_r}{4\Theta^2},\\
 \det\mathbf R&=P^2 w_m w_r\left(1-\frac{P_{\rm crit}}{P}\right),\qquad
 P_{\rm crit}=\frac{\Sigma H^2\mathcal B}{2\Theta^2}.\label{Rcrit}
\end{align}
A zero of $\det\mathbf R$ at positive $P$ is possible only if
$\Sigma>0$. At such a zero, $\mathbf W^{-1}\mathbf j$ spans the
null space of the symmetric velocity matrix $\mathbf R$.
Projecting the uneliminated velocity equation along this direction
removes the velocity term and gives the compatibility condition
\begin{equation}
\mathbf j^T\mathbf W^{-1}
\bigl(\mathbf B_v\dot{\mathbf q}+\mathbf B_q\mathbf q\bigr)=0.
\end{equation}
The compatibility condition is necessary for solving the
velocity equation at the degeneracy. In the Hamiltonian
formulation developed in Sec.~\ref{app:firstorder}, it is
automatically enforced by the evolution equations.

At fixed background and sufficiently large $P$, the term $P\mathbf W$ dominates $\mathbf R$. In this regime the inverse admits the expansion
\begin{equation}
 \mathbf R^{-1}=\frac{\mathbf W^{-1}}{P}
 +\frac{2\Sigma}{P^2}\mathbf W^{-1}\mathbf j\mathbf j^T\mathbf W^{-1}+O(P^{-3}).
\end{equation}
Completing the square adds

\begin{equation}\label{eq:display110}
(\mathbf B_v\dot{\mathbf q}+\mathbf B_q\mathbf q)^T\mathbf R^{-1}(\mathbf B_v\dot{\mathbf q}+\mathbf B_q\mathbf q)/2
\end{equation}
to the first line of Eq.~\eqref{mixL}. To extract the leading coefficients in Eq.~(7.65) we use the following block products with the above expansion,
\begin{align}\label{matrices}
 \mathbf K={}&2\mathcal K_0\mathbf e\mathbf e^T+\mathbf B_v^T\mathbf R^{-1}\mathbf B_v,\\
 \mathbf D={}&\mathcal D_0\mathbf e\mathbf e^T-A\mathbf e\mathbf u^T+\mathbf B_v^T\mathbf R^{-1}\mathbf B_q,\\
 \mathbf V={}&\mathbf C_3-2\mathcal V_0\mathbf e\mathbf e^T+L(\mathbf e\mathbf u^T+\mathbf u\mathbf e^T)-\mathbf B_q^T\mathbf R^{-1}\mathbf B_q.
\end{align}
\subsection{Rescaling the fluid perturbations}

To extract the characteristic speeds from the finite-wavelength action,
we rescale the fluid density contrasts so that their kinetic coefficients
have a finite, nonzero limit as $P=k^2/a^2\to\infty$. Leaving the
curvature perturbation unchanged, we introduce
\begin{equation}\label{eq:display116}
\mathbf T_k=\operatorname{diag}(1,\sqrt P,\sqrt P).
\end{equation}
We introduce the rescaled perturbation vector $\mathbf Q$ through
the time-dependent transformation
\begin{equation}\label{eq:display117}
\begin{aligned}
\mathbf q&=\mathbf T_k\mathbf Q,\\
\dot{\mathbf q}&=\mathbf T_k\dot{\mathbf Q}
+\dot{\mathbf T}_k\mathbf Q,
\qquad
\dot{\mathbf T}_k=\operatorname{diag}(0,-H\sqrt P,-H\sqrt P).
\end{aligned}
\end{equation}
At fixed comoving wavenumber $k$, the physical wavenumber
$\sqrt P=k/a$ redshifts according to $\partial_t\sqrt P=-H\sqrt P$,
which gives the expression for $\dot{\mathbf T}_k$. When the
transformation is substituted into the kinetic term, the cross
term between $\mathbf T_k\dot{\mathbf Q}$ and
$\dot{\mathbf T}_k\mathbf Q$ contributes to the part of the
action linear in $\dot{\mathbf Q}$.
The transformed matrices are
\begin{align}
 \widehat{\mathbf K}&=\mathbf T_k^T\mathbf K\mathbf T_k,\\
 \widehat{\mathbf D}&=\mathbf T_k^T\mathbf D\mathbf T_k+\mathbf T_k^T\mathbf K\dot{\mathbf T}_k,\\
 \widehat{\mathbf V}&=\mathbf T_k^T\mathbf V\mathbf T_k-\dot{\mathbf T}_k^T\mathbf K\dot{\mathbf T}_k-\dot{\mathbf T}_k^T\mathbf D\mathbf T_k-\mathbf T_k^T\mathbf D^T\dot{\mathbf T}_k.
\end{align}
Because
\begin{equation}\label{eq:display118}
\mathbf R^{-1}=\mathbf W^{-1}/P+O(P^{-2}),\qquad (\mathbf B_q)_\zeta=PA\mathbf w+O(1),
\end{equation}
the limiting kinetic matrix takes the form given in Eq.~(7.68), with $\mathcal K_0=Q_S/\Mp^2$. The leading mixed components $D_{\zeta I}$ and $D_{I\zeta}$ both equal $-Aw_I+O(P^{-1})$, so their antisymmetric difference vanishes after division by $\sqrt P$ in the normalized variables. This establishes that there is no antisymmetric mixing of the same order as the principal frequencies. The curvature potential before removing the symmetric mixing obeys
\begin{align}
 V_{\zeta\zeta}&=-P(2F+4FL+A^2H^2\mathcal B)+O(1),\\
 D_{\zeta\zeta}&=2FAP+O(1).
\end{align}
Since $\dot P=-2HP$, the integration by parts of the latter adds $2P[\partial_t(FA)+HFA]$ to the leading potential. Equating the resulting coefficient of $P$ to $2\mathcal F_S/\Mp^2$ and using $A=F/\Theta$ gives Eq.~(7.71). The diagonal potentials of the normalized fluid perturbations are $Pw_Ic_I^2+O(1)$, while the mixed potentials are at most $O(\sqrt P)$. Hence the determinant factorizes as in Eq.~(7.72b).

To relate the characteristic coefficients to the cosmological trajectory, we express them in the autonomous variables used for the background. Put $B_T=F-s/2$, so $\Theta=HB_T$. The kinetic numerator becomes
\begin{equation}
 3FB_T^2+F^2(-3F+6s-3rs/2)=\tfrac34Fs[2F(2-r)+s].
\end{equation}
Expanding the time derivative in Eq.~(7.71) cancels the explicit $2F\dot F/\Theta$ term. Using Eq.~(7.66), we obtain
\begin{equation}\label{eq:display119}
B_T^2 \mathcal F_S/\Mp^2=FsB_T/2-F^2(hB_T+B_T'+\mathcal B/2).
\end{equation}
Using $s'=s(3d-h)$, $hF+F'=hA_T$ and the acceleration equation,
\begin{equation}
 hB_T+B_T'+\mathcal B/2=hA_T-3sd/2+\mathcal B/2=-3s(1-r)/2-sd.
\end{equation}
Substitution yields
\begin{equation}\label{eq:display120}
B_T^2 \mathcal F_S/\Mp^2=Fs[F(4+2d-3r)-s/2]/2,
\end{equation}
as required for Eqs.~(7.73)--(7.75). The argument uses the high-frequency limit at fixed regular background, not a uniform limit as $s\to0$ or $\Theta\to0$.

\subsection{First-order evolution at the velocity-matrix degeneracy}
\label{app:firstorder}
The singularity of the density-only action at $P=P_{\rm crit}$
arises from eliminating the density-conjugate velocities.
To determine whether it also affects the evolution of the
linear perturbations, we return to Eq.~\eqref{mixL} without
inverting $\mathbf R$. Introducing the functions
\begin{align}
\mathcal L_1&=\mathcal D_0\zeta-A\mathbf u^T\mathbf q
              +\lambda\mathbf w^T\mathbf v,\\
\mathcal U_0&=\mathcal V_0\zeta^2-L\zeta\mathbf u^T\mathbf q
              -\tfrac12\mathbf q^T\mathbf C_3\mathbf q,
\end{align}
we express the normalized Lagrangian as
\begin{equation}
\mathscr L=\mathcal K_0\dot\zeta^2+\mathcal L_1\dot\zeta
-\mathbf v^T\mathbf W\dot{\boldsymbol\delta}
+\mathcal U_0-\tfrac12\mathbf v^T\mathbf R\mathbf v
+\mathbf v^T\mathbf B_q\mathbf q.
\end{equation}
The canonical momenta divided by $\Mp^2a^3$ are
\begin{equation}
p_\zeta=2\mathcal K_0\dot\zeta+\mathcal L_1,
\qquad
\mathbf p_\delta=-\mathbf W\mathbf v.
\end{equation}
Here the momenta are distinct from the auxiliary torsion
perturbation $p$ of Sec.~7. Eliminating $\mathbf v$ in favour
of $\mathbf p_\delta$ uses only positive fluid enthalpies,
and eliminating $\dot\zeta$ uses $\mathcal K_0>0$:
\begin{equation}
\mathbf v=-\mathbf W^{-1}\mathbf p_\delta,
\qquad
\dot\zeta=\frac{p_\zeta-\mathcal L_1}{2\mathcal K_0}.
\end{equation}
The Legendre transform with respect to the three coordinates
then gives the Hamiltonian density in units of $\Mp^2a^3$,
\begin{equation}\label{eq:hamregular}
\mathscr H=
\frac{(p_\zeta-\mathcal L_1)^2}{4\mathcal K_0}
-\mathcal U_0
+\tfrac12\mathbf v^T\mathbf R\mathbf v
-\mathbf v^T\mathbf B_q\mathbf q,
\qquad \mathbf v=-\mathbf W^{-1}\mathbf p_\delta.
\end{equation}
Since the momenta have been divided by the time-dependent
volume factor, the Hamilton equations for
$\mathbf p=(p_\zeta,\mathbf p_\delta)^T$ read
\begin{equation}
\dot{\mathbf q}=\frac{\partial\mathscr H}{\partial\mathbf p},
\qquad
\dot{\mathbf p}=-\frac{\partial\mathscr H}{\partial\mathbf q}
                 -3H\mathbf p.
\end{equation}
In particular, differentiation with respect to
$\mathbf p_\delta$ gives
\begin{equation}
\dot{\boldsymbol\delta}
=\lambda\mathbf W^{-1}\mathbf w\dot\zeta
-\mathbf W^{-1}\mathbf R\mathbf v
+\mathbf W^{-1}\mathbf B_q\mathbf q.
\end{equation}
This equation is equivalent to Eq.~\eqref{eq:display109}
and enforces its compatibility condition at $P=P_{\rm crit}$.
The Hamiltonian contains no inverse of $\mathbf R$. Thus, on
any finite regular time interval with $k\ne0$, $\Theta\ne0$,
$\mathcal K_0>0$ and positive fluid enthalpies, the linear
Hamilton equations have smooth coefficients even where
$\det\mathbf R=0$. The crossing itself does not obstruct
local evolution. The lapse follows from Eq.~\eqref{eq:display106},
and the lapse variation of the original quadratic action fixes
the shift divergence through
\begin{equation}
 2\Theta b=2\Sigma n+6\Theta\dot\zeta+\mathcal B_k\zeta
            -\mathbf w^T\boldsymbol\delta.
\end{equation}
For nonlinear torsion, the boost is then reconstructed from
the scalar boost constraint in Sec.~7.5; its inverse Laplacian is regular for fixed $k\ne0$.
This statement does not extend to the
homogeneous mode, to endpoint degeneracies of the background,
or to the primordial limit.

The sign of the density-only kinetic matrix nevertheless
changes across a positive critical scale. To see this, write
\begin{equation}
\mathbf W^{-1/2}\mathbf R\mathbf W^{-1/2}
=P\mathbf 1-2\Sigma\,
\mathbf W^{-1/2}\mathbf j\mathbf j^T\mathbf W^{-1/2}.
\end{equation}
Its eigenvalues are $P$ and $P-P_{\rm crit}$. Away from the
zero of the determinant, Eq.~\eqref{matrices} gives the kinetic
quadratic form
\begin{equation}
\dot{\mathbf q}^T\mathbf K\dot{\mathbf q}
=2\mathcal K_0\dot\zeta^2+
 (\mathbf B_v\dot{\mathbf q})^T\mathbf R^{-1}
 (\mathbf B_v\dot{\mathbf q}).
\end{equation}
The map from $\dot{\mathbf q}$ to
$(\dot\zeta,\mathbf B_v\dot{\mathbf q})$ is invertible when
$w_mw_r\ne0$. Hence, for $0<P<P_{\rm crit}$ with
$P_{\rm crit}>0$, this kinetic form has one negative direction.
For example, the reconstructed trajectory with $m=-10$ and
$\alpha=0.8$ has a maximum sampled
$P_{\rm crit}/H^2\simeq19.41$, corresponding to
$k_{\rm crit}/(aH)\simeq4.41$ at that epoch. The critical
scale need not be confined to super-Hubble wavelengths.

These results distinguish regularity of the first-order
evolution from positivity of a kinetic matrix obtained by
eliminating momenta. The negative direction by itself does
not distinguish a finite-wavelength instability from a
canonical-variable representation of gravitational growth.
Establishing the physical behaviour requires the coupled
finite-wavelength evolution; neither the regular crossing
nor the high-frequency positivity conditions prove stability
at all wavelengths.

\section{Stability bounds and limits}\label{app:stable}
The concavity argument of Sec.~7 reduces the sign of the lower bound to its values at the two ends of the allowed interval. We give here the algebra leading to the less immediate of these two values. At the radiation-free endpoint, set $x=(1-t)/z$ in the lower-bound polynomial of Eq.~(7.93). Multiplying by $z^2$ gives
\begin{equation}\mathscr Q=\tau z^2(3z^2-8z+6)-\tau z^2(1-t)+(1-t)z(9z-8)-(1-t)^2.\end{equation}
Substitute $z=1+v$, $\tau=1-2mt$ and expand in $v$. The result is Eq.~(7.95). In the range $-2\leq m<1/2$, $4+mt>2$ and $2+mt>0$ for $0<t<1$, whereas $2-(1+2m)t>0$. This establishes strict positivity even at $v=0$. For $m=-p<-2$, the stronger sufficient requirement is $t_d\leq2/p$. Substitution of
\begin{equation}\label{eq:display134}
t_d=(1+p)(1-\alpha)/[1+p(1+\alpha)]
\end{equation}
gives
\begin{equation}\label{eq:display135}
p^2-p-2\leq\alpha(p^2+3p)
\end{equation}
and hence Eq.~(7.97). Its threshold tends to one as $p\to\infty$, with
\begin{equation}\label{eq:display136}
\alpha_{\rm crit}=1-4/p+10/p^2+O(p^{-3}).
\end{equation}
The asymptotic threshold specifies where the sufficient inequality ceases to establish positivity. The location of the stability transition depends on the states reached by a trajectory.

Several degenerate limits help clarify its scope. For $m=0$, the action reduces to the metric Galileon plus a cosmological constant $\Lambda=\kappa/2$, and $F=1$. Its late-time squared scalar propagation speed is $(1-\alpha)/[3(1+\alpha)]>0$, showing that the stabilization of the asymptotic gradient coefficient is not unique to nonlinear torsion. At fixed $m<1/2$ and $\alpha\to0$, the reduced scalar kinetic coefficient tends to $3\Mp^2\alpha$, while the squared scalar propagation speed formally approaches $1/3$. The vanishing coefficient means that a regular scalar mode of the limiting theory cannot be inferred from this ratio. At fixed $m<1/2$ and $\alpha\to1$, the leading behaviour is
\begin{equation} c_{S,d}^2\simeq\frac{1-m}{6(1-2m)}(1-\alpha),\qquad Q_{S,d}\simeq\frac{6\Mp^2(1-2m)^2}{(1-m)^2(1-\alpha)^2}.\end{equation}
Here $\Theta_d\to0$, so the curvature action obtained by dividing by $\Theta$ is not a regular variable choice at the endpoint itself. These statements supplement the finite positive-coupling result in Sec.~7.10. They do not constitute a proof of regularity or strong coupling at the degenerate limits.

\section{Comparison with the analysis  of Ref.~\cite{Boumaza2021}}\label{app:comparison}

The cosmological model investigated in this work was previously
studied in Ref.~\cite{Boumaza2021}, including both tracker and
non-tracker solutions, although its observational parameter
analysis was restricted to the tracker. Here we systematically
reconstruct the charged non-tracker branch and derive its
perturbation equations independently.

A detailed examination of Ref.~\cite{Boumaza2021} reveals several
errors and inconsistencies in both the background equations and
the perturbation analysis. These concern the normalization of
the action, the primordial evolution of the Galileon fraction,
the scalar kinetic coefficient, the scalar propagation speed,
the tensor damping term and the fluid perturbation equations.
The extent to which these errors propagate into the numerical
calculations is difficult to establish from the published
expressions alone, so the reliability of those numerical results and figures cannot
be assessed from the analytical discrepancies alone. These discrepancies motivate our independent
derivation of the background and perturbation equations.

In the following, we identify the main inconsistencies and
provide the corresponding corrected expressions. Unless
otherwise specified, equation numbers attributed to the
earlier analysis refer to Ref.~\cite{Boumaza2021}.

\subsection{Action normalization and the homogeneous equations}
To compare the background normalizations, we start from
Eqs.~(1)--(2) of Ref.~\cite{Boumaza2021} and use the FLRW metric
in their Eq.~(12), with the stated convention $T=6H^2$ and
minimally coupled matter. In these conventions, the gravitational
and scalar contributions to the Lagrangian density as written in
that reference are
\begin{equation}\label{eq:display137}
\mathcal L_{g+\phi}
=\frac{\Mp^2}{2}\,e
\left[f(T)-c_1X-c_2X\Box\phi\right].
\end{equation}
Introduce a homogeneous lapse $\mathcal N$ before varying. Up to a time boundary term the resulting minisuperspace Lagrangian, divided by $\Mp^2a^3/2$, is
\begin{equation}
 \mathcal N f(6H^2/\mathcal N^2)-\frac{c_1u^2}{2\mathcal N}+\frac{c_2Hu^3}{\mathcal N^3},
\end{equation}
where $H=\dot a/a$ and $u=\dot\phi$ in this expression are coordinate-time derivatives. Varying the lapse and setting it to unity yields
\begin{equation}
 f-12H^2F+\tfrac12c_1u^2-3c_2Hu^3=2\sum_I\rho_I/\Mp^2.
\end{equation}
This is not Eq.~(14) of that reference, which instead agrees with the consistently normalized action (2.1). In particular, with $f=T$ and no scalar the literal printed action would require
\begin{equation}\label{eq:display138}
3H^2=-\sum_I\rho_I/\Mp^2
\end{equation}
for the standard matter sign. This motivates the action and matter conventions fixed in Sec.~2.

\subsection{Primordial growth and dilution}
In the convention $c_1/(3c_2)=1$ used for the dynamical variables of Ref.~\cite{Boumaza2021}, the correspondence of the background variables is $x_1=r$, $x_2=s$ and $x_3=-6y$. The equations in the subdominant regime (103) and (105) of that reference are
\begin{equation}
 x_2'=\tfrac14(5\Omega_r-3)x_2,\qquad \Omega_r'=\Omega_r(\Omega_r-1).
\end{equation}
Their solution, Eqs.~(106)--(107) there, is
\begin{equation}\label{eq:display139}
x_2=C_3\sqrt a\,\Omega_r^{5/4},\qquad \Omega_r=(1+C_1a)^{-1}.
\end{equation}
It follows that $x_2\propto a^{1/2}$ during radiation domination, whereas $x_2\propto a^{-3/4}$ during matter domination. The statement following Eq.~(107) that both $x_1$ and $x_2$ increase in the two eras is therefore inconsistent with the solution for $x_2$. The distinction is important for the present investigation, since the change in sign of $x_2'$ produces the transient energy fraction of the IDEE mechanism, already identified in the metric theory in Ref.~\cite{Zumalacarregui2020}. The maximum of the subdominant Galileon profile occurs at $\Omega_r=3/5$, or $a/a_{\rm eq}=2/3$. Our calculation explains why this small-amplitude result persists when scalar backreaction is included and determines the resulting width and asymmetry of the peak.

\subsection{Scalar kinetic and propagation coefficients}
Equations (76) and (110) of Ref.~\cite{Boumaza2021} are not mutually consistent as printed. Set $x_1=x_3=0$ in Eq.~(76), taking $m\ne1/2$. The resulting expression is
\begin{equation}
 Q_{S,\mathrm{B}}^{(76)}=\frac{-54x_2(1-2m)^2(x_2^2+x_2+8)}{18(1-2m)^2(x_2-2)^2}=-\frac{3x_2(x_2^2+x_2+8)}{(x_2-2)^2}.
\end{equation}
Expansion at $x_2=0^+$ gives
\begin{equation}\label{eq:display140}
Q_{S,\mathrm{B}}^{(76)}=-6x_2+O(x_2^2),
\end{equation}
whereas Eq.~(110) states
\begin{equation}\label{eq:display141}
Q_{S,\mathrm{B}}=+6x_2.
\end{equation}
The contradiction concerns the sign within the same published convention, and so cannot be removed by a common positive normalization of the perturbation variable. A typographical origin remains possible. On the cubic metric boundary our normalization of the action gives
\begin{equation}\label{eq:display142}
 \frac{Q_S}{\Mp^2}=3s+O(s^2).
\end{equation}
 The absolute factor in a kinetic coefficient alone depends on the action normalization.

The squared characteristic speeds provide a normalization-independent check. Equation (109) of the earlier work gives $(\Omega_r+5)/24$ in the subdominant regime. The conserved-current calculation and the quadratic action in the present work both give $(\Omega_r+5)/12$. In radiation the two values are $1/4$ and $1/2$, and in matter they are $5/24$ and $5/12$, respectively. The discussion following Eq.~(111) of Ref.~\cite{Boumaza2021} assigns the radiation and matter limits in reverse order. At its de Sitter point $x_2=2\alpha$ and $x_3=3(x_2-2)$, our Eq.~(7.82) gives
\begin{equation}
 c_{S,d}^2=\frac{(1-m)(2-x_2)}{3[2(1-m)+(1-3m)x_2]}.
\end{equation}
The denominator in Eq.~(114) of Ref.~\cite{Boumaza2021} is twice the one obtained here. The same factor of two thus occurs in both the primordial and de Sitter limits. Since a common rescaling of the perturbation multiplies the kinetic and gradient terms by the same factor, it leaves their ratio unchanged. Neither the origin of the discrepancy in the matrices of Eq.~(54) nor its effect on the numerical results can be established from the published expressions alone.

\subsection{Tensor friction and matter terms}
The damping term in the tensor equation follows directly from the time dependence of the kinetic prefactor in Eq.~(58) of Ref.~\cite{Boumaza2021}. With the definition of $\beta_T$ adopted in that work we obtain
\begin{equation}\label{eq:display143}
 \beta_T=\frac{\dot f_T}{Hf_T},\qquad
 \frac{1}{a^3 f_T}\frac{\dd}{\dd t}(a^3 f_T)
 =3H+\frac{\dot f_T}{f_T}=H(3+\beta_T).
\end{equation}
The expression $3H(1+\beta_T)$ in Eqs.~(59)--(60) would instead require a factor of $1/3$ in the definition of $\beta_T$. This distinction affects the damping of the wave amplitude while leaving the tensor characteristic speed unchanged.

The fluid equations offer another check. With the velocity convention used here, $\dot\mu_I/\mu_I=-3Hc_I^2$ fixes the temporal combination $\dot v_I-3Hc_I^2v_I-n$. The published Eqs.~(46) and (50) omit the factor of $v_I$ in the term proportional to $3Hc_I^2$. In Eq.~(50) the lapse notation also differs from that used in the tetrad decomposition. Finally the discussion of Eq.~(55) asserts a strictly positive dust sound speed despite imposing $c_m^2=0$ earlier. A pressureless perfect fluid has a zero principal characteristic. This does not constitute a negative gradient coefficient. The first-order matter formulation in Appendix~\ref{app:matter} avoids the need to divide by this speed.

\section{Late growth at fixed acoustic angle}\label{app:growth}

A change in the expansion history modifies the friction acting on matter perturbations and the matter fraction entering their gravitational source. To isolate these background contributions, we use general relativity with a smooth effective component providing the reconstructed expansion rate. On sub-Hubble scales, neglecting the radiation perturbations, the pressureless growth factor $D$ then obeys
\begin{equation}\label{eq:supp-growth}
 D''+(2+h)D'-\frac32\Omega_m(a)D=0,
 \qquad h=\frac{\dd\ln H}{\dd N},\qquad N=\ln a .
\end{equation}
The reference is flat $\Lambda$CDM with $H_0=67.4\,\mathrm{km\,s^{-1}\,Mpc^{-1}}$ and the same physical matter and radiation densities as the Galileon backgrounds. We hold $u_J=1.25$ fixed and adjust $K$ to reproduce $100\theta_*=1.036226$ at $z_*=1090$. In both the reference and the reconstructed backgrounds we impose
\begin{equation}
 D(a_i)=D'(a_i)=1,\qquad a_i=0.01 .
\end{equation}
The common normalization compares the subsequent growth from the same matter-era seed.

\begin{figure}[tb]
 \centering
 \includegraphics[width=.83\linewidth]{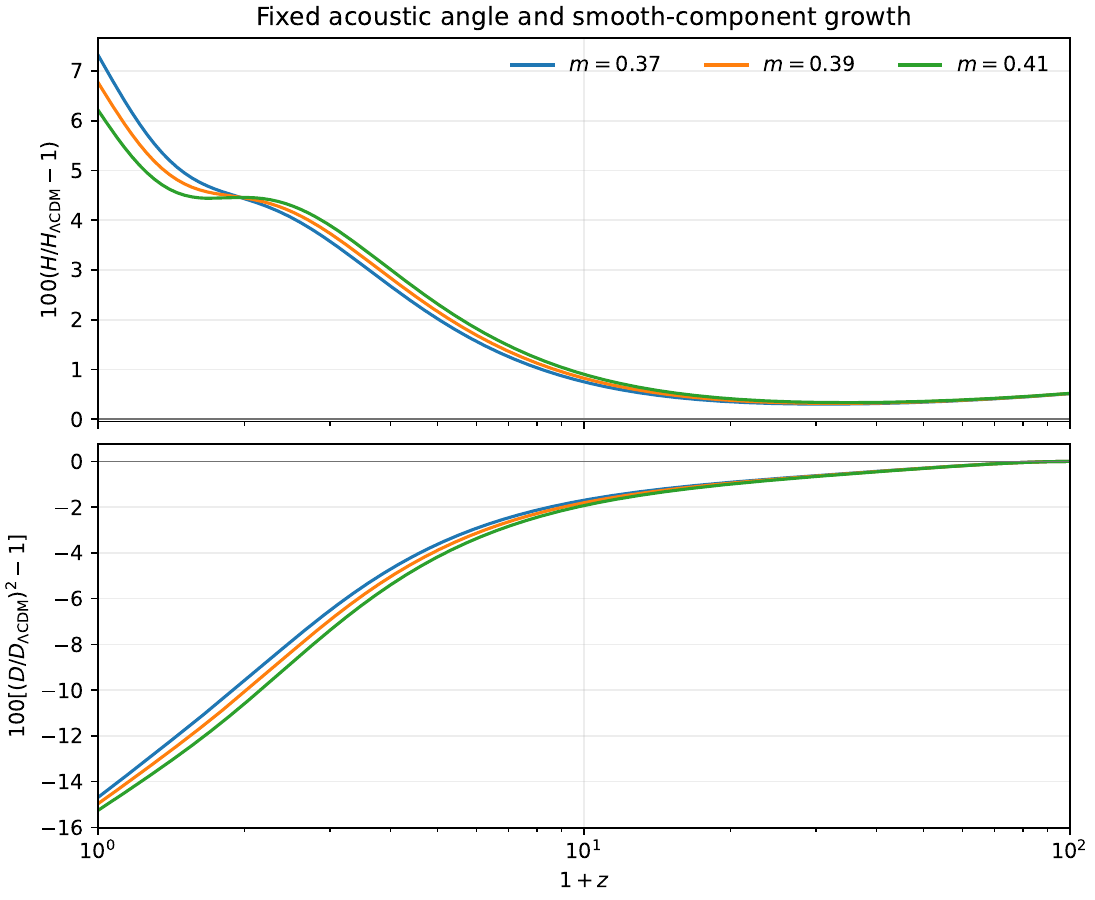}
 \caption{Fractional changes in the expansion rate and squared growth factor for three torsion exponents at fixed acoustic angle and charge. In the lower panel $D$ is determined by Eq.~\eqref{eq:supp-growth}. The ratio describes the accumulated response to the background using the smooth-component prescription.}
 \label{fig:supp-growth}
\end{figure}

Figure~\ref{fig:supp-growth} shows that the difference in growth accumulates as the expansion histories separate from the reference. For $m=0.39$ the reduction in $D^2$ grows from $5.04\%$ at $z=3$ to $10.08\%$ at $z=1$ and $14.96\%$ today. Moving the common starting scale factor to $0.005$ or $0.02$ gives present reductions of $15.65\%$ and $14.49\%$, respectively. This sensitivity reflects the choice of epoch at which the same initial amplitude and logarithmic derivative are imposed. The resulting ratios describe growth from that common seed in the smooth-component model. The primordial transfer, the response of the Galileon and tetrad perturbations, and the change of the smoothing scale entering $\sigma_8$ are additional ingredients in a prediction for $S_8$.

\bibliographystyle{jsty3-author}
\bibliography{references_supp}